\documentclass[11pt,a4paper]{article}
\usepackage[margin=25mm]{geometry}
\usepackage[T1]{fontenc}
\usepackage{amsmath,amssymb,booktabs,graphicx,tabularx}
\usepackage{newtxtext,newtxmath}
\usepackage[nopatch=footnote]{microtype}
\usepackage{xurl,caption,float,placeins}
\usepackage[superscript]{cite}
\usepackage[hidelinks]{hyperref}
\hypersetup{pdftitle={Matching uncertainty representations to decisions in automated seismology},pdfauthor={Ziye Yu, Xin Liu and Yuqi Cai}}
\usepackage{setspace}
\title{Matching uncertainty representations to\\decisions in automated seismology}
\author{Ziye Yu$^{1,*}$, Xin Liu$^{2,3}$ and Yuqi Cai\textsuperscript{1}}
\date{}
\begin{document}
\maketitle
\addtocontents{toc}{\protect\setcounter{tocdepth}{-1}}
\begin{center}\small
\textsuperscript{1}\,Institute of Geophysics, China Earthquake Administration, Beijing 100081, China\\
\textsuperscript{2}\,Laboratory of Seismology and Physics of Earth's Interior, School of Earth and Space Sciences, University of Science and Technology of China, Hefei 230026, China\\
\textsuperscript{3}\,Institute of Advanced Technology, University of Science and Technology of China, Hefei 230088, China\\
$^*$Correspondence: \href{mailto:yuziye@cea-igp.ac.cn}{yuziye@cea-igp.ac.cn}
\end{center}
\section*{Abstract}
A weak arrival can complete a travel-time pattern across a seismic network. Discarding it at the station removes that possibility. We use conditional rectified flow to sample measurement curves from waveforms and trace which features survive automated quality control. For 300 manual picks, retaining a second peak added 30--42 matches per run. After association, an ordering of candidate earthquakes sufficed for review at a fixed budget. Ranking by summed timing precision reduced unmatched California candidates by 92.15\% as catalogue recall fell from 81.95\% to 80.45\%. Summed picker confidence recovered the same number of matches. Tomography required uncertainty in physical units. At 40~s, continuous weighting preserved all 585 supported nodes in North China, where a fixed cutoff left four. Six stations near Ferndale timed the same later earthquake precisely, exposing the separate problem of assigning a pulse to its source.\par
\medskip
During the Ferndale sequence in northern California, six stations recorded two earthquakes less than a minute apart. On records cut for the first earthquake, an automatic picker placed all six compressional (P) arrivals within a fraction of a second of catalogue times for the second. A short segment of waveform told the picker when a pulse arrived. Assigning that pulse to a source required information from outside the segment.

Neural pickers can now search continuous recordings for P and shear (S) waves at the scale of an entire network \cite{ross2018,zhu2019,mousavi2020}. At each station these models assign a score to each time sample. Reporting the highest peak gives an arrival time and a confidence score. It also commits the network to one reading of the trace. If two pulses compete, even an accurate estimate of the spread around the higher peak leaves the other pulse out of the calculation.

Park et al. showed that the spread of a picker's prediction over time carries information about picking difficulty even when training supplies a single arrival time \cite{park2025,park2026}. Armstrong et al. calibrated uncertainty in arrival times for earthquakes in Yellowstone \cite{armstrong2023}. A confidence score can tell an analyst which trace to inspect first. To choose between two pulses on that trace, the analyst needs their times.

The geometry of the array first enters the calculation when the network associates picks with a common source. Differences in travel time across the array give each trial source a characteristic pattern of arrivals, known as moveout. Rapid Earthquake Association and Location (REAL) searches trial source positions and origin times for groups of picks consistent with this progression. Even a weak S arrival can complete this pattern. Removing a pick can leave a group short of the minimum number of stations or phases. Once a group qualifies as a candidate earthquake, a reviewer can give the same pick little weight and still examine the event. At that stage an ordering determines which candidates reach the reviewer first.

A physical inversion uses more information about each measurement. Moving a trial earthquake changes the predicted arrival time at every station. A locator must weigh the resulting delays against one another. A delay of half a second carries different weight for a sharp P arrival and a gradual S arrival. The timing uncertainty in seconds and the position of the station together determine how strongly the reading constrains the source.

In surface-wave tomography the cost of rejecting a measurement has a spatial signature. Correlating ambient noise at two stations yields a wave packet from which automated procedures extract a phase velocity at each period \cite{zhang2020,dai2021,ren2023}. Signal-to-noise thresholds, nearby paths and dispersion images guide the selection of measurements for inversion \cite{bensen2007,lu2026}. A station pair contributes a constraint along the path between its endpoints. At short periods many neighbouring paths can sample the same structure. At long periods a path with a broad velocity interval can provide one of the few constraints on the edge of the array.

How far can we compress a measurement distribution before the next calculation changes? We use one conditional rectified-flow construction to sample complete functions from archived waveforms and readings, without separate quality labels (Fig.~\ref{fig:measurement}a). A draw gives a velocity curve across periods or a pair of phase-score curves across time. We compare phase peaks with repeated manual readings of the same waveforms, rank earthquake candidates in continuous data and follow the weights of individual paths into a shear-velocity model. These calculations need different information from the same kind of distribution. The two earthquakes at Ferndale expose what even a precisely timed local arrival leaves unresolved.
\section{Results}
\subsection{The information needed for quality control changes with the task}
\begin{figure}[!htbp]\centering
\includegraphics[width=\linewidth,height=.76\textheight,keepaspectratio]{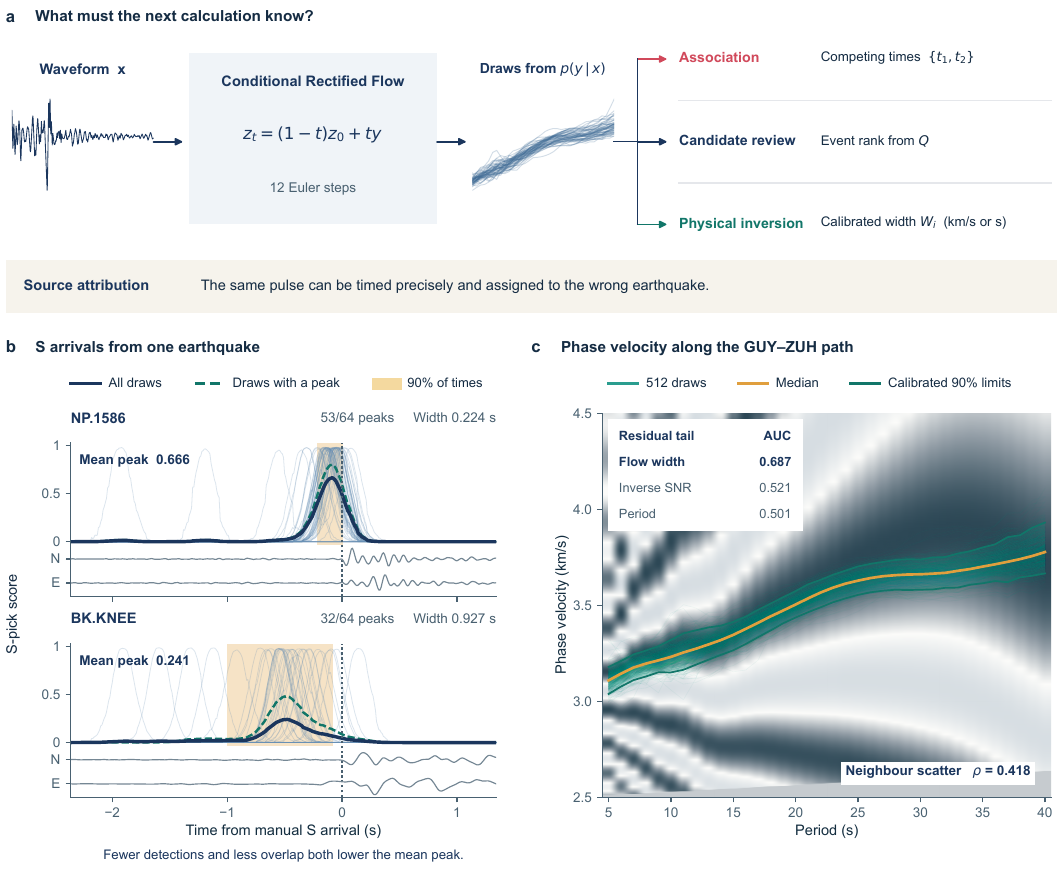}
\caption{\textbf{Decisions downstream of a waveform require different parts of its distribution.}
\textbf{a}, Conditional rectified flow generates whole curves. The three branches show what each calculation retains. The two curve models use 12 Euler steps.
\textbf{b}, S scores and horizontal motion at two stations recording earthquake nc73822271. Thin lines show 64 draws. The dashed curve averages draws with a local peak and the navy curve averages all draws on the original clock. A low mean peak can arise when few draws contain a peak or when their peaks occur at different times. Gold marks the central 90\% of detected peak times. Zero marks the manual arrival.
\textbf{c}, Sampled phase velocities over the archived GUY--ZUH dispersion image. The inset gives areas under the receiver operating characteristic curve (AUC) for a common residual tail. The correlation with neighbouring-path scatter adjusts for period.}\label{fig:measurement}
\end{figure}

At NP.1586, 53 of 64 sampled S-pick probability curves had a peak near the sharp onset of horizontal motion (Fig.~\ref{fig:measurement}b). The central 90\% of peak times spanned 0.224~s. The mean of these 53 curves peaked at 0.804. Including all 64 draws lowered the peak to 0.666.

The same earthquake produced a more gradual onset at BK.KNEE (Fig.~\ref{fig:measurement}b). Individual peaks were nearly as high as at NP.1586 (median 0.973 versus 0.978), but the central 90\% of their times spanned 0.927~s. With less overlap in time, the mean of the curves with a local peak reached only 0.483. Local peaks also occurred less often, in just 32 of 64 draws. Including the other 32 halved the maximum to 0.241.

The peak of the mean curve thus depends on both the frequency of detection and the spread of peak times. A single score discards the times themselves. When two onsets compete, the network needs both times to test which one fits the arrivals at neighbouring stations.

Once the network has formed groups, the reviewer needs an order in which to inspect them. A physical fit needs the relative scale of the errors on individual observations (Table~\ref{tab:interfaces}).

\begin{table}[!htbp]
\caption{\textbf{Which part of a measurement distribution must reach the next calculation?} Sufficiency refers to the decision in each row.}\label{tab:interfaces}
\centering\small\renewcommand{\arraystretch}{1.18}\setlength{\tabcolsep}{3.2pt}
\begin{tabularx}{\linewidth}{@{}>{\raggedright\arraybackslash}p{.196\linewidth}>{\raggedright\arraybackslash}p{.204\linewidth}>{\raggedright\arraybackslash}p{.232\linewidth}>{\raggedright\arraybackslash}X@{}}
\toprule
\textbf{Downstream operator} & \textbf{Minimal sufficient representation} & \textbf{Over-compression failure mode} & \textbf{Seismic evidence and cross-domain analogue}\\
\midrule
Combinatorial association & Distinct arrival times for each phase & A single maximum removes a competing onset & Readers pick different pulses. Transient searches retain alternative detections.\\
Budget-limited review & Event order, with a rule for ties & A cut on arrivals breaks groups before ranking & Summed confidence and precision recover 214 matches. Telescope follow-up uses a priority list.\\
Regularised inversion & Calibrated error scales in physical units & Ranks lose the relative weights of rays and smoothing & All 585 nodes retain support. Image reconstruction weights exposures by their noise.\\
Multi-source attribution & Times across receivers and trial source predictions & A precise local time leaves the source ambiguous & Six picks follow a later earthquake. Transient localisation uses delays across receivers.\\
\bottomrule
\end{tabularx}
\end{table}

On the path between GUY and ZUH in North China, the sampled phase velocities fan out at long periods as the energy ridge in the dispersion image broadens (Fig.~\ref{fig:measurement}c and Supplementary Fig.~\ref{si:fig:draw-examples}). The rectified flow learned this variation directly from waveforms. Training used 51,409 of the 74,114 correlations and every available velocity from the automatic extraction procedure.

The calibrated intervals covered 90.38\% of 215,856 held-out velocities. Giving every path at a given period the same width achieved similar coverage (90.72\%). The difference lay in which paths received wide intervals. On 28,021 common measurements, the area under the receiver operating characteristic curve for the largest tenth of absolute residuals reached 0.687 for rectified-flow width, compared with 0.501 for period alone and 0.521 for inverse band signal-to-noise ratio (Supplementary Fig.~\ref{si:fig:stats}a and Supplementary Table~\ref{si:tab:ranking}).

Nearby paths provide an independent measure of the scatter in the archive. We grouped paths with similar waveforms and both endpoints within 25~km of the corresponding stations. Across 3,335 readings around 128 central paths, wider intervals tracked greater scatter among neighbouring velocities at the same period (period-adjusted rank correlation 0.418, 95\% interval 0.310--0.493, Supplementary Section~\ref{si:sup:probes}). With a 5\% relative width cutoff, the median absolute departure from the rectified-flow median was 0.0207~km/s for retained readings and 0.0430~km/s for excluded readings. This ordering held at all 36 periods (Supplementary Fig.~\ref{si:fig:screen}).

\subsection{A second peak recovers onsets that readers chose}
\begin{figure}[!htbp]\centering
\includegraphics[width=\linewidth,height=.76\textheight,keepaspectratio]{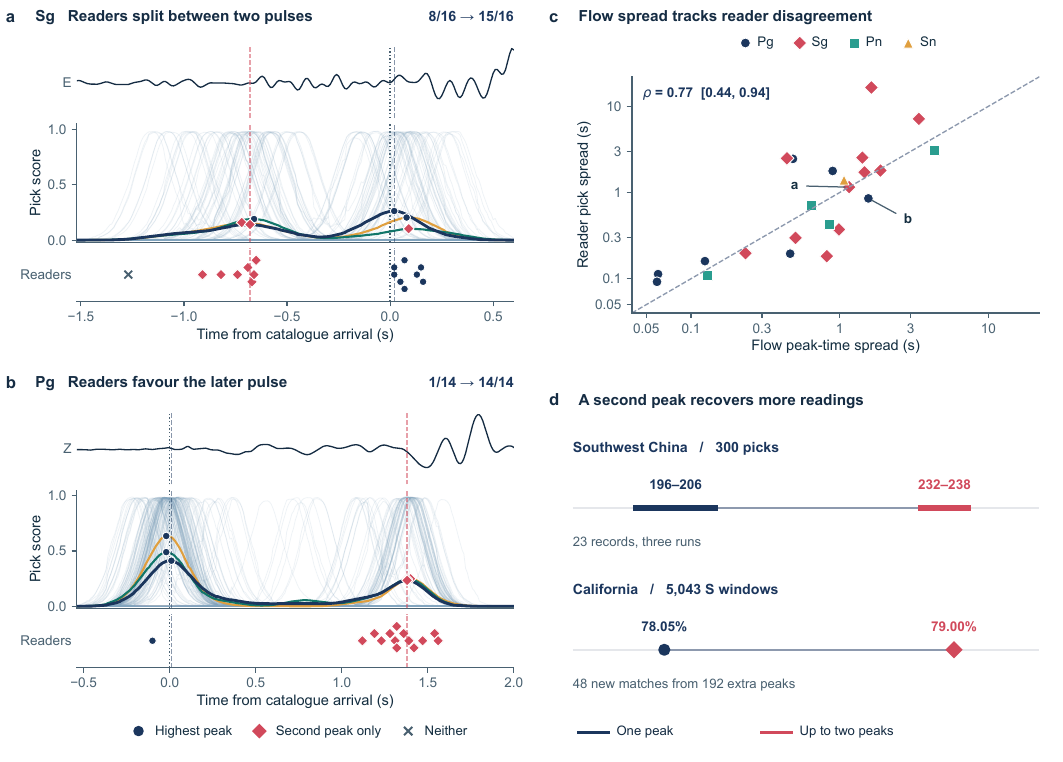}
\caption{\textbf{Competing peaks capture distinct choices of arrival time.}
\textbf{a,b}, Filtered east (E) and vertical (Z) motion, phase scores and manual picks share a catalogue clock. Thin curves show 64 draws per run. Heavy curves show the three run means. Circles and diamonds mark the highest and second peaks. Reader symbols and counts use the first run. Counts give the fraction of picks within 0.5~s of the highest peak alone and of either peak. A cross marks a pick outside both ranges.
\textbf{c}, Central 90\% spans of reader picks and sampled peak times on 23 records. The dashed line marks equal spans. Brackets give the 95\% interval for Spearman's correlation.
\textbf{d}, Bars span the match counts across three training runs on the same 300 picks. Percentages refer to northern California S windows.}\label{fig:readers}
\end{figure}

Readers marked arrivals on 24 three-component seismograms from southwest China \cite{creditx1}. On one crustal S wave (Sg), the 16 picks split evenly between two groups centred about 0.7~s apart. The higher peak of the mean score curve switched between the two pulses across training runs. It matched seven or eight of the 16 picks within 0.5~s. Keeping both peaks matched 15 in every run (Fig.~\ref{fig:readers}a). On a crustal P wave (Pg), all three runs favoured the earlier pulse. Only one reader chose it. The second peak matched all 13 readings of the later pulse (Fig.~\ref{fig:readers}b and Supplementary Fig.~\ref{si:fig:details}a,b).

The more widely readers spread their picks on a seismogram, the more the sampled peak times varied (Spearman $\rho=0.77$, 95\% interval 0.44--0.94 across 23 records, Fig.~\ref{fig:readers}c). Restricting the search to the peak nearest the catalogue time reduced the correlation to 0.65 (Supplementary Section~\ref{si:sup:readers}). Across three runs, the highest peak matched 196--206 of 300 manual picks. Retaining the second peak raised the count to 232--238 (Fig.~\ref{fig:readers}d and Supplementary Fig.~\ref{si:fig:matrix}).

Retaining alternatives also changes how many arrivals the next calculation must consider. In 5,043 northern California windows from the California Earthquake Dataset (CEED) \cite{zhu2025ceed}, the second peak added 192 S candidates and recovered 48 additional manual readings. The match rate rose from 78.05\% to 79.00\% (paired gain 0.95 percentage points, 95\% interval 0.67--1.25, Supplementary Table~\ref{si:tab:ceed-second-peak}).

\subsection{A velocity interval records changes that a binary screen misses}
\begin{figure}[!htbp]\centering
\includegraphics[width=\linewidth,height=.76\textheight,keepaspectratio]{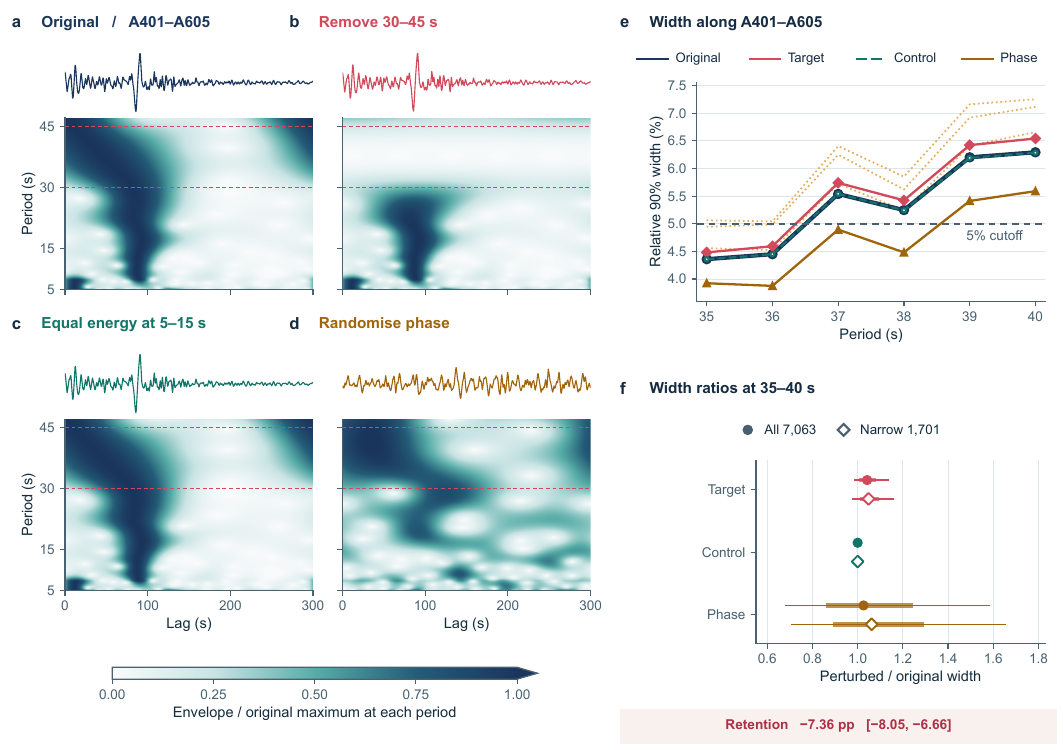}
\caption{\textbf{The velocity interval responds to the timing and frequency of a wave packet.}
\textbf{a--d}, Recorded correlation and three perturbations on A401--A605. Dashed lines bound 30--45~s. Envelopes share the original maximum at each period.
\textbf{e}, Relative widths for the same four traces. Dotted ochre curves show three more phase realisations. The original and equal-energy control nearly coincide.
\textbf{f}, Ratio of perturbed to original width in the fixed panel and its narrow subset. Symbols mark medians, thick and thin lines the central 50\% and 90\%. Phase ratios pool all four realisations. Retention gives target removal minus control in percentage points (pp) with a paired 95\% path-bootstrap interval.}\label{fig:probe}
\end{figure}

On path A401--A605, energy at periods of 10--20~s arrives in a packet near a lag of 90~s (Fig.~\ref{fig:probe}a). Removing the 30--45~s band widened the velocity interval at all six periods from 35 to 40~s (Fig.~\ref{fig:probe}b,e).

Removing the same energy at 5--15~s left the long-period packet intact and the widths nearly unchanged (Fig.~\ref{fig:probe}c). Only the 35 and 36~s readings passed the 5\% cutoff, both before and after either intervention. Randomising phase preserved the amplitude spectrum and redistributed energy across the record. The number of periods passing the cutoff ranged from zero to four across four phase realisations (Fig.~\ref{fig:probe}d,e and Supplementary Fig.~\ref{si:fig:details}c).

Across a fixed panel of 7,063 long-period measurements on 2,132 paths, removing the target band reduced retention by 7.36 percentage points relative to the equal-energy control (95\% interval for the signed change, $-8.05$ to $-6.66$). In the 1,701-measurement narrow subset, median width ratios were 1.048 after target-band removal, 1.000 for the control and 1.062 after phase randomisation (Fig.~\ref{fig:probe}f). The broad response to phase randomisation links the inferred widths to the timing of coherent energy. Applying the rectified-flow cutoff to define the panel gave a retention difference of $-11.49$ percentage points across 14,160 measurements (Supplementary Fig.~\ref{si:fig:disp-controls}a,b and Supplementary Section~\ref{si:sup:probes}).

\FloatBarrier
\subsection{Ranking whole events shortens the review list at high recall}
We followed a week of continuous California recordings from station picks to candidate earthquakes. From 8 to 14 November 2021, REAL grouped the original PNSN-v3 picks into 17,744 candidates. One-to-one matching recovered 218 of the 266 earthquakes in the reference catalogue. We used local waveform windows to estimate the timing uncertainty of each assigned pick.

\begin{figure}[!htbp]\centering
\includegraphics[width=\linewidth,height=.76\textheight,keepaspectratio]{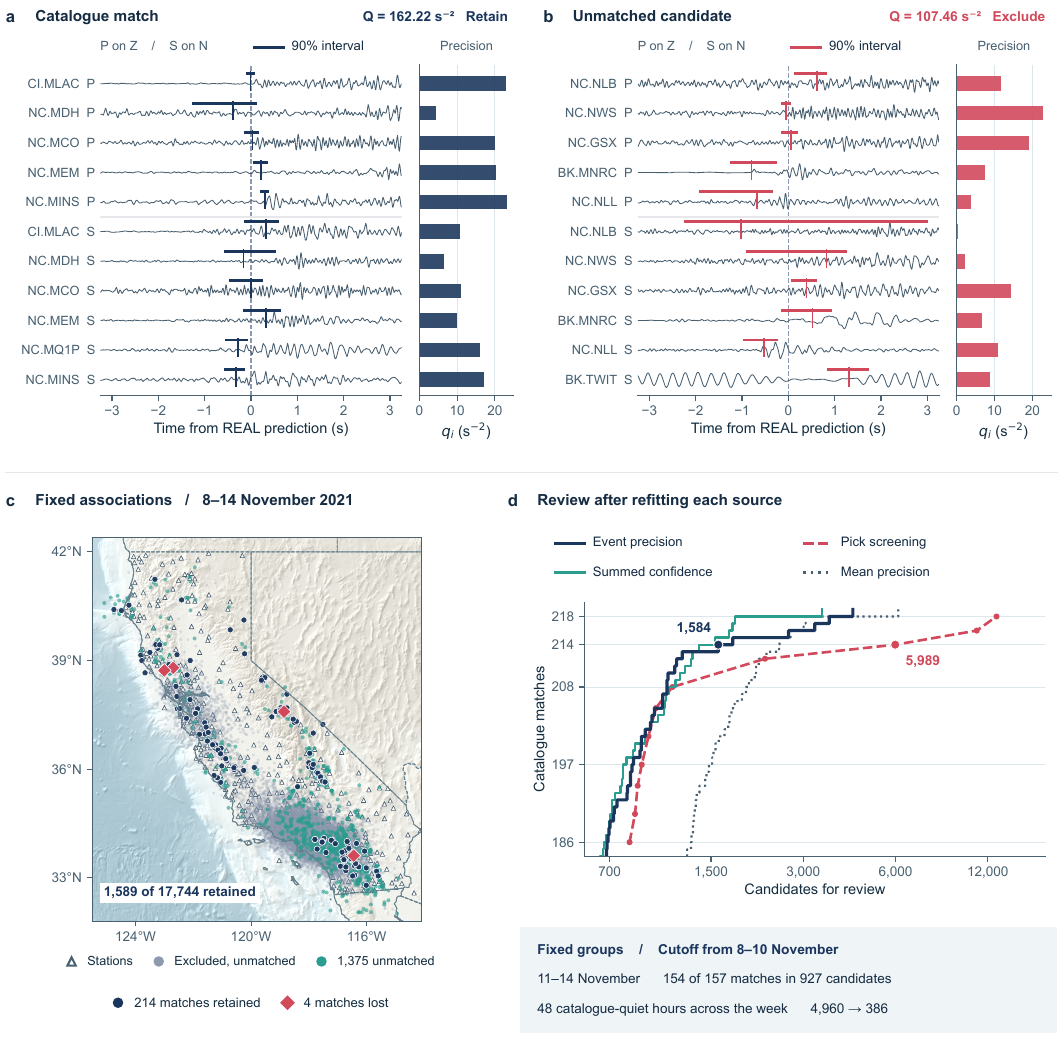}
\caption{\textbf{A weak arrival can count towards association without dominating the review score.}
\textbf{a,b}, Vertical P and north-component S traces at six stations per candidate. Ticks locate picks relative to REAL predictions. Horizontal lines span local rectified-flow 90\% intervals. The bars sum to $Q$, with a cutoff of 116.86~s$^{-2}$.
\textbf{c}, Fixed REAL matches in California. Diamonds mark four losses. Relief and boundaries show the network footprint.
\textbf{d}, Minimum review workload at each match count after source refitting and rematching. Dots on the dashed curve mark evaluated screening thresholds. The transfer and quiet-hour counts below the plot refer to the fixed associations in \textbf{c}.}\label{fig:monitoring}
\end{figure}

Each of two candidates comprised five P and six S picks at six stations (Fig.~\ref{fig:monitoring}a,b). At CI.MLAC and NC.MINS, narrow P intervals contributed strongly to the summed timing precision of the catalogue match. Its score reached 162.22~s$^{-2}$, above the 116.86~s$^{-2}$ threshold set on the first three days. The unmatched candidate also had a narrow P interval at NC.NWS. Broad intervals at other stations left its total at 107.46~s$^{-2}$.

With associations and catalogue assignments fixed, ranking by summed precision left 1,589 of 17,744 candidates for review (Fig.~\ref{fig:monitoring}c). The list retained 214 of 218 matches. Recall against all 266 catalogue earthquakes fell from 81.95\% to 80.45\%, while unmatched candidates fell by 92.15\%, from 17,526 to 1,375. In the 48 hours without a catalogued origin, the count fell from 4,960 to 386. The cutoff that retained 60 of 61 matches on 8--10 November retained 154 of 157 matches in 927 of 10,206 candidates on 11--14 November (Supplementary Fig.~\ref{si:fig:stats}c,d and Supplementary Table~\ref{si:tab:workload-direct}).

Would filtering arrivals one at a time save the same work? We applied the same timing widths either to individual picks or to whole candidates, then refitted the sources and repeated catalogue matching. At 208 matches the pick screen left 1,122 candidates and event ranking left 1,077. To reach 214 matches the pick screen had to admit 5,989 candidates, including both examples. Event ranking required 1,584 and retained only the catalogue match of the pair (Fig.~\ref{fig:monitoring}d, Supplementary Fig.~\ref{si:fig:review-traces} and Supplementary Table~\ref{si:tab:primary-n}).

The review list depended on how much evidence the stations supplied in total. Replacing summed precision by its mean discarded the number of arrivals and increased the workload to 2,519 candidates at 214 fixed matches. Summed native picker confidence matched the recovery of summed precision with 1,367 candidates. The two lists shared 1,329 candidates (Supplementary Fig.~\ref{si:fig:stats}b and Supplementary Table~\ref{si:tab:review}).

\subsection{Continuous weights preserve paths through a low-velocity zone}
In North China the spatial cost of screening depends on the period of the wave. A 5\% width cutoff retained 7,518 of 7,709 fitting paths at 15~s and just 29 of 363 at 40~s. We traced the effect of these decisions through the 40~s phase-velocity field, holding the measured velocities, solver and regularisation fixed.

\begin{figure}[!htbp]\centering
\includegraphics[width=\linewidth,height=.76\textheight,keepaspectratio]{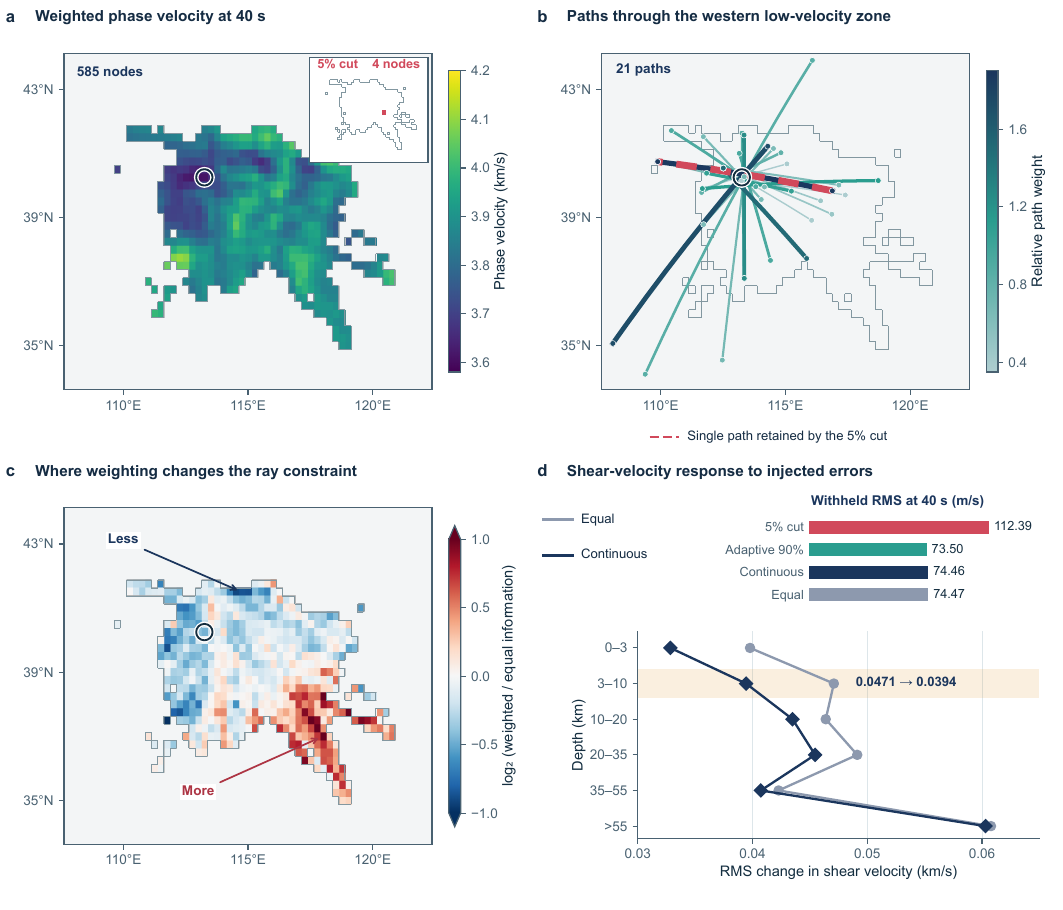}
\caption{\textbf{Continuous weights retain paths through a western low-velocity zone in North China.}
\textbf{a}, Weighted phase velocity at 40~s for nodes with at least ten paths. Inset, the same support criterion after the 5\% cut. The circle locates the slowest supported node of the equal-weight field.
\textbf{b}, Colour and line width encode the relative precision of 21 paths through this node. The dashed path survives the cut.
\textbf{c}, Change in diagonal ray information at fixed geometry.
\textbf{d}, Root-mean-square (RMS) change in shear velocity after adding errors preferentially to low signal-to-noise observations. Each profile uses its own clean reference at 1,656 common sites. Bars give RMS prediction errors on 50 withheld paths before injection.}\label{fig:tomography}
\end{figure}

In the western low-velocity zone, 21 reference paths contributed to the slowest supported node of the equal-weight map (Fig.~\ref{fig:tomography}a). The fixed cutoff left one of those paths. Across the entire grid, only four of 585 nodes still had the ten paths required to display a velocity (Fig.~\ref{fig:tomography}a, inset). Retaining the narrowest 90\% of intervals at each period preserved 16 paths at the western node and 551 supported nodes across the grid (Supplementary Table~\ref{si:tab:pin-support}).

Continuous weighting kept all 21 paths at the western node and all 585 supported nodes (Fig.~\ref{fig:tomography}b). The weights redistributed the influence of the observations within that area. At fixed reference geometry, ray information increased in the southeast and decreased along the northern edge of the array (Fig.~\ref{fig:tomography}c).

The three maps with broad spatial support gave similar predictions on 50 withheld paths at 40~s. Root-mean-square (RMS) errors were 73.50~m/s for period-specific screening and 74.46~m/s for continuous weighting. Equal weighting gave 74.47~m/s. The global cut raised the error to 112.39~m/s (Fig.~\ref{fig:tomography}d and Supplementary Fig.~\ref{si:fig:disp-controls}e).

The second inversion combined local phase velocities across periods to estimate shear velocity at depth. We added errors preferentially to measurements with low signal-to-noise ratios and kept the original widths fixed. At 3--10~km depth the RMS change from each method's clean fit fell from 0.0471~km/s with equal weights to 0.0394~km/s with continuous weights across 1,656 common sites (Supplementary Fig.~\ref{si:fig:details}d--f). This was the largest reduction among the six layers. Below 55~km the change differed by just 0.0005~km/s between fits (Supplementary Fig.~\ref{si:fig:disp-controls}d and Supplementary Table~\ref{si:tab:noise-drift}).

\FloatBarrier
\subsection{A precisely timed arrival can belong to a different earthquake}
\begin{figure}[!htbp]\centering
\includegraphics[width=\linewidth,height=.76\textheight,keepaspectratio]{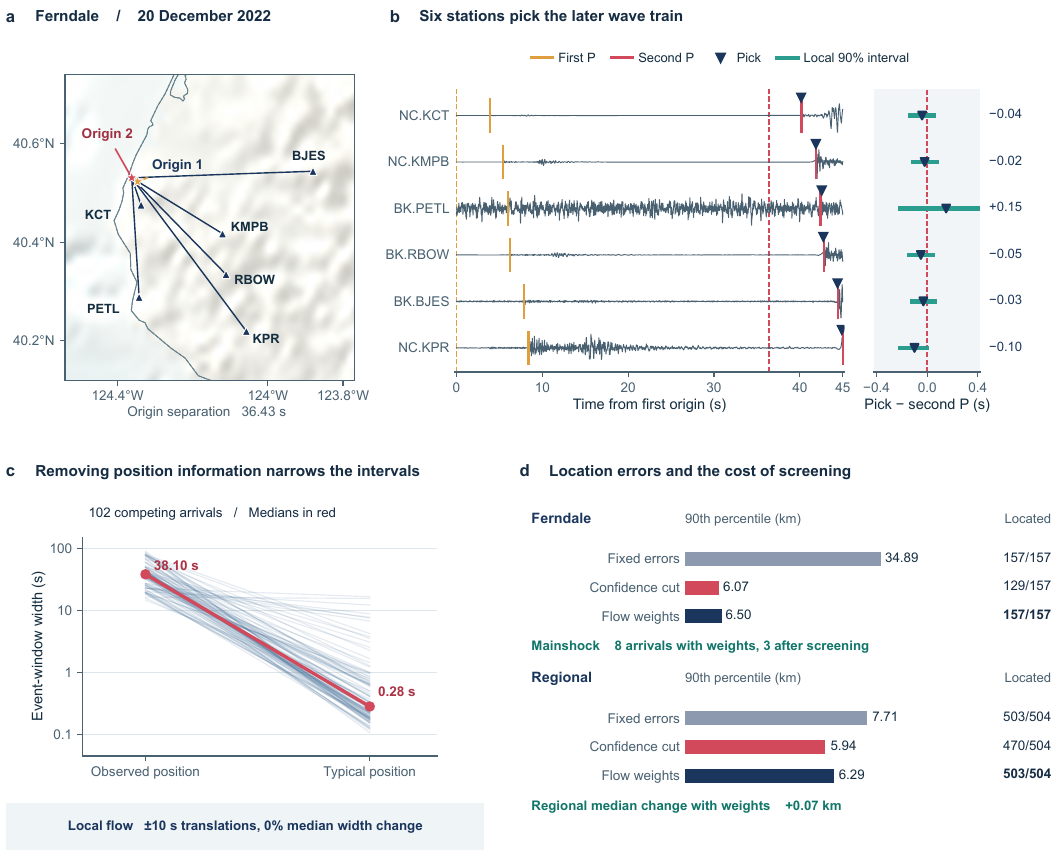}
\caption{\textbf{Six stations time the same pulse from a different earthquake.}
\textbf{a}, Sources nc73821756 and nc73821761 near Ferndale. Lines connect stations to the second source.
\textbf{b}, Vertical records ordered by distance from the first source. Dashed lines mark origins, vertical ticks catalogue P arrivals. Triangles mark automatic picks. At right, local 90\% intervals and signed pick offsets relative to the second P arrival.
\textbf{c}, Event-window widths for 102 competing arrivals before and after replacing pick position with the typical value for its phase. The local flow uses only a pick-centred crop.
\textbf{d}, Epicentral offsets from the catalogue and numbers of located earthquakes. The regional median change compares event-window weighting with fixed errors on shared events.}\label{fig:physical}
\end{figure}

Two earthquakes near Ferndale originated 36.43~s apart on 20 December 2022 (Fig.~\ref{fig:physical}a). The picker worked on records cut for the first earthquake. At all six stations it placed the P arrival within 0.15~s of the second earthquake's catalogue time (Fig.~\ref{fig:physical}b). The local rectified-flow intervals enclosed the second arrival at five stations. At NC.KPR the pick preceded it by 0.10~s and the interval ended just before it. Aligning the records on the first source reveals a separate onset at several stations (Supplementary Fig.~\ref{si:fig:source-traces}).

Competing sources were common during this sequence. Of 148 picks more than 1~s from their target arrival, 102 coincided with the same phase from another earthquake. The corresponding count in the year-long regional sample was 18 of 72 (Supplementary Fig.~\ref{si:fig:regional-competing}). For the 102 Ferndale arrivals the median interval from a flow that used the position of the pick in the event window was 38.10~s. Replacing that position with its typical value for the phase narrowed the interval to 0.28~s with the waveform and pick unchanged. Translating a pulse by up to 10~s in continuous data gave a median width change of 0\% for the pick-centred flow (Fig.~\ref{fig:physical}c, Supplementary Fig.~\ref{si:fig:rival} and Supplementary Table~\ref{si:tab:local-ablation}).

The event-window weights thus responded to evidence about source assignment. Weighting kept all 157 Ferndale earthquakes in the location calculation. For the mainshock, a confidence cut left just three arrivals on two stations. Weighting retained all eight arrivals. In the regional sample, weighting and fixed errors both yielded 503 locations among 504 earthquakes. Screening yielded 470. The 90th percentile of regional epicentral error fell from 7.71 to 6.29~km with weighting, while the median changed by $+0.07$~km (Fig.~\ref{fig:physical}d and Supplementary Tables~\ref{si:tab:ceed-location} and \ref{si:tab:regional-transfer}).
\FloatBarrier
\section*{Discussion}
The cost of discarding a peak depends on when it is discarded. On the Sg record, readers split evenly between two onsets. On the Pg record, the weaker peak matched the onset that 13 of 14 readers chose. An interval spanning both groups includes the time between them. Passing the two times separately lets an association algorithm compare each with the travel times from trial sources. In California the second S peak recovered 48 manual readings at the cost of 192 additional candidates at individual stations. The continuous REAL experiment started from the original picker output. An end-to-end test with both peaks entering REAL is still needed to measure the trade-off between catalogue recall and false associations across the network.

After association, the same weak arrival can supply the second S phase that a candidate needs and contribute little to its summed precision. Screening arrivals individually ties these two roles together. To reach 214 matches the pick screen admitted nearly four times as many candidates as event ranking (Fig.~\ref{fig:monitoring}d). For a fixed review budget, any strictly increasing transformation of an event score preserves the selected list, with ties handled identically. This ordinal invariance explains why a dimensionless confidence sum can serve the reviewer as well as a sum of precisions. The two scores reached the same match count with different lists.

In a regularised inversion, a monotone transformation can preserve the order of the rays and change the recovered structure. The ratios of their weights determine how strongly the travel times compete with spatial smoothing. In North China the fixed cutoff removed twenty of the twenty-one paths crossing one node in the western low-velocity zone. Continuous weighting left the weak paths in the fit and redistributed their influence across the array. Under injected errors the largest reduction in shear-velocity drift occurred at 3--10~km depth.

At Ferndale, the local waveforms told us when a pulse arrived. The position of the pulse in an event window supplied a separate clue to its origin. Removing that clue narrowed the median interval for competing arrivals from 38.10 to 0.28~s. In the regional sample, nominal 90\% hypocentre ellipsoids enclosed 13.3\% of catalogue hypocentres with flow weights and 19.5\% with fixed errors. Single-station calibration measures timing scatter. Where a one-dimensional velocity model introduces systematic travel-time errors, tighter timing intervals contract the ellipsoid around a displaced centre.

The same distinction arises in other calculations that turn noisy observations into decisions. In decision-focused prediction, the cost of a forecast error depends on the optimisation that follows \cite{elmachtoub2022}. A classifier with a reject option can defer uncertain cases \cite{chow1970,hanczar2008}. A fixed review budget needs only their order. In astronomical image subtraction, the noise in each exposure and its point-spread function enter the detection statistic \cite{zackay2016}. A ranked list can direct follow-up observations, but reconstructing the signal from the exposures requires their relative noise scales. The operator that consumes the measurement determines when a score is enough.
\section{Methods}\label{nc:methods}
\subsection{Dispersion measurements and independent paths}
SeisDispFusion-NCF contains 74{,}114 noise cross-correlations from station pairs in North China \cite{dataset,feng2021ncc}. The image analysis used to obtain the dispersion curves maps group- and phase-velocity energy as a function of period from empirical Green's functions or station cross-correlations \cite{yao2005img,yao2006,yao2011img}. We used the phase velocities from a single automatic extraction procedure, retaining the original values and gaps in each curve. The recordings come from the permanent network and ChinArray \cite{seisdmc,chinarray} and were processed following Feng et al. \cite{feng2017}.

We assigned 51{,}409 waveforms to training, 2{,}917 to validation, 2{,}959 to calibration and 16{,}829 to testing. Repeated observations of the same path stayed together, including records with the station order reversed. We used validation data for model selection and calibration data for interval scaling. We reserved test labels for evaluation. All training records contributed to waveform reconstruction. Only measured phase velocities entered the flow loss, so the 22{,}391 unlabelled waveforms contributed through reconstruction alone. Supplementary Section~\ref{si:sup:data} describes waveform processing (Supplementary Fig.~\ref{si:fig:array} and Supplementary Table~\ref{si:tab:partitions}).

\subsection{Independent local scatter}
For each pair of paths, we chose the station order that minimised the larger of the two endpoint separations. Both separations had to be within 25~km. We then correlated the overlapping detrended waveforms, allowing lags of up to 5~s in either direction. We kept up to ten neighbours per central path with a positive correlation above 0.7. Ranking eligible neighbours by encoder distance or waveform correlation gave identical sets. At period $j$, let $\mathcal L_j(x)$ contain the available velocities on the central path and its neighbours. We measured their relative scatter as
\begin{equation}\label{eq:scatter}
S(x,j)=\frac{Q_{0.95}(\mathcal L_j(x))-Q_{0.05}(\mathcal L_j(x))}{Q_{0.50}(\mathcal L_j(x))},\qquad |\mathcal L_j(x)|\geq3.
\end{equation}
We selected neighbours without using the velocity labels. We adjusted the rank correlation for period and resampled neighbourhoods sharing a path as a group. The alignment and the effects of changing neighbour definitions and path selection are given in Supplementary Fig.~\ref{si:fig:nearby} and Supplementary Tables~\ref{si:tab:neighbor-def}, \ref{si:tab:neighbor-wave} and \ref{si:tab:neighbor-fit} (Supplementary Section~\ref{si:sup:probes}).

\subsection{One flow construction for dispersion and phase scores}
\nocite{angelopoulos2023,durkan2019,romano2019,disba,herrmann2013,cai2025pnsn,zhang2019real,liu2023rectified,kennett1995ak135,yu2025bayeslocation}%
Let $x$ be a waveform and $y$ a curve indexed by period or time. A conditional rectified flow transports a standard normal draw $z_0$ to a sample of $y$ \cite{liu2023rectified}. During training we draw $t$ uniformly on $[0,1]$ and form
\begin{equation}\label{eq:transport}
z_t=(1-t)z_0+t y,\qquad \frac{{\rm d}z_t}{{\rm d}t}=y-z_0 .
\end{equation}
For dispersion, a network conditioned on the correlation predicts the velocity of this interpolation in standardised log phase velocity. We averaged squared errors over the observed periods of each labelled path. For phase scores a separate network predicts the endpoint, a pair of P and S curves. We convert the endpoint to a velocity during sampling. Both models use 12 Euler steps from independent noise draws. We generated 512 dispersion curves per test waveform over 5--40~s before consulting the label mask, and 64 pairs of phase curves per seismogram and training run (Supplementary Sections~\ref{si:sup:data} and \ref{si:sup:readers}).

For period $j$ let $q_\alpha$ denote the sample quantile of phase velocity, with median $m=q_{0.50}$ and endpoints at 0.05 and 0.95. We divided the absolute log residual of each calibration label by the log half-width on its side of the median. With $a_j$ the 90th percentile of these ratios, the calibrated limits and relative width are
\begin{equation}\label{eq:qc}
\widetilde q_\alpha=m(q_\alpha/m)^{a_j},\qquad
w_j=\frac{\widetilde q_{0.95}-\widetilde q_{0.05}}{m}.
\end{equation}
This split calibration \cite{angelopoulos2023} leaves the median fixed (Supplementary Fig.~\ref{si:fig:cal-compare}).

\paragraph{Sensitivity to the measurement model.}
We compared the rectified flow with a Gaussian head, a spline flow \cite{durkan2019}, a five-member ensemble \cite{lakshminarayanan2017} and conformalised quantile regression \cite{romano2019}. To hold the target fixed for Fig.~\ref{fig:measurement}c, we used the upper decile of absolute departures from the archived spline median at each period (Supplementary Table~\ref{si:tab:ranking}). The 7,063 measurements in the original intervention panel had relative spline widths at most 5\% and fell outside an independent waveform screen. The narrow subset used 4\%. We recomputed every width in Fig.~\ref{fig:probe} with the rectified flow and repeated the comparison on its own selection. Supplementary Tables~\ref{si:tab:si-config}, \ref{si:tab:baseline-period} and \ref{si:tab:si-joint-transfer} give the reference calibration. Supplementary Tables~\ref{si:tab:si-model-pooled}, \ref{si:tab:model-period}, \ref{si:tab:si-old-auc} and \ref{si:tab:si-deciles} compare rankings and residual definitions.

\subsection{Residual scores, perturbations and statistical intervals}
For the 5\% screening test we measured departures from the rectified-flow median on all available test labels (Supplementary Table~\ref{si:tab:screen}). The pooled area under the receiver operating characteristic curve (AUC) gives each measurement equal weight. Supplementary Table~\ref{si:tab:ranking} reports coverage and AUC for each model. We also calculated the AUC separately for each period and averaged across periods (Supplementary Section~\ref{si:sup:probes}).

For each automatic arrival, we sought the nearest catalogue reading of the same phase at the same station within 5~s. We excluded picks within 0.50~s of a competing arrival from another earthquake. If several picks matched one catalogue reading, we kept the closest. We defined the high-residual group separately for each phase using the 90th percentile of the absolute difference between the original pick and the catalogue time. Including ties at the threshold gave 95 of 887 P and 107 of 995 S picks. This definition is independent of the timing models. We reversed the sign of signal-to-noise ratio (SNR) and picker confidence so that larger scores corresponded to less certain readings.

For a dispersion period $T$ we filtered the correlation over $[1/(1.2T),1/(0.8T)]$ with a third-order Butterworth filter. Signal is the peak Hilbert envelope between $d/4.5$ and $d/2.5$ seconds for path length $d$ in kilometres. Noise is the root-mean-square amplitude between $d/2.5+2T$ and 300~s. We required at least 20 signal and 50 noise samples. For continuous phase arrivals, we applied a third-order 1--15~Hz Butterworth filter. The local SNR compares mean-square amplitudes from 0 to 1.5~s after the pick and from 3.0 to 0.5~s before it, on the vertical component for P and averaged over both horizontal components for S.

For the displays in Fig.~\ref{fig:probe}a--d, we multiplied the positive-frequency spectrum at frequency $f$ by $\exp[-(fT-1)^2/(2\times 0.125^2)]$ for each period $T$ and took the modulus of the inverse transform. We divided each envelope by the maximum on the unmodified record at that period. The models received the time series.

For the injection experiments we smoothed each dispersion curve, leaving gaps in place. We used the same period-dependent noise amplitudes in both experiments. In the first, the probability of corrupting a label was independent of the waveform. In the second,
\begin{equation}\label{eq:corruption}
P(C_j=1\mid x)=\operatorname{logistic}\bigl(a_{sjp}-2z_j(x)\bigr),
\end{equation}
where $z_j$ is the training-standardised log signal-to-noise ratio and the intercept $a_{sjp}$ sets the corruption rate in partition $s$ at period $j$ and setting $p$. In both experiments the reference amplitude was the upper-decile cutoff of the original absolute residuals at each period (Supplementary Tables~\ref{si:tab:injected} and \ref{si:tab:injected-range}). For the waveform intervention we removed the 30--45~s band, removed the same energy at 5--15~s in a paired control, or randomised phase while preserving the amplitude spectrum. We repeated waveform preprocessing and used identical initial draws for each condition. We compared paired retention rates on the same paths (Supplementary Section~\ref{si:sup:probes}).

For the dispersion and earthquake comparisons we computed 95\% bootstrap intervals from 500 resamples. The sampling unit was a geometry cluster for dispersion ranking, a group of overlapping neighbourhoods for local scatter, a physical path component for tomography and an earthquake for arrival and location comparisons. We used the same draws for methods evaluated on the same observations. Prediction intervals for measurements and source ellipsoids follow from the respective probability models.

\subsection{Two-step physics-informed inversion}
We split 8,699 North China paths into 7,783 fitting paths and 916 withheld paths. The eight periods use the same split. The flow supplies uncertainty scales for the archived velocities $c_i$. A fixed cut keeps $W_i/m_i\leq0.05$ and an adaptive cut keeps the narrowest 90\% of fitting observations at each period. For continuous weighting we convert the absolute interval width $W_i$ to a normalised slowness scale $s_i=c_0 W_i/[2\Phi^{-1}(0.95)m_i^2]$ at reference speed $c_0$. We set $w_i=s_i^{-2}/\langle s^{-2}\rangle$ separately at each period and use $w_i=1$ for equal weights or retained paths after screening.

For each station pair, a ray PINN \cite{raissi2019pinn,waheed2021pinneik} samples the $0.25^\circ$ trial slowness grid $(1+u)/c_0$ along and across the great circle and predicts 12 sine coefficients for a path with fixed endpoints. Following Fermat's principle, we take the shorter of the bent and great-circle travel times as $T_i(u)$ and fit $u$ at each period by minimising
\begin{equation}\label{eq:tomography}
\sum_i w_i\left(\frac{c_0 T_i(u)/L_i-c_0/c_i}{0.02}\right)^2+10^2\|Gu\|^2+\|u\|^2 ,
\end{equation}
where $L_i$ is the station separation and $G$ takes adjacent-node differences. We held the reference speed, smoothing and damping fixed across fits and predicted withheld velocities as $L_i/T_i$ (Supplementary Figs.~\ref{si:fig:rf-short} and \ref{si:fig:rf-long}). For the contamination test we set the target injection rate to 20\% and evaluated predictions against the smooth reference on withheld paths (Supplementary Table~\ref{si:tab:pred-contaminated}).

Let $A_{ij}$ be the path-average coefficient of ray $i$ at node $j$, with $w_i=0$ for excluded rays. For the support maps we counted a retained reference path at node $j$ when $A_{ij}>10^{-5}$. We selected the slowest supported node in the equal-weight 40~s map and followed the same station pairs across all four treatments. We plotted their great circles and compared diagonal information $\sum_i w_i A_{ij}^2$ for continuous and equal weights across the grid (Fig.~\ref{fig:tomography}b,c). We set the effective ray count to zero at unsampled nodes and elsewhere compute
\[
D_{ij}=w_i A_{ij}^2,\qquad N_{\mathrm{eff},j}=\frac{(\sum_i D_{ij})^2}{\sum_i D_{ij}^2}.
\]

From the local phase speeds and period mask, the depth PINN predicts shear speeds in five layers and a halfspace, with a common $V_P/V_S$ ratio. Its loss penalises differences between the input phase speeds and the fundamental Rayleigh speeds obtained from the first zero of the free-surface traction determinant, with a quadratic penalty on the model parameters. Across 23,184 profiles, the maximum absolute phase-speed difference from the independent Dunkin calculation in disba \cite{disba,herrmann2013} was 0.0042~m/s. We required ten reference paths per node and at least four common periods per profile (Supplementary Fig.~\ref{si:fig:rf-depth}). We compared the phase and shear velocities over the corresponding common sites (Supplementary Tables~\ref{si:tab:pred-observed} and \ref{si:tab:depth-obs}). To measure sensitivity to injected errors, we differenced each shear-velocity field from its own uncontaminated fit using the same weights and periods (Supplementary Section~\ref{si:sup:tomo}).

\subsection{Continuous waveforms and event association}
The PNSN-v3 phase picker, pretrained for mainland China by Cai et al. \cite{cai2025pnsn}, scanned overlapping windows of continuous SeismicX-Cont recordings from California for 8--14 November 2021. We passed all 539,151 P and 929,334 S picks with peak probability at least 0.10 to REAL \cite{zhang2019real}. We used a homogeneous velocity model with P and S velocities of 6.2 and 3.5~km/s. The horizontal search extent was $0.6^\circ$ with a spacing of $0.03^\circ$. We tested depths of 0--20~km at 4~km intervals. We required at least four P picks and two S picks, with both phases at one or more stations. Picking, association and relocation proceeded without the reference catalogue. All methods used the same initial REAL candidates and picks (Supplementary Table~\ref{si:tab:continuous-daily}).

The pick-centred timing flow uses the pretrained PNSN-v3 encoder with a symmetric 24.01~s crop centred on the picked sample. We crop before demeaning, normalising and encoding. We pool decoder and phase-probability features in ten bins over the central 5.01~s, and append the centre probability and phase identity. No feature measures position in the continuous record. From the 128,689 event-window CEED readings \cite{zhu2025ceed} in Supplementary Table~\ref{si:tab:ceed-partitions}, we excluded 1,221 in groups overlapping the November test week, 7,370 more than 5~s from the target and 176 with a competing same-phase arrival, leaving 83,193 training, 17,916 validation and 18,813 calibration arrivals. All remaining picks supported the full 24.01~s crop. Earthquake groups, shared traces and waveform hashes stayed in a single partition. We repeated the width calculation on 200 translated segments. The scalar flow learns the distribution of $\operatorname{asinh}[(t_{\rm catalogue}-t_{\rm pick})/(0.25~{\rm s})]$. We transported the 0.05, 0.50 and 0.95 standard normal quantiles in 24 fourth-order Runge--Kutta steps and transformed the endpoints and median back to seconds \cite{liu2023rectified}. Each nominal 90\% interval is anchored at the original pick. Its phase-specific conformal scale uses the larger required expansion on the side containing the reference arrival. An early continuous sample from July 2019 sets the transfer scale before evaluation in the November 2021 week.

\subsection{Repeated phase picks on the same waveform}
We trained the phase-score flow with three seeds on 61,429 three-component CREDIT-X1local records, using 51.2~s windows at 100~Hz. Readers submitted 374 interpretations of 24 seismograms from earthquakes held out from training. Each record received 12--18 readings. We used one primary time per submitted reading when the reader marked the target phase as present and placed it inside the model window. We required at least two such times per record. We repeated the analysis with the readers who completed all 24 records. For each draw we took the highest peak of the target phase family with score at least 0.1 anywhere in the window. We measured the span from the 5th to the 95th percentile of these times for each seed with at least 16 detections and took the median span across seeds. We compared it with the same percentile span of the readers' primary picks for the specified phase. We resampled the 12 original record pairs 20,000 times (Supplementary Fig.~\ref{si:fig:reader-choices} and Supplementary Table~\ref{si:tab:reader-peaks}).

For Fig.~\ref{fig:measurement}b we averaged all 64 S curves sample by sample. In each draw we selected the strongest local maximum with score at least 0.1 within 1~s of the maximum of this mean. We used the selected peaks to calculate the median peak height and the 5th and 95th percentiles of peak time. We then averaged just the curves with a selected peak, keeping each on the original recording clock. For each mean we report its maximum over time. We centred the two displayed horizontal components separately and divided both by their joint maximum absolute amplitude in the display window. For Figs.~\ref{fig:readers}, \ref{fig:monitoring} and \ref{fig:physical} we show the records through a zero-phase third-order 1--15~Hz Butterworth filter, scaling each displayed trace to unit peak amplitude.

We used the mean over all draws to identify alternative onsets. We kept up to two peaks per phase in descending order of score, requiring a score of at least 0.1 and a separation of at least 0.5~s. For northern California CEED records we used one trained model without refitting. Each eligible reference arrival counted once if either peak lay within 0.5~s. We resampled earthquakes 10,000 times for the paired change in match rate (Supplementary Section~\ref{si:sup:readers}). The continuous REAL experiment used the original PNSN-v3 picks throughout.

\subsection{Catalogue recall and candidate screening}
We matched REAL candidates to catalogue earthquakes within each UTC day, allowing differences of up to 3~s in origin time and 30~km in epicentral position. Among one-to-one assignments with the largest number of matches, we chose the one with the smallest sum of squared time and distance differences, each normalised by its tolerance. Because absolute locations depend on the velocity model, we kept each candidate's origin, picks and catalogue assignment fixed for the first comparison (Fig.~\ref{fig:monitoring}a--c and Supplementary Table~\ref{si:tab:review}). If a candidate was removed, its match could not pass to another candidate.

For a full timing width $W_i$ in seconds, we set $\sigma_i=W_i/[2\Phi^{-1}(0.95)]$ and used a common travel-time error of 0.20~s. The score for a candidate with pick set $\mathcal P$ was $Q=\sum_{i\in\mathcal P}q_i$, where $q_i=(\sigma_i^2+0.20^2)^{-1}$ in s$^{-2}$. The common error limits the contribution of a very narrow pick. The score uses timing widths for all assigned phases, including those with no catalogue reading. We retained all candidates at or above the highest threshold that preserved at least 98\% of the initial matches on the full-week curve. We applied the same rule to the number of distinct stations, the number of picks, mean precision and the other summed scores. Ties entered together. We evaluated transfer separately, setting the summed precision threshold from 8--10 November alone and applying it unchanged to 11--14 November. For the comparison at fixed pick count, we paired every matched candidate with every unmatched candidate of the same count and scored each tie as one half.

With calibration from July 2019, the local rectified-flow intervals contained 92.78\% of P and 83.92\% of S readings in November 2021 (Supplementary Table~\ref{si:tab:ranking}). We assessed prediction at a withheld station separately (Supplementary Section~\ref{si:sup:automatic}).

We report the surviving matches as a fraction of all 266 catalogue earthquakes (recall) and of the 218 earthquakes matched before screening (retention). Review workload is the number of candidates retained. We used two indicators of false alarms. We counted candidates without a catalogue match and, separately, candidates whose REAL origin fell in a UTC hour with no catalogued earthquake. Both counts can include small earthquakes below the catalogue detection threshold.

\subsection{Alternative scores and source assignment}
We summed native peak probabilities and local waveform signal-to-noise ratios, including a comparison with each amplitude ratio capped at 20. An additional classifier used the same local encoder and CEED partitions. Its positive windows contained a catalogue arrival. Negative examples came from offsets on the same trace that excluded labelled phases. We trained the classifier by binary cross-entropy and tested its score alone and in combination with the native probability. A decreasing isotonic fit to absolute timing error followed by phase-specific conformal scaling converted each classifier score to a timing interval.

For Fig.~\ref{fig:monitoring}d we started with the same REAL groups, refitted the sources and repeated the one-to-one matching (Supplementary Section~\ref{si:sup:catalogue}). We compared the smallest review sets reaching each of four recovery targets. Different selections could match different catalogue earthquakes at the same count. SeismicX Location C++ approximates travel times in the one-dimensional ak135 model \cite{kennett1995ak135}. The fixed-error fit assigned 0.50~s to each phase. After screening individual picks, we required the remaining arrivals to meet the original phase and station criteria. We compared scores based on residual RMS, phase-specific residual probabilities and Student-$t$ weights. The robust locator \texttt{bayes\_location} \cite{yu2025bayeslocation} uses travel-time tables for the Southern California Hadley--Kanamori and Northern California Gradient models. We also repeated the matching with tolerances of 2~s and 20~km (Supplementary Fig.~\ref{si:fig:full-ranks} and Supplementary Tables~\ref{si:tab:strict-n} and \ref{si:tab:silent-n}).

\subsection{Location from earthquake-centred windows}
For the Ferndale sequence and the regional sample we selected the highest peak for each phase in each 120~s station record. These models had access to the position of the pick in the window (Supplementary Section~\ref{si:sup:context} and Supplementary Table~\ref{si:tab:local-position}). NonLinLoc \cite{lomax2000} used the Northern California Gradient model, a P-to-S velocity ratio of 1.78 and a common travel-time error of 0.10~s. Fixed errors were 0.10~s for P and 0.20~s for S. The hard screen raised the minimum picker score from 0.10 to 0.50. All weighted fits kept the original automatic picks and assigned them standard deviations of at least 0.01~s, obtained by dividing the full calibrated width about each pick by $2\Phi^{-1}(0.95)$. For the confidence baseline we mapped the peak score to absolute error by phase before calibration. We compared each fit with the fixed-error fit on events located by both. The reference epicentres came from ComCat for Ferndale and CEED for the regional sample. We also constrained the arrival search using a catalogue origin (Supplementary Fig.~\ref{si:fig:location} and Supplementary Table~\ref{si:tab:association-window}). Supplementary Tables~\ref{si:tab:ceed-location} and \ref{si:tab:regional-transfer} give the paired changes and event counts for each setting.

\subsection{Calibration and physical interpretation}
We calibrated one dispersion period or arrival at a time. Joint regions constructed from the rectified-flow draws contained 82.85\% of observed curves at a nominal 90\% (Supplementary Section~\ref{si:sup:data}).

We evaluated timing coverage against individual readings and source coverage against catalogue hypocentres. In the regional sample, event-window flow intervals contained 96.22\% of P and 93.96\% of S arrivals (Supplementary Table~\ref{si:tab:regional-timing}). Nominal 90\% source ellipsoids enclosed 13.3\% of catalogue hypocentres with flow weights, 19.5\% with fixed errors and 21.9\% with manual picks (Supplementary Table~\ref{si:tab:regional-transfer}). Narrower timing intervals contract the ellipsoid. A systematic travel-time error can displace its centre, with the displacement depending on station geometry. We evaluated sensitivity to the timing window using the spread of the native picker scores (Supplementary Tables~\ref{si:tab:native-temporal-width} and \ref{si:tab:pmf-window-loc}).

Transfer requires calibration readings exchangeable with the target population and an independent check of coverage. A systematic mode error can produce tightly clustered phase velocities. Conversely, poor representation of unusual paths in the training sample can lead to broad intervals. Downweighting those paths increases the influence of regularisation and can attenuate a real velocity anomaly. We report both the number of crossings and the distribution of their weights (Supplementary Fig.~\ref{si:fig:ray-information}).

\subsection{Computational cost and scaling}
The dispersion flow used 1,011,233 parameters and trained in 772.20~s. The local timing flow added 19,681 parameters to the 450,485-parameter picker.

We timed inference on one RTX 5090 with CUDA 12.8. After five warm-up batches we synchronised the device before and after each of five complete passes and report the median time per input. With PyTorch 2.11.0, 12 Euler steps took 2.977~ms per correlation for 512 dispersion curves (16,829 correlations, batches of 128, eight correlations per integration batch) and 1.345~ms per 51.2~s record for 64 pairs of P and S score curves (5,122 records, batches of 16). These times include encoding and sampling from waveforms in GPU memory. Data transfer, calibration, quantile estimation and peak selection were outside the timed passes.

On stored features for 203,633 picks on 8 November 2021, the local flow took 2.595~s (12.743~$\mu$s per pick in batches of 2,048 with PyTorch 2.8.0), including normalisation and interval scaling. Scanning and saving features for 497 stations took 849.13~s with other days running concurrently.

\subsection{AI-assisted preparation}
OpenAI Codex assisted with analysis-script development, reproducibility checks and language editing under author supervision. The authors reviewed the analyses, references and manuscript and take responsibility for the work.
\FloatBarrier
\section*{Data availability}
\begingroup\small\raggedright\urlstyle{same}
The North China correlations and dispersion measurements are available in SeisDispFusion-NCF (\url{https://doi.org/10.57967/hf/9114}) at \url{https://huggingface.co/datasets/cangyeone/SeisDispFusion-NCF}, revision \nolinkurl{1c93243311b39bd255b7c9d4072fa4779cda3045}. The original waveforms are held by the China National Seismic Network (CNSN, \url{https://doi.org/10.11998/SeisDmc/SN}) and ChinArray (\url{https://doi.org/10.12001/ChinArray.Data}).

SeismicX-Cont provides the continuous waveforms and reference arrivals at \url{https://www.modelscope.cn/datasets/cangyeone/SeismicX-Cont}, revision \nolinkurl{74a8220e38b5ea57fb7d88805b27feeb4a7a4dcd}. CEED/NC is distributed at \url{https://www.modelscope.cn/datasets/cangyeone/Seismic-AI-Data}, revision \nolinkurl{8bd010332f8a1c0b6b396fdb0a7ebc78e988923f}. The Ferndale reference hypocentres are available from USGS ComCat at \url{https://earthquake.usgs.gov/data/comcat/}. CREDIT-X1local (\url{https://doi.org/10.11998/IESDC.SEIS.D03MOD20230001}) provides the seismograms used in the reader study at \url{https://www.esdc.ac.cn/article/125}. Supplementary Section~\ref{si:sup:readers} gives the anonymised reader comparisons. The accompanying source data include record-level spans and match counts for each training run.

\section*{Code availability}
The reference dispersion models, weights and reproduction scripts are publicly available at \url{https://huggingface.co/cangyeone/ncf-annotation-distributions}, revision \href{https://huggingface.co/cangyeone/ncf-annotation-distributions/tree/5524427ebbde271584b54ccf17f5961a389708f9/nature_communications_20261210}{\nolinkurl{5524427ebbde271584b54ccf17f5961a389708f9}}. The public PNSN-v3 picker and weights are at \url{https://github.com/cangyeone/pnsn/tree/1f955f4d8cffbc5c43584f02ef14a0da2b0aeb6b}. The SHA-256 digest of the inference weights is \nolinkurl{900dbf785d39b16fcaab5f53d04adddf6796b47f7aec17929abc6e7cfa5b2ddb}.

We used \texttt{bayes\_location} at \url{https://github.com/cangyeone/bayes_location}, commit \nolinkurl{00f18c4b65412fe559ba9eef68bfb1ee0933ab06}, and SeismicX Location C++ at \url{https://github.com/cangyeone/seismicx-location-cpp}, commit \nolinkurl{700f93e089625aba23ce02651dc275f0b65e0f72}. Supplementary Section~\ref{si:sup:archive} lists the source arrays and scripts used to reproduce the figures (Supplementary Table~\ref{si:tab:archive}). The accompanying figure sources include the rectified-flow perturbations, candidate rankings, local timing intervals and scripts for the six figures. The dispersion checkpoint has SHA-256 \nolinkurl{4c1f19dba03a691a6e552737dcf46b9f723e7b4863d510310f721d2595dec6dd}. We will deposit the code, weights and source data in Zenodo with a permanent DOI upon acceptance.\par
\endgroup\par
{\setstretch{1}\fontsize{9.4}{10.4}\selectfont\setlength{\parskip}{0pt}
\let\NCbibliography\thebibliography
\renewcommand{\thebibliography}[1]{\NCbibliography{#1}\setlength{\itemsep}{0pt}}
\urlstyle{same}\providecommand{\urlprefix}{}

}
{\small\setstretch{1}\setlength{\parskip}{2pt}
\begin{samepage}\section*{Acknowledgements}
We thank all readers who marked the arrivals, including the 13 experts from the China Earthquake Administration. This work was supported by the General Program of the National Natural Science Foundation of China and the Director's Fund of the Institute of Geophysics, China Earthquake Administration (Grant No. DQJB25B43).

\section*{Author contributions}
Z.Y. conceived the study, developed the continuous-monitoring and arrival-uncertainty methods, and wrote the first draft. X.L. developed the surface-wave dispersion dataset and the dispersion uncertainty experiments. Y.C. contributed the PNSN-v3 phase picker and the continuous-waveform analysis.

\section*{Competing interests}
The authors declare no competing interests.\par\end{samepage}}

\clearpage
\newgeometry{margin=23mm}
\setstretch{1}
\setcounter{secnumdepth}{3}
\setcounter{tocdepth}{2}
\setcounter{section}{0}
\setcounter{figure}{0}
\setcounter{table}{0}
\setcounter{equation}{0}
\renewcommand{\thesection}{S\arabic{section}}
\renewcommand{\thefigure}{S\arabic{figure}}
\renewcommand{\thetable}{S\arabic{table}}
\renewcommand{\theequation}{S\arabic{equation}}
\renewcommand{\theHsection}{supp.\arabic{section}}
\renewcommand{\theHfigure}{supp.\arabic{figure}}
\renewcommand{\theHtable}{supp.\arabic{table}}
\renewcommand{\theHequation}{supp.\arabic{equation}}
\pdfbookmark[0]{Supplementary Information}{supplement}
\begin{center}
{\LARGE\bfseries Supplementary Information\par}
\medskip
{\large Matching uncertainty representations to decisions in automated seismology\par}
\medskip
Ziye Yu, Xin Liu and Yuqi Cai
\end{center}
\addtocontents{toc}{\protect\setcounter{tocdepth}{2}}
{\fontsize{9.05}{9.65}\selectfont\setlength{\parskip}{0pt}\tableofcontents}

\clearpage\section{Data, partitions and measurement distributions}\label{si:sup:data}

\subsection{North China path population}
The archive contains the nonnegative lags of correlations sampled at 5 Hz. We detrended each 1,501-sample waveform, divided it by its population standard deviation and added three padding samples for the patch encoder. We partitioned connected sets of station-pair aliases and path geometries together. This kept reciprocal paths and repeat extractions in the same set while allowing a station to occur on different paths in different sets. At periods with no velocity label the waveform contributed only to reconstruction.

\subsection{Sampling and screening dispersion curves}
We reconstructed masked waveform patches for eight epochs and continued for 100 epochs with a rectified-flow loss plus 0.1 times the reconstruction loss. A Transformer encodes 47 patches of 32 samples with width 128, two layers and four attention heads. Queries on a 49-period grid extract one feature vector per period. Three residual convolutions with 64 channels and kernel length five couple the interpolated velocities across periods. We standardised $\log(c/3)/0.2$ at each period with the training mean and standard deviation. Missing coordinates enter neither the period convolutions nor the loss during training. All 51,409 waveforms contributed to reconstruction in every epoch. The 29,018 labelled waveforms supplied 681,422 velocity measurements.

Each stage used AdamW, batches of 256, weight decay $10^{-4}$, a unit gradient norm limit and a cosine learning rate from $3\times10^{-4}$ to $4.5\times10^{-5}$. We selected epoch 47 by the lowest validation continuous ranked probability score, averaging within curves first and using 16 fixed draws. Training used seed 20261115. Calibration and test sampling used seeds 20261124 and 20261125. We generated all 36 periods from 5 to 40~s for every input. The 38,158 calibration labels set the period scales, with a pooled scale below 100 readings. Coverage of nominal 90\% intervals rose from 75.10\% to 90.38\% and median relative width after calibration was 3.53\%.

The 5\% cutoff admitted 396,743 of 605,844 waveform--period pairs, of which 180,919 had recorded velocities. We never filled gaps with model values. The median absolute residual across all labels was 0.0229~km/s. The highest tenth of absolute residuals within period accounted for 7.70\% of retained labels and 21.94\% of excluded labels. These residuals use the rectified-flow median. The two halves of the 512 draws gave different decisions on 6.05\% of all pairs when evaluated separately with the same calibration.

\subsection{Joint spread of the rectified-flow draws}
At the observed periods of each curve we used half of the 512 calibrated draws to estimate the log-velocity mean and covariance. We added $10^{-6}$ times the average marginal variance to each diagonal element. The other half supplied the 90th percentile of the squared Mahalanobis distance. The resulting ellipsoids contained 7,619 of 9,196 observed curves (82.85\%). The calibration targets one period at a time. We did not fit an additional scale to these joint regions.

\subsection{Common measurements for the model comparisons}
We evaluated the same test measurements under each model. Table~\ref{si:tab:si-config} specifies the comparison models. Table~\ref{si:tab:si-model-pooled} reports their agreement over all periods, and Table~\ref{si:tab:baseline-period} gives the coverage and widths at each period.

\subsection{Calibration within periods}
For each calibration reading, we divided the absolute deviation from the predicted median by the predicted half-width on that side of the median, both in log velocity. We applied a single scale factor to both half-widths at each period. The constant-width model uses a separate residual scale for each period and assigns it to every path.

\subsection{Coverage of measurements and complete curves}
We counted each labelled period once when assessing marginal coverage. The 215,856 readings came from 9,196 curves. To assess joint coverage we evaluated all recorded periods on a curve together. The nominal 90\% joint region from the rectified-flow draws contained 7,619 curves (82.85\%, Supplementary Fig.~\ref{si:fig:cal-compare}).

\section{Wave packets, neighbouring paths and known errors}\label{si:sup:probes}

\subsection{Physical intervention and residual ranking}
We kept the original 7,063 measurements on 2,132 paths outside an independent operational waveform-CNN selection. The original selection (Table~\ref{si:tab:ranking}) used relative widths at most 0.05 (35--40~s), with a nested subset of 1,701 measurements on 641 paths at most 0.04. These masks specify the records only. The rectified flow supplied all widths before and after intervention. Its original 5\% rule retained 3,998 of the 7,063 measurements. Removing 30--45~s energy left 3,480, compared with 4,000 after attenuating the same energy at 5--15~s. The difference was $-7.36$ percentage points ($-8.05$ to $-6.66$, 500 paired path resamples). In the narrow subset, the median ratios to the original width were 1.048 and 1.000, respectively. Randomising phase preserved the amplitude spectrum. Pooling the four realisations gave a median ratio of 1.062 in the narrow subset.

Selecting by the rectified flow itself before intervention gave 14,160 measurements on 4,522 paths outside the same operational selection. Target removal retained 12,478 and equal-energy attenuation retained 14,105, a difference of $-11.49$ percentage points ($-12.10$ to $-10.93$). We reused 512 latent draws for each waveform across conditions (seed 20261125) and randomised phases with seeds 2026111600--2026111603. The A401--A605 display uses the first phase realisation for the trace and all four for the widths.

To separate waveform information from differences in the number of labels across periods, we computed an AUC within each of the 36 periods and averaged them with equal weight. Table~\ref{si:tab:si-old-auc} gives the comparison.

\subsection{Propagation alignment and independent neighbourhoods}
We resampled the 53 groups of paths that share neighbours to estimate uncertainty in the rank correlation (Table~\ref{si:tab:neighbor-def}). For the residual benchmark we resampled the 339 geometry clusters. Each comparison used 500 paired resamples.

We paired endpoints in the station order that minimised their maximum separation and found the lag giving the highest positive waveform correlation. In Supplementary Fig.~\ref{si:fig:nearby}, a 5~s shift brings the neighbouring waveforms into alignment. We selected neighbours before examining intervals or velocity labels. No central path had more than seven eligible neighbours under the primary definition. With a limit of ten neighbours, ranking by correlation or by distance in the encoder representation therefore selected identical paths.

\subsection{Different definitions of nearby measurements}
At each period, three or more available labels define a local scatter estimate. We divided the difference between their upper and lower empirical quantiles by their median. The main definition gives 3,335 measurements for 128 centres in 53 shared-path groups. Wider endpoint bounds change both the Earth volume sampled and the number of connected groups. An independent check ranks neighbours by positive waveform correlation alone.

\subsection{Matched-amplitude injection controls}
The two label injection experiments (Table~\ref{si:tab:injected}) used the same rates and amplitudes. Each realisation is a separate random draw of the injected noise. We assigned errors at random in the first experiment and preferentially to records with low band signal-to-noise ratios in the second. In both, the upper-decile residual at each period set the Gaussian noise amplitude. We excluded the central measurement when calculating the reference velocity from neighbouring paths. Computing the AUC separately at each setting removes the contribution of differences in width between settings.

\subsection{Magnitude of injection and period-specific agreement}
Pooling settings allows scores to separate records exposed to different noise amplitudes. We therefore also report the median and range of the AUCs computed within individual settings for each error mechanism. For the comparison between probability models, we calculated agreement separately at each period. Source Data give the individual realisations and periods.

\section{Surface-wave inversion with physics-informed networks}\label{si:sup:tomo}
\subsection{Reference paths and the ray calculation}
The 8,699 paths comprise 7,783 fitting and 916 prediction paths. No path component crosses the split. A path enters only those periods with a measurement. The grid has $42\times59$ nodes at $0.25^\circ$ spacing from $107.75^\circ$ to $122.25^\circ$ E and $33.75^\circ$ to $44.00^\circ$ N. The reference speed is the training median at each period. The original internal validation set fixed smoothing at 10 and damping at 1 before screening.

A variational network trained on Fermat travel time predicts 12 sine coefficients for transverse offsets from a great circle. The endpoints remain fixed. Three hidden layers of 128 hyperbolic tangent units use 17 samples along the reference path, neighbouring log velocities, station coordinates and path length. Averaging the predictions in both directions with the parity of each mode enforces reciprocity. We integrated slowness by Simpson quadrature over 64 segments, interpolating log velocity bilinearly. The smaller of the curved and reference travel times enters the loss and the withheld predictions. The ray network stays fixed. At each trial velocity field it recomputes the paths.

Each of the 120 fits started at the uniform reference speed. We used preconditioned limited-memory BFGS with automatic differentiation, a strong Wolfe line search and a limit of 100 iterations. The preconditioner uses the normal matrix for the weighted reference paths with the same smoothing and damping. Only the 5~s equal-weight fit to smooth curves reached the iteration limit. With a ceiling of 300 iterations the withheld RMS changed by less than 0.001~m/s. Homogeneous-field and reciprocal travel times agreed with their respective targets to relative errors below $4\times10^{-7}$.

\subsection{Path selection and prediction}
We used one set of calibrated rectified-flow widths for all comparisons. The adaptive cut retains the ceiling of 90\% of available fitting paths, breaking width ties by path index. A separate signal-to-noise screen drops the lowest finite ratios to match the fixed cut. We kept paths without an SNR measurement. At 40~s, 87 such paths exceed the fixed cut's 29. A node has support when at least ten fitting paths each contribute more than $10^{-5}$ to the normalised path average there, using the same reference geometry throughout.

\subsection{Withheld velocities and map structure}
We compared predictions on the same withheld paths within each period (Table~\ref{si:tab:pred-observed}). The maps use the support of each fit, so a gap marks a loss of ray crossings (Figs.~\ref{si:fig:rf-short} and \ref{si:fig:rf-long}).

\subsection{Controlled perturbation of the fit}
For the waveform-dependent injection we used the same smooth reference curves and Gaussian perturbations as in the 20\% experiment at unit amplitude (seed 202611231). We changed only the fitting velocities. The clean and contaminated predictions both target the smooth reference on the withheld paths. We kept each scheme's masks and weights identical across the two fits. For the known-variance comparison we assigned precision proportional to $[0.02^2+I_i(c_0\tau_p/y_i^2)^2]^{-1}$, where $I_i$ flags an injected error, $y_i$ is the clean speed and $\tau_p$ is the injected standard deviation. We normalised continuous weights to unit mean at each period.

At 40~s, the fixed cut removed 72 of the 78 perturbed fitting measurements. It also removed 262 of the 285 unaffected measurements. Flow weighting kept both groups. The 20~s change in prediction RMS for weighting relative to equal weights was $-0.38$~m/s (95\% interval $-0.68$ to $-0.12$~m/s) after injection.

\subsection{Inverting the local dispersion curves}
The intersection of supported periods across the equal, fixed, adaptive and weighted fits gives 1,656 common locations. Known-variance weights use all paths. Of the common locations, 94 have four periods, 274 have five, 687 have six and 601 have seven. The SNR comparison ends at the map stage. We used the same local periods for every depth comparison.

At each site the input consists of eight speeds relative to the reference profile in units of 0.15~km/s, with zero for unsupported periods, and eight presence indicators. The network has two 64-unit hidden layers with hyperbolic tangent activations. Its seven outputs $z$ are bounded by $8\tanh(\cdot/8)$. Five layers of thickness 3, 7, 10, 15 and 20~km overlie a halfspace. Densities are 2.50, 2.65, 2.75, 2.90, 3.10 and 3.30~g/cm$^3$. The reference shear speeds $b$ are 2.90, 3.30, 3.55, 3.80, 4.05 and 4.45~km/s. With logistic function $\sigma$ we set
\[
 V_S=1.8+3.2\,\sigma\left(\log\frac{b-1.8}{5-b}+0.40\,Lz_{1:6}\right),\qquad V_P/V_S=1.68+0.20\,\sigma(z_7).
\]
Here $LL^\top$ has entries $\exp(-|d_i-d_j|/20)$ for depths $d=(1.5,6.5,15,27.5,45,70)$~km. We propagated the two decaying elastic modes from the halfspace to the surface. The first zero of the surface traction determinant gives the fundamental Rayleigh speed. We differentiated the root implicitly and minimised the sum of squared phase residuals in units of 0.02~km/s plus $\|z\|^2$ at each site. Each treatment had its own weights with identical initialisation (seed 20261215). We used 600 Adam steps with cosine decay from 0.004 to 0.00008. Independent forward calculations with the Dunkin method in disba agreed to within 0.0043~m/s across 23,184 profiles and eight periods.

Repeating the depth inversions from two further initialisations (20261216 and 20261217) gave smaller RMS changes with flow weights than with equal weights in every layer. For all three initialisations the largest reduction occurred at 3--10~km. With seed 20261215 the reduction was 0.0015--0.0076~km/s across the five layers down to 55~km. On the original data the weighted and equal-weight maps correlated at 0.952--0.990 across periods and 0.959--0.978 across depth layers.

\section{Continuous California monitoring and catalogue recovery}\label{si:sup:catalogue}

\subsection{Direct associations across the test week}
We ran the PNSN-v3 picker of Cai et al., pretrained for mainland China, continuously for seven days. REAL required four P picks, two S picks and at least one station with both phases. We first consulted the reference catalogue after association. In the primary comparison we fixed all 218 original matches, which form the denominator for relative recovery. In the comparisons below we matched the refitted sources to the catalogue again. Uncatalogued microearthquakes can contribute to the review list during the 48 hours without a catalogue origin.

\subsection{Continuous scores and pick-level thresholds}
The second classifier uses 19,553 trainable parameters above the same pretrained local encoder used by the rectified-flow timing model (19,681). Positive windows contain the reference arrival. Negative offsets within the same trace avoid all labelled phases. The scalar confidence can be summed across picks. Alternatively, a decreasing isotonic relation between confidence and absolute timing error followed by held-out calibration converts it to seconds. Continuous scores use the original associated pick set. Single-pick screens require refitting and checking the minimum network after removal.

\subsection{Catalogue recovery after refitting}
For this comparison we rematch each refitted list to the catalogue. We maximise the number of one-to-one matches within 3~s and 30~km, then minimise the normalised time and epicentral differences among assignments. Retention counts use candidate earthquakes, whereas recovery counts distinct reference sources. The exact match count can exceed a target when candidates tie or a discrete pick cut changes several viable networks at once.

\subsection{Tighter source matching}
At tolerances of 2~s and 20~km the original blind REAL search matched 212 of 266 catalogue earthquakes before source refitting. Holding those origins and assignments fixed, the rectified-flow screen retained 209 of the 212 matches (Supplementary Section~\ref{si:sec:fixed-strict}). Refitting changes the estimated origin times and locations. A new one-to-one assignment at the same tolerances recovered 214 matches for summed rectified-flow precision.

\subsection{Review workload without a reference origin}
Counts use the UTC hour of the original REAL candidate. The time span and baseline of 4,960 candidates are identical for all scores. Table~\ref{si:tab:silent-n} also gives the cutoffs for the separate four-station test.

\section{Earthquake-centred records and source attribution}\label{si:sup:context}

\subsection{Ferndale and regional test populations}
For each 120~s record sampled at 100~Hz, we selected the highest scoring P and S arrivals separately. We sampled 42 earthquakes per month from the period before the Ferndale mainshock, independently of the automatic picks. We used CEED origins for this regional sample and ComCat origins for the Ferndale week. The event-centred windows provide a known target source at multiple stations. We classified an automatic pick more than 1~s from its target as a competing arrival if it lay within 0.50~s of the same phase from another catalogued earthquake at that station. For the waveform example we selected the ordered pair of earthquakes with the most stations meeting this criterion for P, breaking ties by ascending event identifier. For the six stations in Fig.~6b and Supplementary Fig.~\ref{si:fig:source-traces}c, we used the same 24.01~s pick-centred flow as in continuous monitoring. The separate local control in Supplementary Fig.~\ref{si:fig:location} uses a 1.01~s crop. During development we excluded a pick when a same-phase arrival from another event lay within 0.50~s of it and was no further from the pick than the target within half a sample (0.005~s).

\subsection{Position and probability-profile substitutions}
The full-record heads had access to the time of the predicted peak within the event window, twenty pooled probability bins and local decoder features. Replacing one group of features by its phase-specific typical value keeps the actual waveform and picked time unchanged. On 102 readings that coincide with another earthquake, fixing the position feature reduces the median flow width from 38.10 to 0.28~s (Supplementary Fig.~\ref{si:fig:rival}b). Holding only the probability bins fixed gives 33.34~s.

\subsection{Native score spread and pick-centred timing}
The temporal interquartile range uses the normalised PNSN-v3 phase score over either the full search interval or a window centred on the automatic pick. Each phase and window receives its own held-out scale factor. The smallest half-width is half a sample. The AUC uses the largest tenth of absolute automatic-pick errors in the phase. Varying the window distinguishes multiple peaks elsewhere in a record from timing spread around a single arrival.

\subsection{Ferndale earthquake locations}
NonLinLoc uses the Northern California Gradient model, $V_P/V_S=1.78$ and a common forward timing error of 0.10~s. Fixed picking errors are 0.1~s for P and 0.2~s for S. Weighted solutions use the same travel-time tables. At the mainshock the hard screen leaves three arrivals on two stations. Fixed-error and continuous-weighting fits use the same eight automatic arrivals.

\subsection{Regional timing and earthquake geometry}
Of 504 regional earthquakes before the mainshock, the fixed-error fit located 503 and the hard cut retained 470. The P90 epicentral error was smaller for the hard cut than for flow weighting when each was evaluated on its own set of events. Restricting each comparison to events also located with fixed errors gave paired reductions of 0.37~km for the cut and 1.42~km for flow weighting. The change was concentrated in the upper tail. The median changed by $+0.07$~km under flow weighting, with a paired interval of $[-0.05,0.21]$~km.

\subsection{Source assignment and ellipsoid containment}
A timing interval encloses a single catalogue reading. A source ellipsoid encloses a catalogue hypocentre if its squared Mahalanobis distance from the expected three-dimensional source is at most $\chi^2_{3,0.90}$. For the same earthquakes, we compared ellipsoid volumes using $\sqrt{\det \Sigma}$, where $\Sigma$ is the three-dimensional location covariance. The proportionality factor is common to all solutions at fixed probability. Travel-time bias shared by multiple stations displaces the centre of the ellipsoid. One-sided geometry amplifies that shift. A known catalogue origin and a theoretical time window offer a control on assignment. We picked the largest eligible phase maximum within this window and used fixed timing errors in the locator.

\subsection{An arrival shared by two earthquake windows}
The six vertical seismograms in Supplementary Fig.~\ref{si:fig:source-traces} show why a precise pick can have a large residual relative to the earthquake used to cut a window. At each station the later P onset follows the moveout of the second earthquake. The station order gives the distance from the first earthquake.

\section{Archive versions and reproduction files}\label{si:sup:archive}

Table~\ref{si:tab:archive} lists the measurement and location resources. For Fig.~3, \path{experiments/rf_intervention.py} generates the perturbed records and \path{experiments/check.py} computes the paired responses. For Figs.~4 and 6, \path{experiments/rf_local.py} supplies the local intervals and \path{experiments/week.py} generates the review curves. Source Data provide the inversion errors, depth changes, receiver operating characteristic coordinates, per-setting and per-period values, and source arrays for the figures.

\section{From individual readings to candidate earthquakes and ray paths}\label{si:sup:automatic}
\subsection{Measurement precision and event selection}
For the dispersion curves in Supplementary Fig.~\ref{si:fig:stats}a we resampled the 339 path clusters. We used the same 28,021 measurements for all five waveform models. The period-specific reference assigned one width to every path at each period. For arrivals we resampled earthquakes, using 195 events for P and 196 for S. We assessed timing uncertainty on continuous picks paired with catalogue readings at the same station. The event score includes all arrivals assigned by REAL, whether or not a catalogue reading exists for each one.

\subsection{Fixed associations and transfer across days}

For the fixed associations in Fig.~4a--c of the main text, REAL made 171,062 arrival assignments, including 226 repeated assignments across candidates. We counted each candidate once. The 218 matched candidates accounted for 7,704 picks and the 17,526 unmatched candidates for 163,358. Pairing each matched candidate with every unmatched candidate of the same pick count gave 35,526 pairs. See Table~\ref{si:tab:review} for the within-count comparison.

We set the transfer threshold using only the 61 catalogue matches from 8--10 November. The 60th largest summed rectified-flow precision fixed the cutoff at 116.86~s$^{-2}$ (rounded). We applied the unrounded value to 11--14 November without adjustment. It retained 154 of 157 matches and 164 of the 1,972 candidates in hours without a catalogue event. The later days played no part in choosing this threshold. Its value happened to equal the score of the 214th match in the separate full-week ranking.

\subsection{Which catalogue matches were lost?}\label{si:sec:fixed-strict}
Four matches fell below the summed precision threshold. Their phase counts were 5 P and 3 S on 9 November, 4 P and 6 S on 11 November, 6 P and 5 S on 13 November and 4 P and 3 S on 14 November. With the original REAL origins and catalogue assignments fixed at 2~s and 20~km, the unchanged rectified-flow screen retained 209 of 212 matches. Table~\ref{si:tab:strict-n} instead rematches after source refitting. Source Data give the identifier, measurements and decision for every candidate.

\subsection{Source refitting and prediction at an omitted station}
For Fig.~4d of the main text we refitted the sources and repeated one-to-one matching. For each target we took the shortest review list that reached at least that match count. We set the two thresholds to recover 214 catalogue events each. The catalogue earthquakes matched can differ between the two lists. With the original REAL assignments, summed rectified-flow precision retained 1,589 candidates at the 98\% target. With the refitted sources and a new assignment it retained 1,584 (Supplementary Table~\ref{si:tab:primary-n}). At 214 matches, the refitted RMS and Student-$t$ selections recovered 213 and 212 of the original matches, respectively. The additional matches came from other catalogue earthquakes.

To measure prediction at an omitted station, we used arrivals from all other stations to fit the source and compared the predicted times with catalogue readings (Table~\ref{si:tab:primary-n}).

\subsection{How many rays contribute at each node?}
We use the same reference geometry in all fits. For normalised precision $w_i$ and great-circle path coefficient $A_{ij}$, set $D_{ij}=w_i A_{ij}^2$, with zero for discarded paths. We compare the diagonal information and effective counts for these reference rays,
\[
 I_j=\sum_i D_{ij},\qquad N_{\mathrm{eff},j}=\frac{(\sum_i D_{ij})^2}{\sum_i D_{ij}^2}.
\]
The count is zero when no path contributes. This diagnostic holds the geometry fixed as rays bend in the inversion. The comparison uses all nodes originally supported by ten or more reference rays. At 40~s the median effective counts were 7.54 for equal weights, 7.62 for continuous weights, 7.00 for the adaptive cut and 1.27 for the fixed cut. The median ratio of weighted to equal information was 0.94 (10th--90th percentiles 0.73--1.40). At 20~s, the median effective count rose from 31.59 to 43.54 with weighting. The withheld RMS prediction error fell from 24.85 to 24.57~m/s (paired change $-0.28$~m/s, 95\% interval $-0.52$ to $-0.05$). At 15~s the errors were 20.14 and 20.19~m/s (Supplementary Table~\ref{si:tab:pred-observed}).

\section{Reader disagreement and alternative phase arrivals}\label{si:sup:readers}
\subsection{Repeated readings of the same seismogram}
The 24 \href{https://doi.org/10.11998/IESDC.SEIS.D03MOD20230001}{CREDIT-X1local} records came from 24 earthquakes and 24 stations. We paired records of the same phase family at similar distances across the lowest and highest signal-to-noise quartiles defined on training data. Each distance range (below 50~km and at least 200~km) contained three P and three S pairs. Two low signal-to-noise records were chosen for double peaks in the model output. We also analysed the remaining ten pairs separately.

Readers examined each 180~s record for Pg, Pn, Sg and Sn. We matched submissions by record identifier because the display order varied by reader. We received 374 submissions through 23 anonymous accounts. Twelve accounts contributed all 24 records and 11 contributed 86 further readings. We excluded 52 drafts. Of the 374 responses for the specified phase, 317 marked it present, 34 absent and 23 uncertain. One positive response lacked a time. On one Pg record all 16 reported times preceded the 51.2~s model window. The remaining 300 picks (148 P and 152 S) covered 23 records, with 2--18 picks per record.

For the two local spans in Supplementary Table~\ref{si:tab:reader-peaks}, we anchored the search to the highest peak of the mean curve or to its nearest peak within 1~s of the catalogue time. In each draw we took the strongest peak within 1~s of the anchor. For the Pg record in Fig.~2b of the main text, including switches between onsets widened the model span from 0.310 to 1.558~s. The 14 reader picks spanned 0.854~s.

Full-window correlations were 0.864 for P (11 records) and 0.699 for S (12 records). Omitting one reader at a time gave 0.572--0.785. Excluding the Sn record with only two picks gave 0.778. Using the median absolute difference between pairs of picks on each record gave $\rho=0.751$. We took the median peak time for each eligible seed and then the median across seeds. This time fell within 0.5~s of the median reader pick on 14 of 23 records (median absolute difference 0.165~s, Supplementary Fig.~\ref{si:fig:reader-choices}).

\subsection{Generating and scoring alternative arrivals}
We trained the curve model on 61,429 CREDIT-X1local records with manual arrivals. Earthquake identifiers were disjoint between training and testing. We drew random 5,120-sample windows containing an annotated arrival. P and S targets each took the pointwise maximum of Gaussian pulses centred at the corresponding arrivals, with a standard deviation of 0.10~s. We set the target to zero for a phase absent from the window.

The encoder takes three demeaned components and their first differences, each divided by its root-mean-square amplitude. It groups eight consecutive samples into channels before applying a stack of dilated convolutions. The flow interpolates between standard Gaussian noise $z_0$ and the two target curves $y$ as $z_t=(1-t)z_0+ty$, with $t$ uniform on $[0,1]$. A conditional network predicts the endpoint $\hat y$ from $z_t$, $t$ and the waveform features. We minimised the mean squared endpoint error divided by $\max(1-t,0.1)^2$, with an auxiliary binary cross-entropy loss on the encoder output. Their respective weights were 100 and 4. Each run used 6,000 AdamW updates, batches of 48 and a learning rate that decayed from 0.0018 to 0.00018 on a cosine schedule. At inference, 12 equal Euler steps with velocity $(\hat y-z_t)/(1-t)$ gave one P and one S score per sample.

Each training seed (20260609, 20260610 and 20260611) produced 64 draws per record. Peaks required a score of at least 0.1 and a separation of at least 0.5~s within a phase family. Draws without a peak counted as misses and supplied no time. All three seeds met the minimum of 16 detections on 22 records. Two seeds met it on the remaining Sn record. The highest peak of the mean curve matched 199, 196 and 206 of the 300 picks within 0.5~s for the three seeds, respectively. Including the second peak raised the counts to 232, 238 and 236. Each pick counted at most once per seed. The 12 complete sets contributed 230 comparable picks. In this subset the second peak added 27, 34 and 23 matches. After excluding both pairs selected for double peaks from the full sample, it added 22, 31 and 22 matches among 248 picks.

For the BK.KNEE example in Fig.~1b of the main text, we distinguished the height of a peak in an individual draw from the height of the mean curve. In each draw we took the strongest S peak with score at least 0.1 within 1~s of the maximum of the mean S curve. Of 64 draws, 32 met this criterion, two had a peak only outside the neighbourhood and 30 had no qualifying S peak anywhere in the window. We computed the median height and the time span using the 32 local detections. The dashed curve averages those 32 draws without aligning their peaks. The navy curve includes all 64 draws, each with its original scores at every time sample.

For Supplementary Table~\ref{si:tab:ceed-second-peak} we applied the first model (seed 20260609) to the regional and Ferndale records in Supplementary Section~\ref{si:sup:context}. We took 51.2~s starting 10~s into each eligible three-component record. We required exactly one archived arrival of the phase family in the window and a manual pick for that arrival from the target event. Windows without a model peak stayed in the denominator. The additional peaks included 85 P and 144 S candidates that yielded no new match. These counts describe alternatives at a station before association. The REAL comparison in Supplementary Section~\ref{si:sup:automatic} used one set of original picks.

\clearpage
\section*{Supplementary Figures}\addcontentsline{toc}{section}{Supplementary Figures}

\begin{figure}[H]\centering
\includegraphics[width=1\linewidth,height=.76\textheight,keepaspectratio]{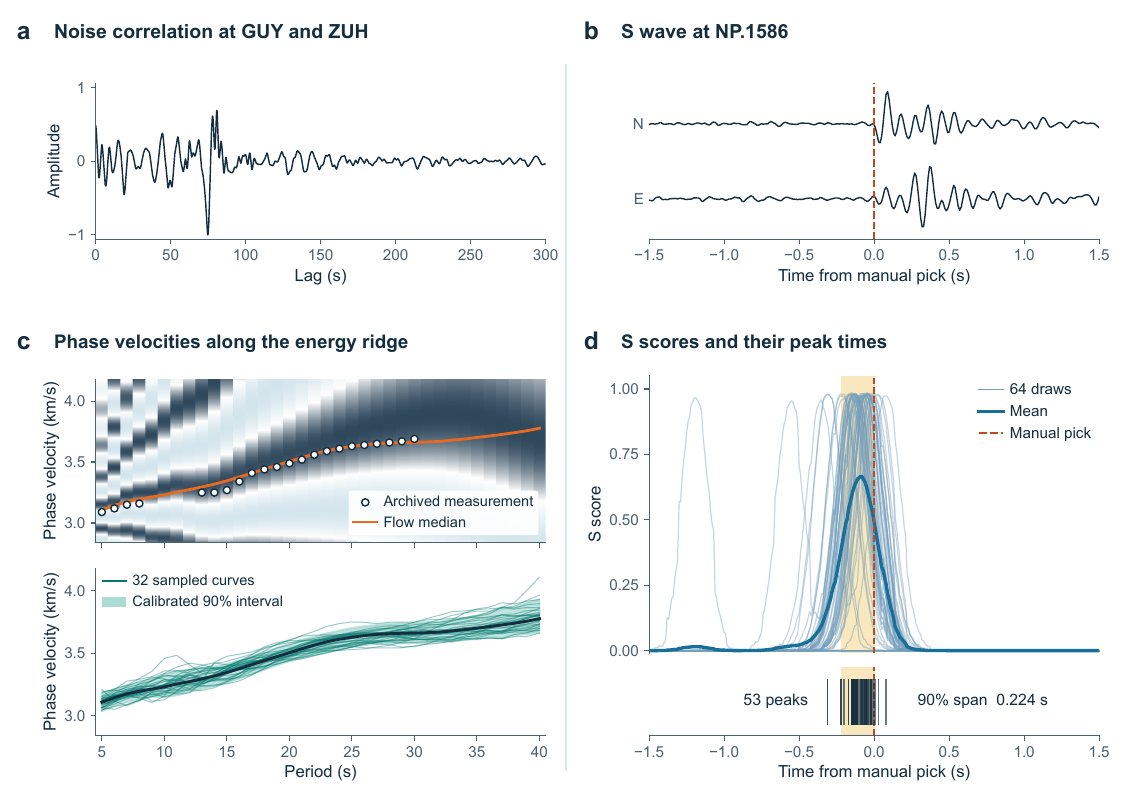}
\caption{\textbf{Sampling preserves the shape of a dispersion curve and the timing of individual pulses.}
\textbf{a,b}, Ambient-noise correlation between GUY and ZUH in North China and horizontal components of an S wave at NP.1586 in northern California.
\textbf{c}, The archived dispersion image locates the measured velocities (circles) along the energy ridge. The flow takes the waveform in \textbf{a} as input. Orange and black curves give the same median. Thin curves show 32 of 512 draws, with the calibrated marginal 90\% interval in green.
\textbf{d}, Each light curve gives the S score through time for one draw. The blue line averages all 64 draws. A tick marks the strongest peak of score at least 0.1 within 1~s of the maximum of the mean curve in each qualifying draw. Ticks at the same time overlap. Gold spans the 5th to 95th percentiles of the 53 peak times. Zero marks the manual pick.}\label{si:fig:draw-examples}
\end{figure}

\begin{figure}[H]\centering
\includegraphics[width=1\linewidth,height=.76\textheight,keepaspectratio]{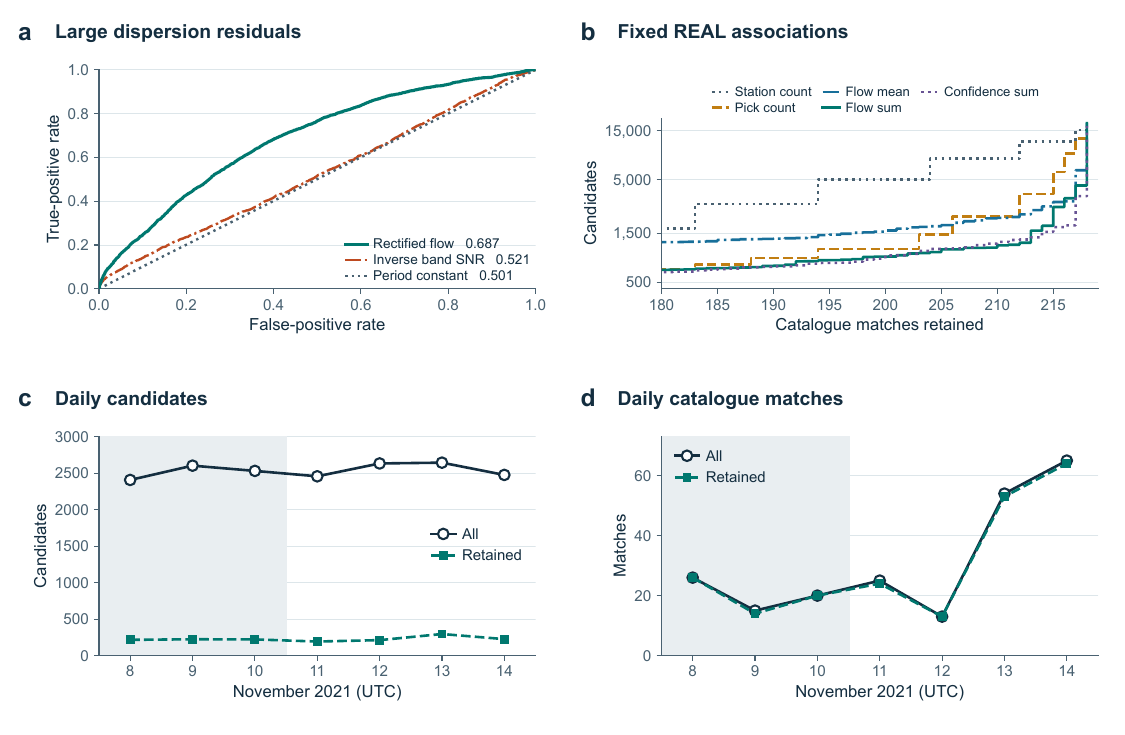}
\caption{\textbf{Ranking dispersion residuals and earthquake candidates.}
\textbf{a}, Receiver operating characteristic curves for the largest tenth of absolute residuals at each period using the common reference in Table~\ref{si:tab:ranking}. Numbers give the area under each curve on the same records.
\textbf{b}, Fixed REAL associations ranked by station count, pick count, mean or summed rectified-flow precision, or summed native confidence. Ties enter together.
\textbf{c,d}, Daily candidates and catalogue matches before and after applying the cutoff on summed rectified-flow precision. Shading marks the three days used to choose the cutoff.}\label{si:fig:stats}
\end{figure}

\begin{figure}[H]\centering\includegraphics[width=\linewidth]{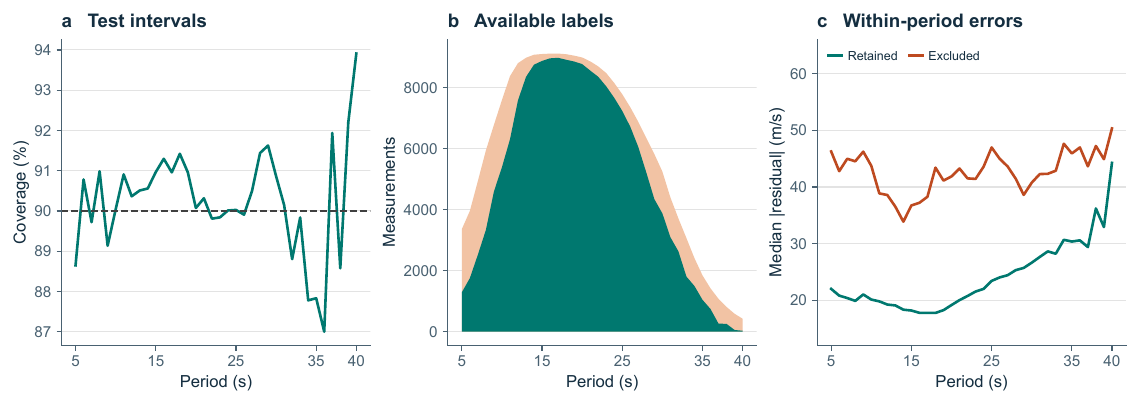}\caption{Calibrated intervals on the full test sample. \textbf{a}, The dashed line marks 90\% marginal coverage. \textbf{b}, Counts retained (teal) and excluded (orange) at 5\% relative width. \textbf{c}, Median absolute differences between the flow median and archived readings within each group.}\label{si:fig:screen}\end{figure}

\begin{figure}[H]\centering
\includegraphics[width=\linewidth,height=.748\textheight,keepaspectratio]{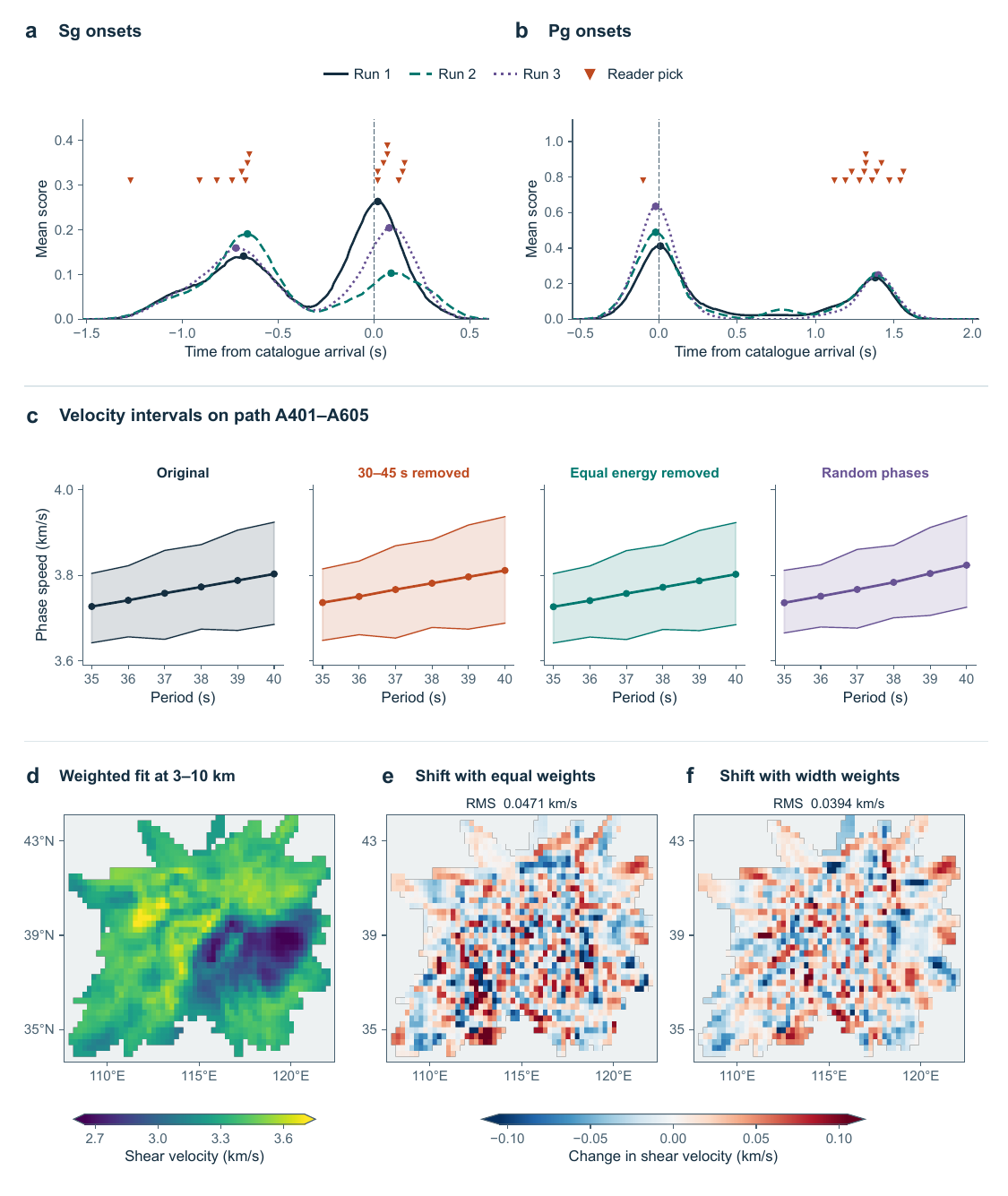}
\caption{\textbf{Alternative onsets, velocity intervals and changes in the depth model.}
\textbf{a,b}, Each line averages 64 score curves from one training run on the Sg and Pg records in Fig.~2a,b. Dots mark the two highest peaks, triangles show manual picks and the dashed line marks catalogue time. The higher Sg peak switches between the two onsets. All three runs favour the earlier Pg onset.
\textbf{c}, Median phase velocities and calibrated marginal 90\% intervals for the four inputs in Fig.~3a--d of the main text.
\textbf{d}, Shear velocity at 3--10~km from the fit across periods with continuous weights.
\textbf{e,f}, Change from each clean fit after adding errors to the fitting measurements. Both root-mean-square changes use the same 1,656 sites. Grey cells lie outside the shared area.}\label{si:fig:details}
\end{figure}

\begin{figure}[H]\centering
\includegraphics[width=\linewidth]{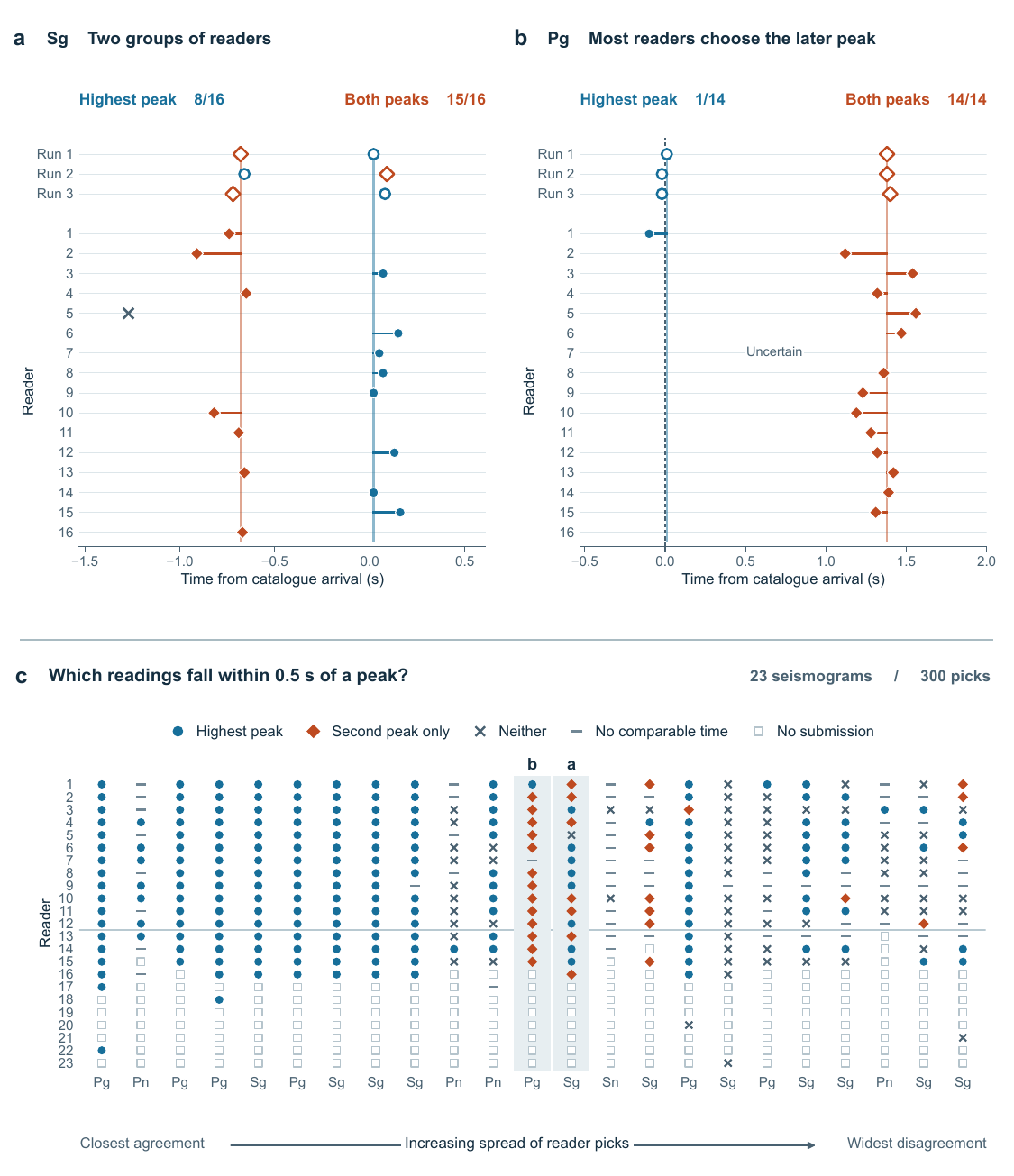}
\caption{\textbf{Reader choices on the original time axis.} \textbf{a,b}, The two highest peaks of each mean curve and the individual readings for the Sg and Pg examples. Segments connect readings to a peak within 0.5~s, with priority given to the higher peak. \textbf{c}, Rows follow the same anonymous accounts across records. The line separates complete and partial sets. In the matrix, dashes mark submissions without a comparable time and open squares mark missing submissions. Columns follow the spread of picks, with letters marking the examples above. Match symbols and counts use the first run.}\label{si:fig:matrix}
\end{figure}

\begin{figure}[H]\centering
\includegraphics[width=1\linewidth,height=.76\textheight,keepaspectratio]{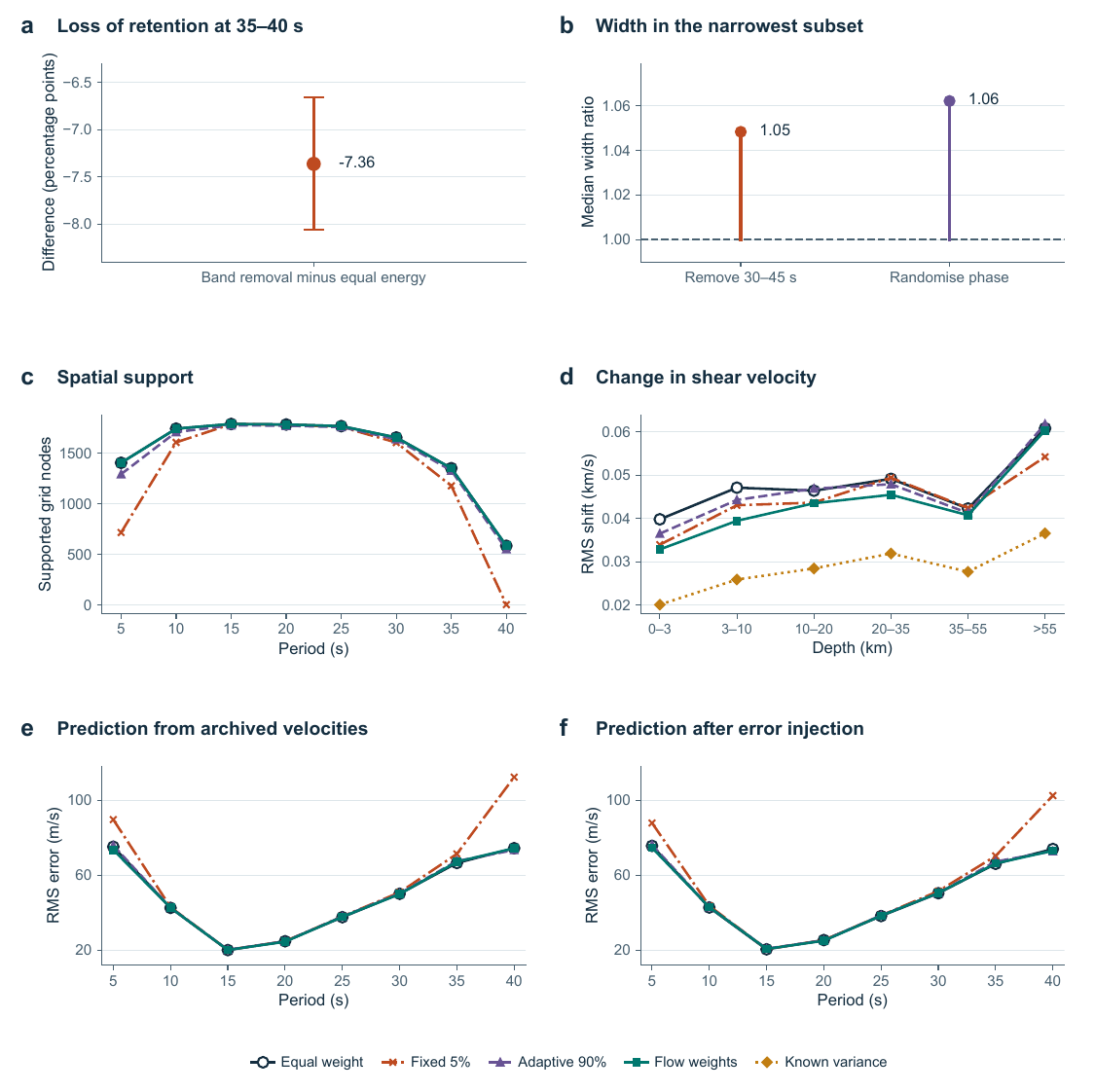}
\caption{\textbf{Spectral perturbations and the spatial cost of removing measurements.}
\textbf{a}, Difference in retention between the target-band and equal-energy interventions for 7,063 measurements on 2,132 paths using the rectified flow, with a 95\% paired path-cluster interval.
\textbf{b}, Median ratio of perturbed to original width for 1,701 measurements in the fixed narrow subset defined in Supplementary Section~\ref{si:sup:probes}. The dashed line marks unchanged width.
\textbf{c}, Supported nodes by period. The curves for equal and continuous weights coincide.
\textbf{d}, RMS change in shear velocity from the corresponding clean fit at 1,656 common sites. The known-variance control uses the variance of the injected errors.
\textbf{e,f}, Prediction errors on withheld paths for the archived velocities and after injecting errors in the fitting data. In \textbf{f}, targets are the smooth, uncontaminated velocities. The same screens and weights apply in both panels.}\label{si:fig:disp-controls}
\end{figure}

\begin{figure}[H]\centering
\includegraphics[width=\linewidth,height=.76\textheight,keepaspectratio]{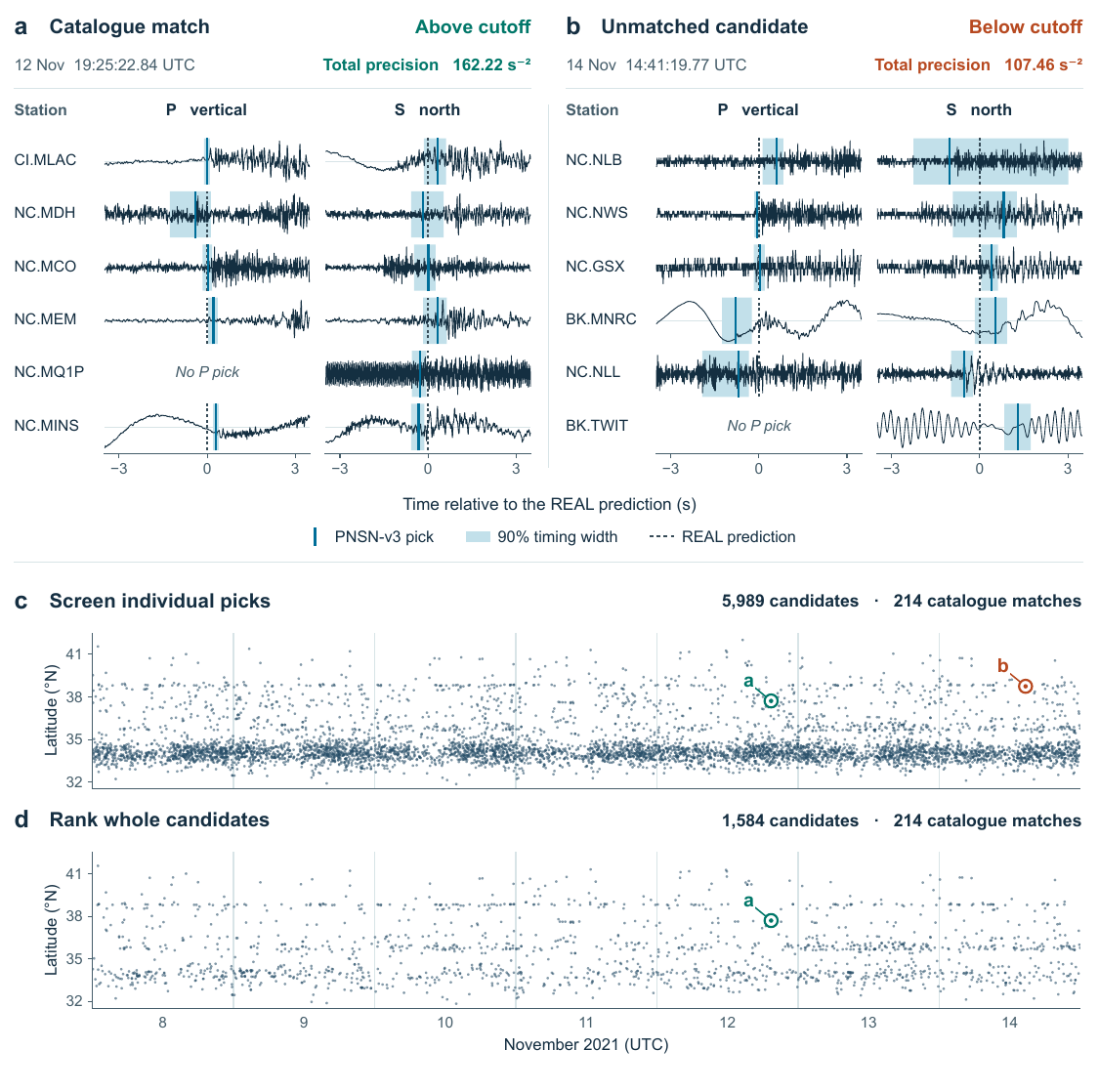}
\caption{\textbf{Waveforms behind the two review decisions in Fig.~4 of the main text.}
\textbf{a,b}, Each candidate has five P and six S picks at six stations. Time is relative to the REAL prediction for each arrival. Each trace is scaled to its own peak amplitude. Shading spans the nominal 90\% rectified-flow timing width around each pick. Summed precision places \textbf{a} above and \textbf{b} below the 116.86~s$^{-2}$ cutoff. We held the example pair fixed across timing models.
\textbf{c,d}, Each point gives the fitted origin time and latitude of a candidate retained for review in California. Circles locate the examples above. After refitting and one-to-one catalogue matching, the two lists each recovered 214 earthquakes over the week. Daily match counts differed.}\label{si:fig:review-traces}
\end{figure}

\begin{figure}[H]\centering
\includegraphics[width=1\linewidth,height=.76\textheight,keepaspectratio]{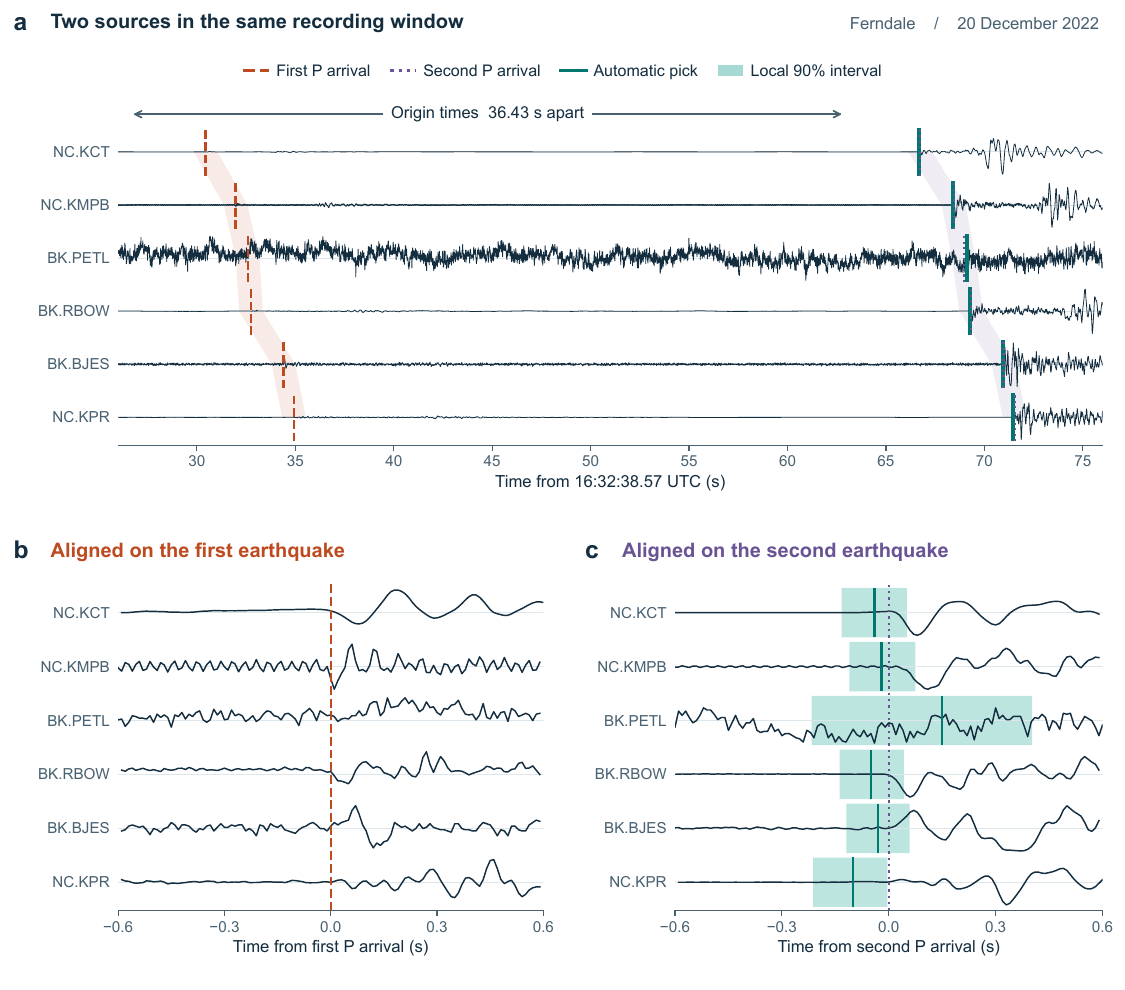}
\caption{\textbf{All six stations record a precise arrival from the later earthquake.}
\textbf{a}, Vertical records at Ferndale for earthquakes nc73821756 and nc73821761 on 20 December 2022. The shaded strips follow the two sets of catalogue P arrivals across stations ordered by distance from the first source. The arrow spans the origin times. We selected the ordered pair with the most stations recording a competing P pick.
\textbf{b,c}, The same records aligned on each catalogue P arrival. Each trace is normalised to its own peak absolute amplitude within each panel. Green intervals in \textbf{c} give the nominal 90\% timing range from the pick-centred rectified flow using 24.01~s of waveform.}\label{si:fig:source-traces}
\end{figure}

\begin{figure}[H]\centering\includegraphics[width=\linewidth,height=0.49\textheight,keepaspectratio]{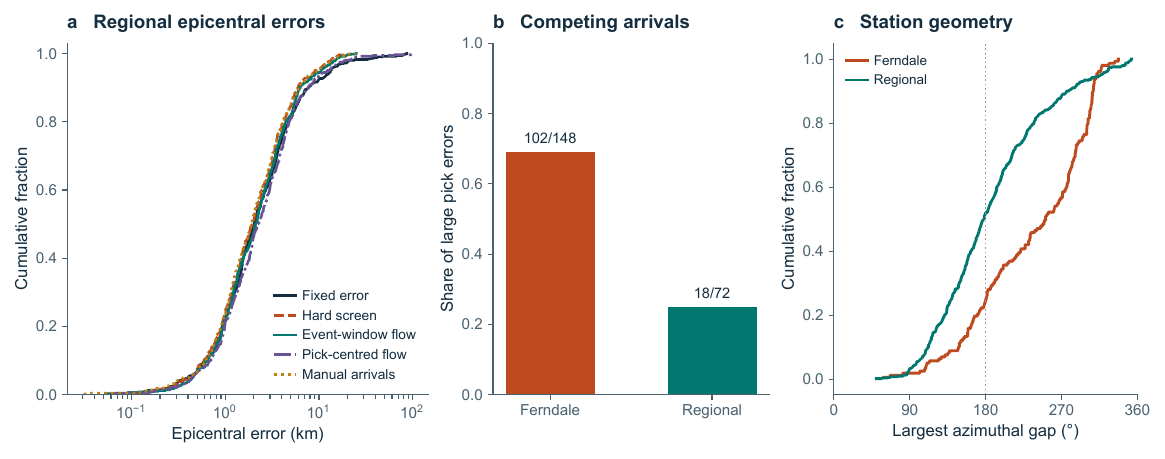}\caption{Regional epicentral errors and azimuthal gaps compared with Ferndale. Among the large phase residuals, 102 of 148 at Ferndale and 18 of 72 in the regional sample coincide with a competing catalogue arrival.}\label{si:fig:regional-competing}\end{figure}

\begin{figure}[H]\centering
\includegraphics[width=1\linewidth,height=.76\textheight,keepaspectratio]{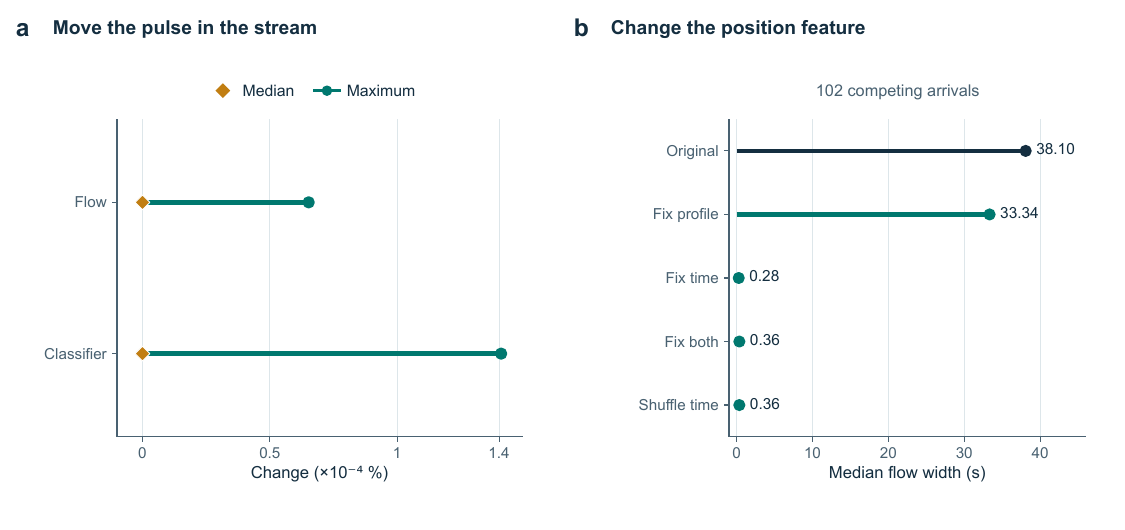}
\caption{\textbf{Local timing and source assignment respond differently to pick position.}
\textbf{a}, Median and maximum changes after moving a pulse by up to 10~s in each of 200 segments. For the local flow we plot the absolute change as a percentage of the original width. For the classifier we plot $100|\Delta p|$ on the full probability scale, with a maximum of $1.41\times10^{-4}\%$.
\textbf{b}, Median event-window flow width for the 102 competing arrivals at Ferndale. We replaced the probability profile, the pick position or both by phase-specific typical values. The last row shuffles the position feature. The original waveforms and automatic picks are unchanged.}\label{si:fig:rival}
\end{figure}

\begin{figure}[H]\centering\includegraphics[width=\linewidth,height=0.47\textheight,keepaspectratio]{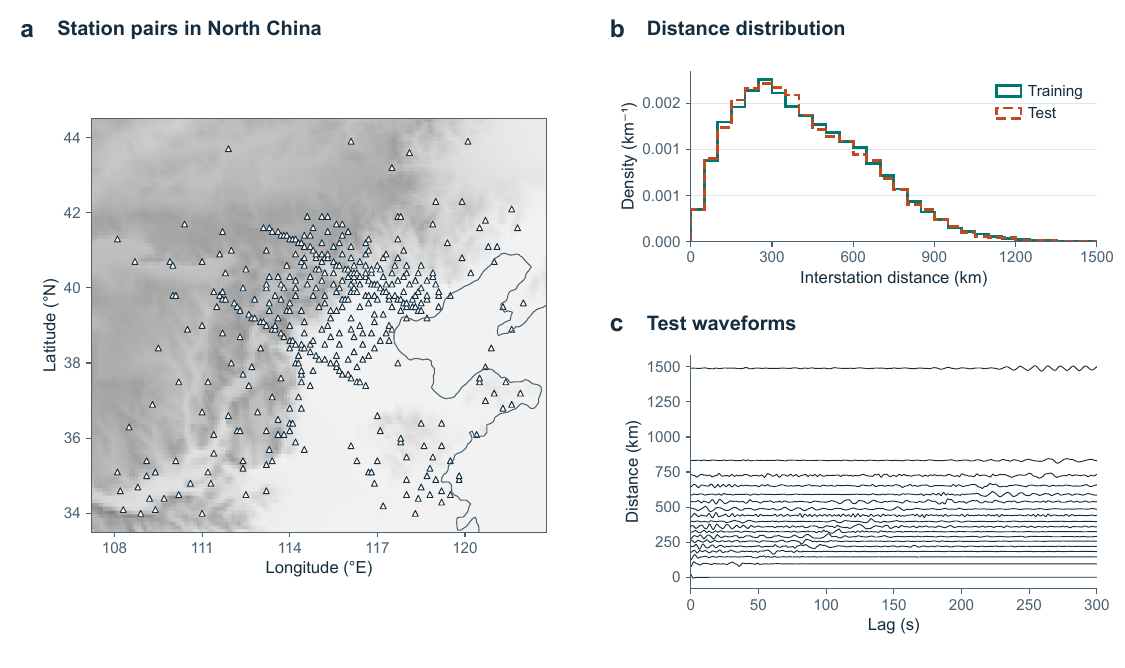}\caption{North China station geometry, path lengths and representative waveforms across the distance range. Triangles denote stations. The shaded relief uses the 6~arcmin SRTM15 grid. We drew 18 waveforms at evenly spaced ranks of test distance, independent of screening.}\label{si:fig:array}\end{figure}

\begin{figure}[H]\centering\includegraphics[width=\linewidth,height=0.68\textheight,keepaspectratio]{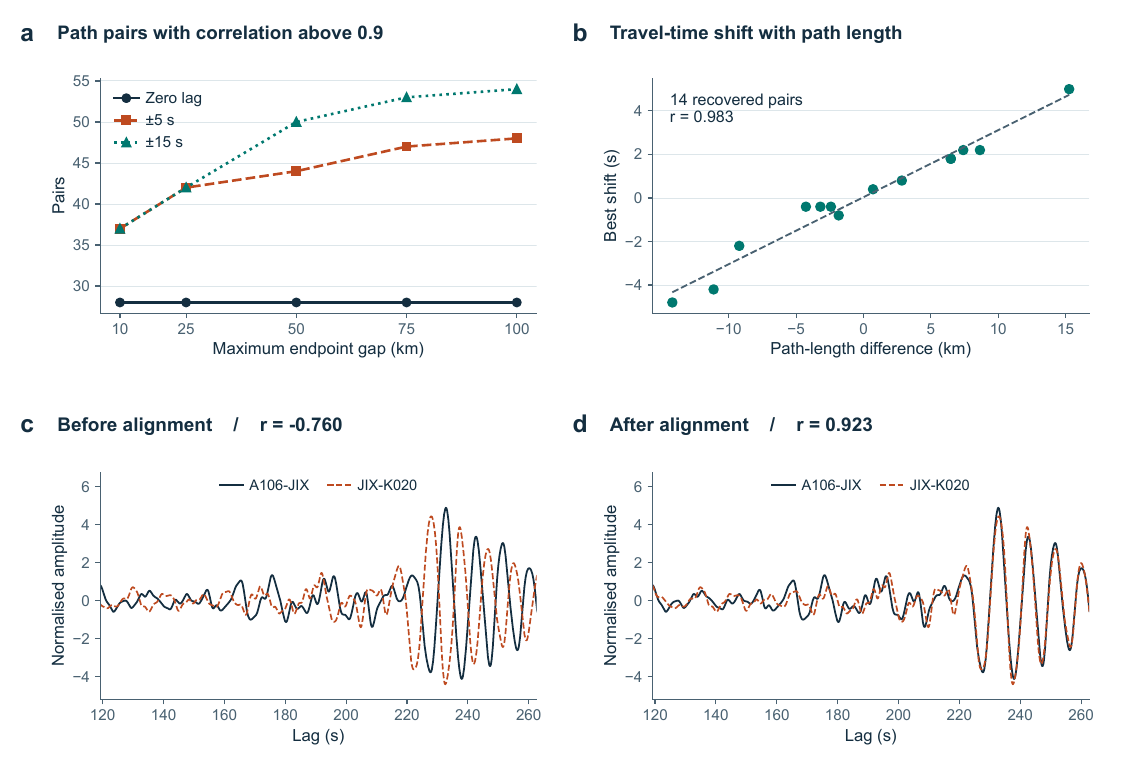}\caption{Effect of path-length differences on correlation and the corresponding time shift. Among the 14 recovered pairs the example has the largest gain in correlation. The fitted slope is 0.308~s/km. We offset the dashed trace by the lag that maximises correlation within 5~s.}\label{si:fig:nearby}\end{figure}

\begin{figure}[H]\centering\includegraphics[width=\linewidth,height=0.51\textheight,keepaspectratio]{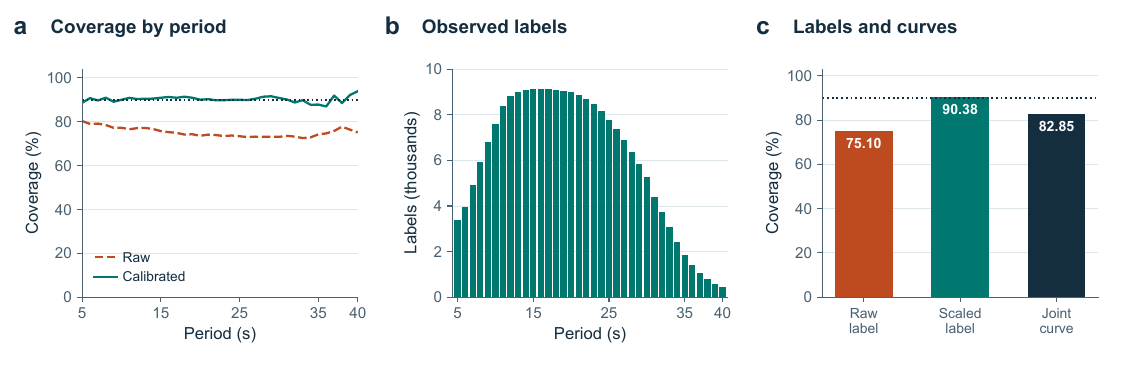}\caption{Held-out coverage with rectified flow. \textbf{a}, Raw and calibrated 90\% marginal coverage by period. \textbf{b}, Test measurements contributing to each estimate. \textbf{c}, Coverage before and after scaling each marginal interval and coverage of the joint region on whole observed curves. The dotted lines mark 90\%.}\label{si:fig:cal-compare}\end{figure}

\begin{figure}[H]\centering\includegraphics[width=\linewidth]{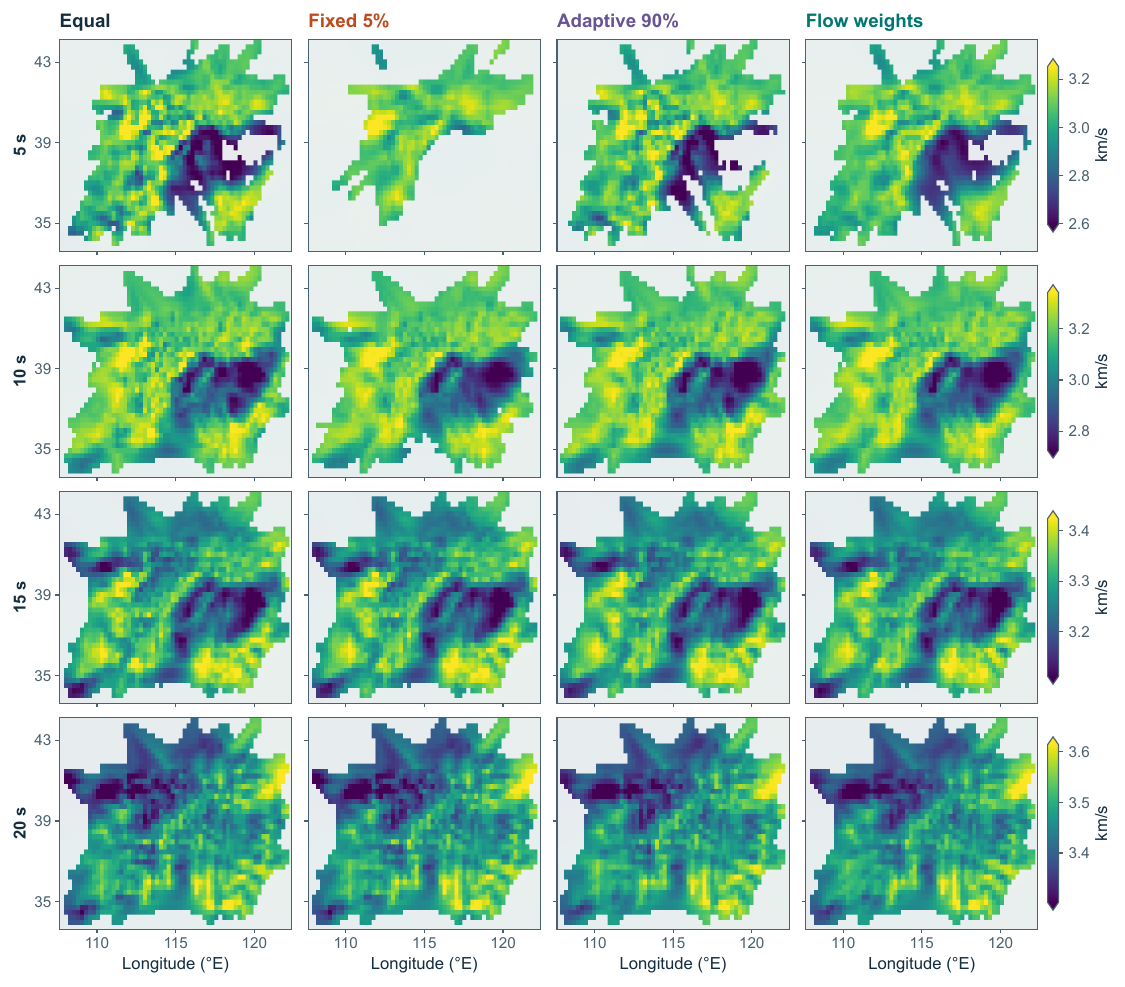}\caption{Phase speeds from archived measurements at 5--20~s. Each row uses the same colour limits across treatments, spanning the pooled 1st to 99th percentiles. Full colour marks at least ten paths. The pale background shows the continuation outside this footprint. Vertical and horizontal axes give latitude and longitude in degrees.}\label{si:fig:rf-short}\end{figure}

\begin{figure}[H]\centering\includegraphics[width=\linewidth]{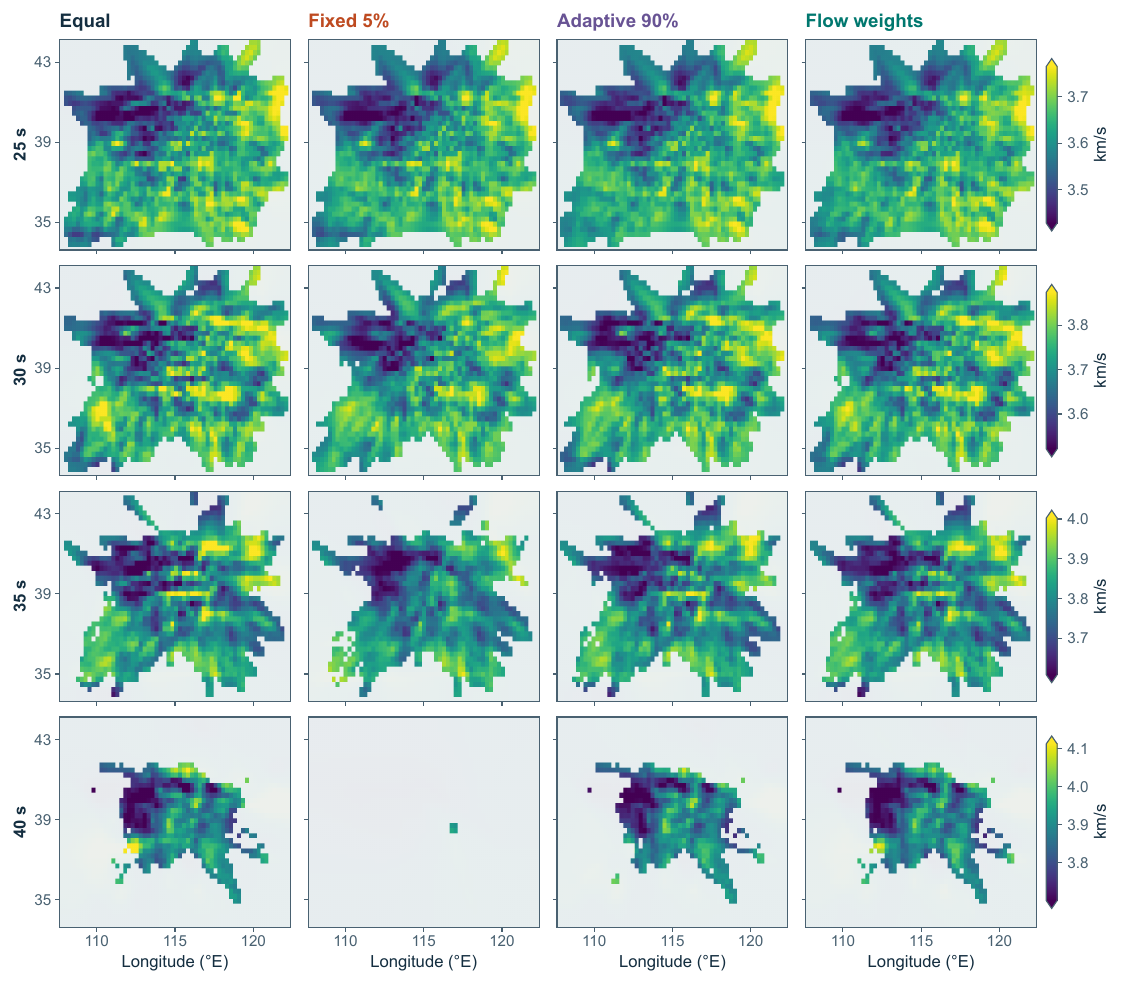}\caption{Phase speeds from archived measurements at 25--40~s. Each row uses the same colour limits across treatments, spanning the pooled 1st to 99th percentiles. Full colour marks at least ten paths. The pale background shows the continuation outside this footprint. Vertical and horizontal axes give latitude and longitude in degrees.}\label{si:fig:rf-long}\end{figure}

\begin{figure}[H]\centering\includegraphics[width=\linewidth]{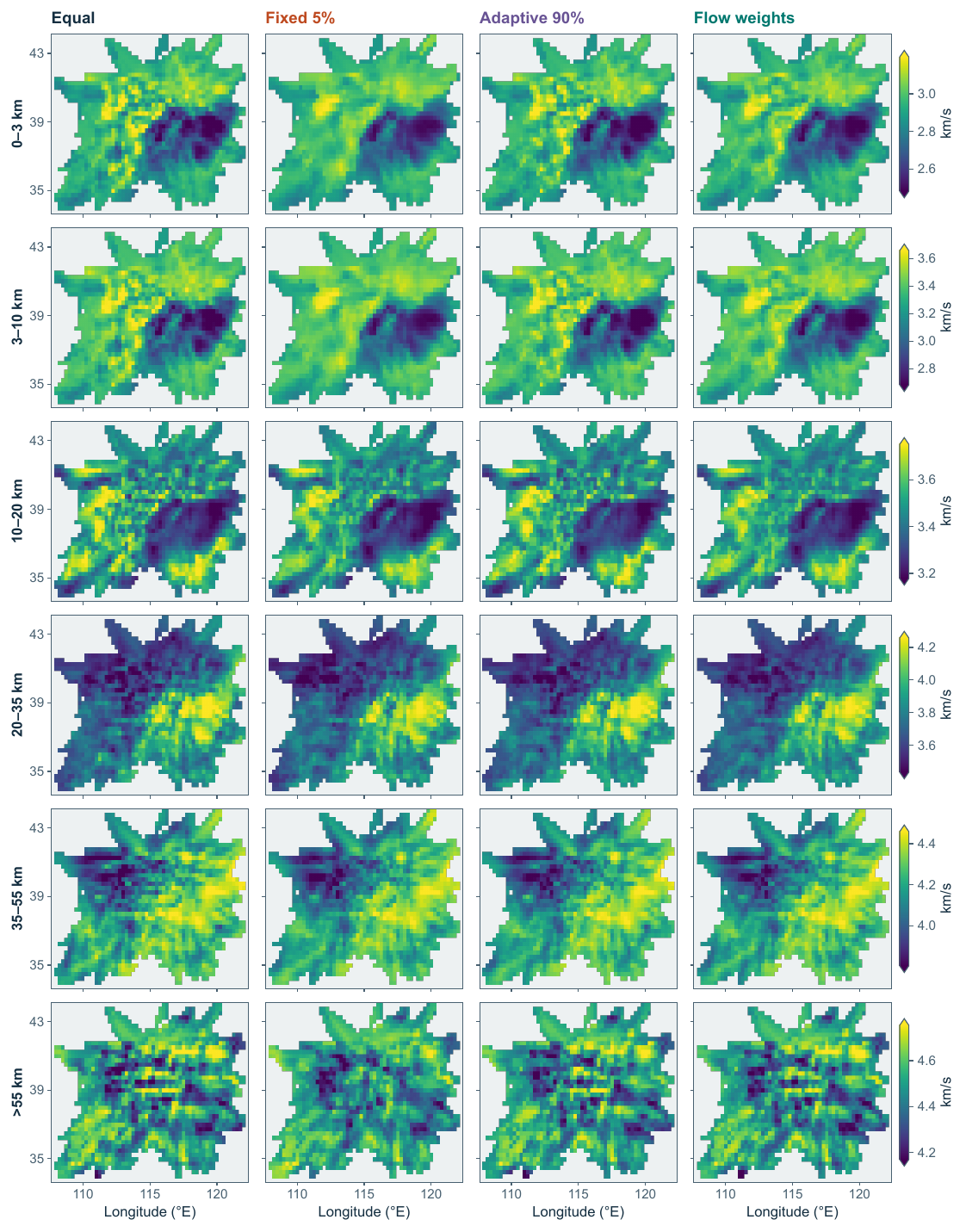}\caption{Shear velocity on the common footprint. The horizontal and vertical axes are longitude and latitude in degrees. Each layer uses the same limits across columns, set by the pooled 1st and 99th percentiles. Grey marks locations without four common periods.}\label{si:fig:rf-depth}\end{figure}

\begin{figure}[H]\centering
\includegraphics[width=.82\linewidth]{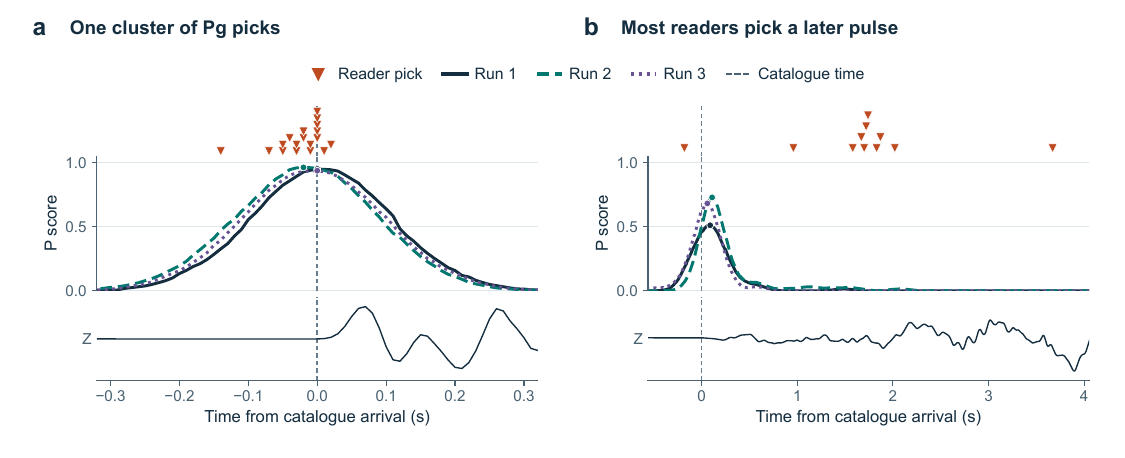}
\caption{\textbf{Agreement on arrival time varies between Pg records.}
Triangles mark picks above three 64-draw means and the vertical trace. \textbf{a}, The 18 picks spanned 0.092~s and the model peaks spanned 0.059~s. \textbf{b}, Ten of 11 readers placed Pg at least 0.96~s after the catalogue arrival. The model favoured an earlier onset. Reader and model spans were 2.455 and 0.485~s, respectively. The time scales differ between panels.}\label{si:fig:reader-choices}
\end{figure}

\begin{figure}[H]\centering\includegraphics[width=\linewidth,height=0.66\textheight,keepaspectratio]{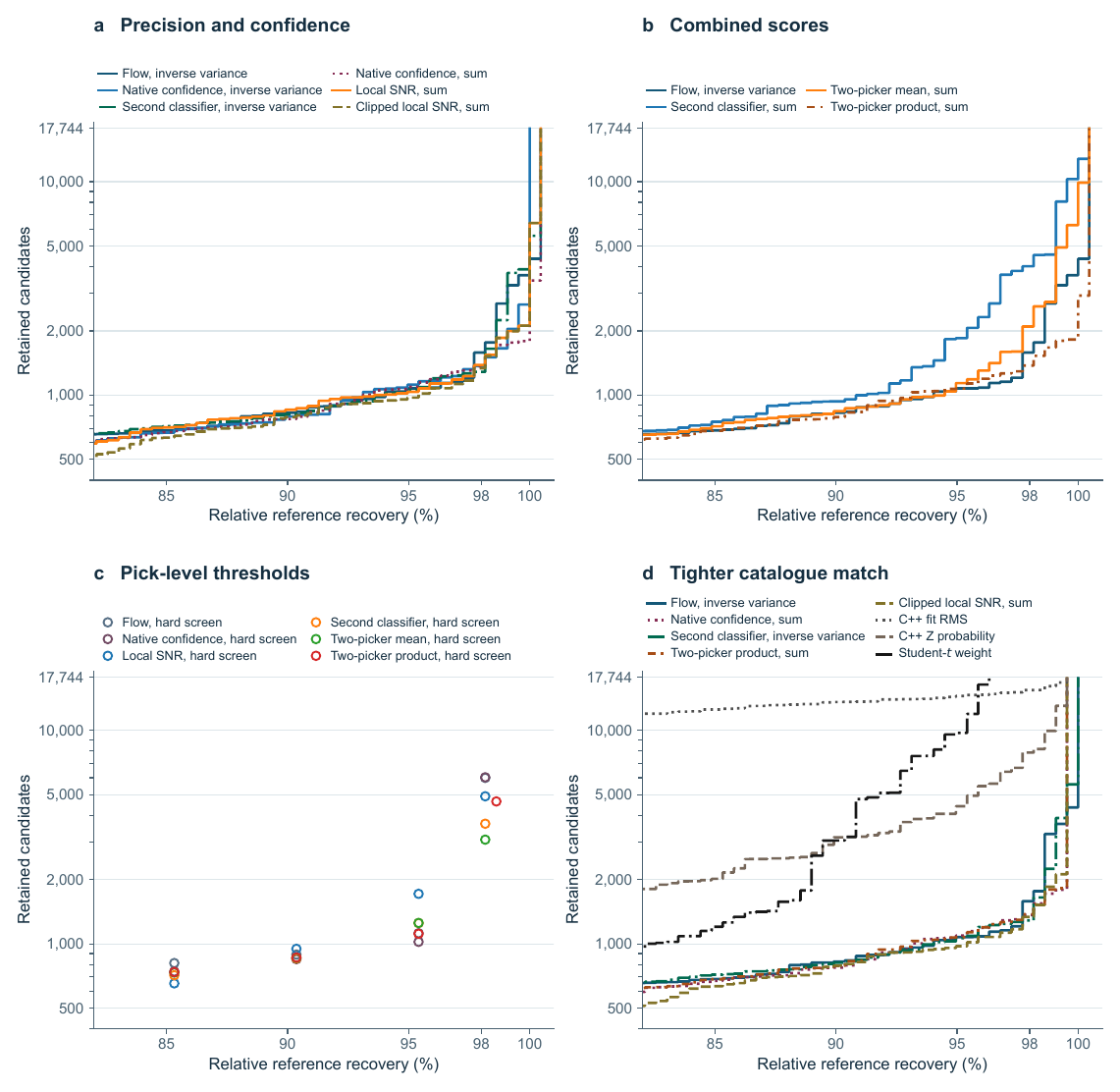}\caption{Candidate workload under continuous precision, raw and combined confidence, individual pick cuts, and a stricter catalogue match. Relative recovery uses the original direct-association denominator.}\label{si:fig:full-ranks}\end{figure}

\begin{figure}[H]\centering\includegraphics[width=\linewidth,height=0.56\textheight,keepaspectratio]{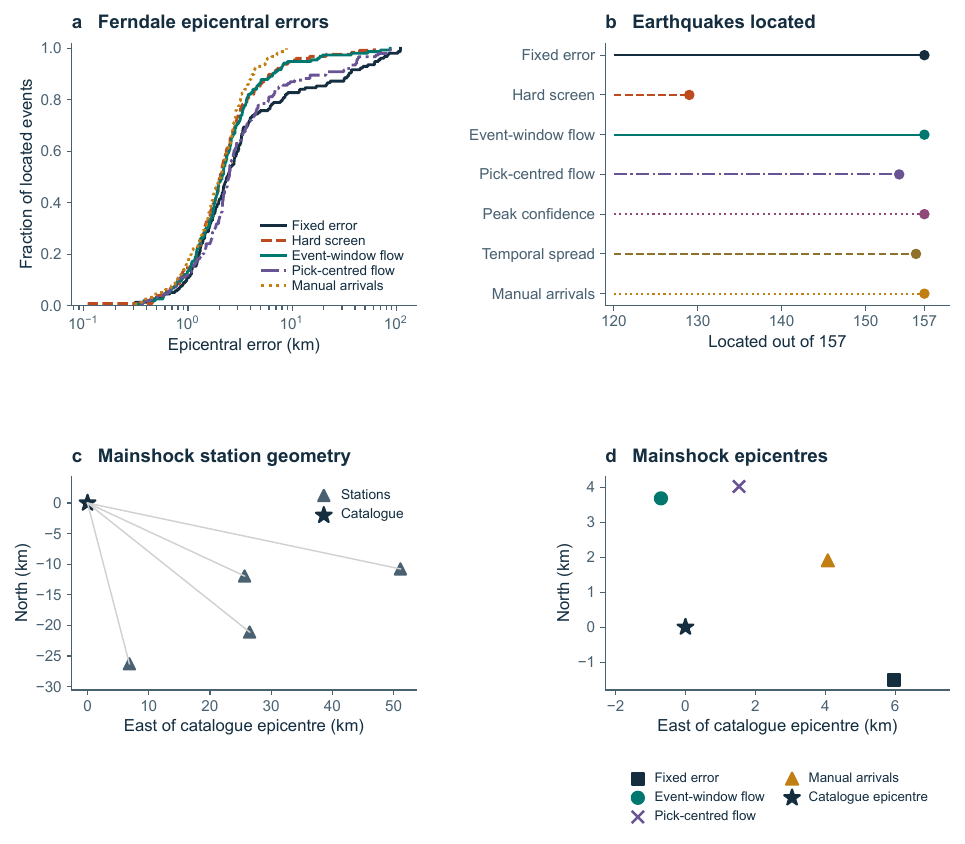}\caption{Ferndale epicentral errors and event yield. \textbf{a}, Error distributions for fixed errors, hard screening, event-window rectified flow, pick-centred flow and manual arrivals. \textbf{b}, Yield also includes peak confidence and temporal spread. Table~\ref{si:tab:ceed-location} gives the numerical comparisons, with peak confidence labelled calibrated confidence. The additional controls are the 1.01~s pick-centred flow and full-search temporal spread (Table~\ref{si:tab:pmf-window-loc}). \textbf{c,d}, Stations and selected mainshock solutions relative to the ComCat epicentre.}\label{si:fig:location}\end{figure}

\begin{figure}[H]\centering
\includegraphics[width=.94\linewidth]{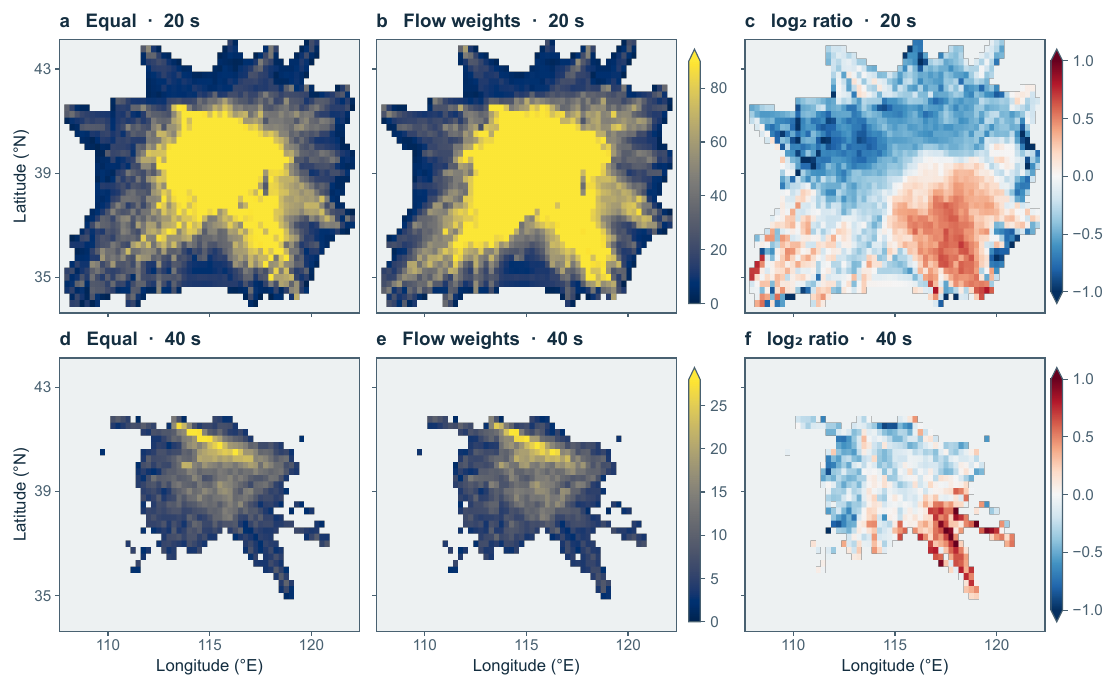}
\caption{\textbf{Local contributions to phase-velocity constraints.} Effective ray counts for equal and rectified-flow weights at \textbf{a,b}, 20~s and \textbf{d,e}, 40~s. \textbf{c,f}, Base-two logarithm of the ratio of reference information under continuous and equal weights. Grey denotes nodes outside the original footprint.}\label{si:fig:ray-information}
\end{figure}

\clearpage
\section*{Supplementary Tables}\addcontentsline{toc}{section}{Supplementary Tables}

\begin{table}[H]\centering\small
\caption{\textbf{Measurement intervals and ranking of large residuals.} Coverage is measured against a nominal 90\% interval. Dispersion coverage and median relative width use 215,856 test labels. The dispersion ranking uses a common event defined by the spline median. Arrival widths are in seconds and intervals are anchored on the original pick. Discrimination of the upper absolute-residual decile uses 28,021 dispersion measurements from 1,257 paths, 887 P readings or 995 S readings. Confidence rows use the inverse confidence for ranking and calibrated time intervals for width and coverage. Brackets give 95\% bootstrap intervals from path or earthquake clusters. The conformalised quantile regression (CQR) head had 643 trainable parameters and took 75.71~s to fit on one RTX 5090.}\label{si:tab:ranking}
\setlength{\tabcolsep}{4pt}\begin{tabular}{llrrl}\toprule
Measurement & Score & Coverage (\%) & Median width & AUC [95\% CI]\\\midrule
Dispersion & Rectified-flow width & 90.38 & 3.53\% & 0.687 [0.653, 0.716]\\
 & Gaussian width & 90.47 & 3.23\% & 0.714 [0.668, 0.755]\\
 & CQR width & 90.60 & 3.31\% & 0.703 [0.656, 0.745]\\
 & Spline-flow width & 91.36 & 3.32\% & 0.700 [0.655, 0.742]\\
 & Five-member ensemble & 90.46 & 3.46\% & 0.663 [0.621, 0.710]\\
 & Period-specific split conformal & 90.72 & 3.51\% & 0.501 [0.482, 0.526]\\
 & Inverse band SNR & --- & --- & 0.521 [0.499, 0.548]\\
\midrule
P arrival & Gaussian width & 86.58 & 0.149~s & 0.876 [0.851, 0.904]\\
 & \mbox{Rectified-flow width} & 92.78 & 0.181~s & 0.879 [0.850, 0.906]\\
 & Calibrated native confidence & 89.74 & 0.155~s & 0.873 [0.843, 0.905]\\
 & Calibrated second classifier & 92.78 & 0.194~s & 0.849 [0.811, 0.882]\\
\midrule
S arrival & Gaussian width & 82.81 & 0.383~s & 0.792 [0.740, 0.841]\\
 & \mbox{Rectified-flow width} & 83.92 & 0.361~s & 0.795 [0.745, 0.844]\\
 & Calibrated native confidence & 81.31 & 0.394~s & 0.746 [0.687, 0.799]\\
 & Calibrated second classifier & 83.42 & 0.364~s & 0.758 [0.700, 0.808]\\
\bottomrule\end{tabular}\end{table}

\begin{table}[H]\centering\small
\caption{\textbf{Recovery of manually marked CEED arrivals.} We counted a reference once if a retained peak fell within 0.5~s. The last row gives the paired gain in percentage points with a 95\% interval from 10,000 earthquake resamples.}\label{si:tab:ceed-second-peak}
\begin{tabular}{@{}lrr@{}}
\toprule
& P & S\\
\midrule
Eligible windows (earthquakes) & 5,004 (653) & 5,043 (657)\\
Highest peak, matches & 4,431 (88.55\%) & 3,936 (78.05\%)\\
Up to two peaks, matches & 4,444 (88.81\%) & 3,984 (79.00\%)\\
Additional peaks & 98 & 192\\
Additional matches & 13 & 48\\
Gain (percentage points) & 0.26 [0.12, 0.42] & 0.95 [0.67, 1.25]\\
\bottomrule
\end{tabular}
\end{table}

\begin{table}[H]\centering\small
\caption{\textbf{Review workload for different match retention targets.} The original REAL matches are fixed. Thresholds shown here are rounded for display. The reference catalogue contains 266 earthquakes and 48 of the 168 hours contain no catalogue origin.}\label{si:tab:workload-direct}
\begin{tabular}{@{}rrrrrr@{}}\toprule
Target (\%) & Cut (s$^{-2}$) & Matched & Candidates & Unmatched & In quiet hours\\\midrule
98 & 116.86 & 214 & 1,589 & 1,375 & 386\\
95 & 162.22 & 208 & 1,079 & 871 & 254\\
90 & 201.86 & 197 & 829 & 632 & 189\\
85 & 232.21 & 186 & 686 & 500 & 146\\
\bottomrule\end{tabular}
\end{table}

\begin{table}[H]\centering\small
\caption{Reference matches and retained candidates after refitting by score and weekly recovery target (matches / candidates).}\label{si:tab:primary-n}
\sbox0{\begin{tabular}{lrrrr}\toprule
Score and selection & 98\% & 95\% & 90\% & 85\%\\\midrule
Flow, inverse variance & 214 / 1,584 & 208 / 1,077 & 197 / 828 & 186 / 686\\
Gaussian, inverse variance & 214 / 1,372 & 208 / 1,063 & 197 / 841 & 186 / 729\\
Native confidence, inverse variance & 214 / 1,370 & 208 / 1,120 & 197 / 796 & 186 / 669\\
Second classifier, inverse variance & 214 / 1,288 & 208 / 1,066 & 197 / 817 & 186 / 718\\
Native confidence, sum & 214 / 1,367 & 208 / 1,094 & 197 / 775 & 186 / 672\\
Second classifier, sum & 214 / 4,019 & 208 / 1,851 & 197 / 937 & 186 / 752\\
Two-picker mean, sum & 214 / 2,099 & 208 / 1,140 & 197 / 842 & 186 / 716\\
Two-picker product, sum & 214 / 1,379 & 208 / 1,076 & 197 / 790 & 186 / 683\\
Local SNR, sum & 214 / 1,384 & 208 / 1,039 & 197 / 856 & 186 / 708\\
Clipped local SNR, sum & 214 / 1,339 & 208 / 976 & 197 / 791 & 186 / 634\\
Flow, hard screen & 214 / 5,989 & 208 / 1,122 & 197 / 891 & 186 / 813\\
Gaussian, hard screen & 214 / 8,824 & 208 / 1,159 & 197 / 863 & 186 / 754\\
Native confidence, hard screen & 214 / 6,028 & 208 / 1,022 & 197 / 848 & 186 / 742\\
Second classifier, hard screen & 214 / 3,654 & 208 / 1,251 & 197 / 855 & 186 / 713\\
Two-picker mean, hard screen & 214 / 3,077 & 208 / 1,253 & 197 / 861 & 186 / 734\\
Two-picker product, hard screen & 215 / 4,646 & 208 / 1,115 & 197 / 864 & 186 / 737\\
Local SNR, hard screen & 214 / 4,911 & 208 / 1,715 & 197 / 948 & 186 / 653\\
C++ fit RMS & 214 / 14,981 & 208 / 14,185 & 197 / 13,280 & 186 / 12,510\\
C++ Z probability & 214 / 7,865 & 208 / 4,409 & 197 / 3,157 & 186 / 2,018\\
Student-$t$ weight & 214 / 11,947 & 208 / 7,589 & 197 / 2,589 & 186 / 1,088\\
\bottomrule\end{tabular}}\ifdim\wd0>\linewidth\resizebox{\linewidth}{!}{\usebox0}\else\usebox0\fi\par\smallskip\begin{minipage}{.98\linewidth}\footnotesize\raggedright We withheld one station and predicted its arrival times from the remaining stations. Using all other stations, the Gaussian-weighted and fixed-error fits yielded paired predictions for 333 catalogue readings from 170 earthquakes. The difference in RMS prediction error (Gaussian minus fixed) was $-0.035$~s (95\% earthquake-cluster interval $-0.074$ to $0.008$~s).\end{minipage}
\end{table}

\begin{table}[H]
\centering\small
\caption{\textbf{Candidates retained by different screening rules for the same REAL associations.} Each rule retains at least 214 of the original 218 catalogue matches. We included all candidates tied at a threshold. The full reference catalogue contains 266 earthquakes. The last column counts retained candidates in 48 hours with no catalogue origin. Precision is the inverse of the timing variance including the common travel-time term.}\label{si:tab:review}
\setlength{\tabcolsep}{5pt}
\begin{tabular}{@{}lrrrr@{}}
\toprule
Selection rule & Candidates & Matches & Unmatched & In quiet hours\\
\midrule
All associations & 17,744 & 218 & 17,526 & 4,960\\
Station count & 15,297 & 217 & 15,080 & 4,287\\
Pick count & 5,922 & 215 & 5,707 & 1,706\\
Mean rectified-flow precision & 2,519 & 214 & 2,305 & 619\\
Mean Gaussian precision & 2,305 & 214 & 2,091 & 534\\
Summed Gaussian precision & 1,372 & 214 & 1,158 & 327\\
Summed rectified-flow precision & 1,589 & 214 & 1,375 & 386\\
Summed picker confidence & 1,367 & 214 & 1,153 & 326\\
Summed second-classifier precision & 1,288 & 214 & 1,074 & 316\\
\bottomrule
\end{tabular}
\par\smallskip\begin{minipage}{.98\linewidth}\footnotesize\raggedright For 35,526 pairs with equal pick counts, the matched candidate ranked higher in 90.7\% of pairs for Gaussian precision, 90.7\% for rectified-flow precision and 93.2\% for summed native confidence. Individual candidates occur in multiple pairs. The Gaussian timing head has 19,618 parameters and the rectified flow has 19,681. Training both timing heads for 28 epochs and calibrating them on precomputed features took 33.36~s. On 203,633 stored picks the Gaussian and rectified-flow heads took 0.132 and 2.595~s, respectively (PyTorch 2.8.0, one RTX 5090). Feature extraction and association were timed separately.\end{minipage}
\end{table}

\begin{table}[H]\centering\footnotesize\setlength{\tabcolsep}{4pt}\caption{Fitting paths and supported nodes (paths/nodes). Weighting and equal weights retain the same paths. Test counts give the common prediction sample. The adaptive cutoff is the last retained relative width.}\label{si:tab:pin-support}
\sbox0{\begin{tabular}{rrrrrrr}\toprule T (s) & Test & Equal or weighted & Fixed 5\% & Adaptive 90\% & Cutoff (\%) & SNR\\\midrule
5 & 359 & 2,801/1,404 & 1,068/716 & 2,521/1,292 & 11.53 & 1,068/964\\
10 & 772 & 6,404/1,741 & 4,572/1,606 & 5,764/1,707 & 7.43 & 4,572/1,701\\
15 & 908 & 7,709/1,787 & 7,518/1,785 & 6,939/1,774 & 4.23 & 7,518/1,781\\
20 & 895 & 7,630/1,782 & 7,458/1,781 & 6,867/1,770 & 4.18 & 7,458/1,779\\
25 & 774 & 6,630/1,766 & 6,185/1,759 & 5,967/1,757 & 4.72 & 6,185/1,762\\
30 & 503 & 4,538/1,654 & 3,364/1,604 & 4,085/1,636 & 5.86 & 3,364/1,616\\
35 & 192 & 1,596/1,351 & 910/1,177 & 1,437/1,328 & 6.58 & 910/1,259\\
40 & 50 & 363/585 & 29/4 & 327/551 & 9.21 & 87/157\\
\bottomrule\end{tabular}}\ifdim\wd0>\linewidth\resizebox{\linewidth}{!}{\usebox0}\else\usebox0\fi\end{table}

\begin{table}[H]\centering\small\setlength{\tabcolsep}{4pt}\caption{RMS shift in shear velocity (km/s) under contamination over 1,656 sites. Each column uses its own clean reference. Differences in the text use unrounded changes. Known uses the noise variance assigned by the injection model.}\label{si:tab:noise-drift}
\sbox0{\begin{tabular}{lrrrrr}\toprule Depth (km) & Equal & Fixed 5\% & Adaptive 90\% & Flow weights & Known\\\midrule
0--3 & 0.0398 & 0.0339 & 0.0365 & 0.0328 & 0.0201\\
3--10 & 0.0471 & 0.0430 & 0.0443 & 0.0394 & 0.0259\\
10--20 & 0.0464 & 0.0436 & 0.0469 & 0.0435 & 0.0284\\
20--35 & 0.0491 & 0.0494 & 0.0479 & 0.0455 & 0.0319\\
35--55 & 0.0423 & 0.0424 & 0.0413 & 0.0407 & 0.0277\\
$>55$ & 0.0608 & 0.0542 & 0.0618 & 0.0603 & 0.0366\\
\bottomrule\end{tabular}}\ifdim\wd0>\linewidth\resizebox{\linewidth}{!}{\usebox0}\else\usebox0\fi\end{table}

\begin{table}[H]\centering\small\setlength{\tabcolsep}{4pt}
\caption{Timing and location after replacing full-record features. Width is the median for 102 arrivals from other earthquakes. We computed P90 on events located with fixed errors, the original head and all four substitutions ($n=153$ for flow and $n=155$ for Gaussian). The original heads in Table~\ref{si:tab:ceed-location} use all 157 events. Intervals use paired resampling of earthquakes.}\label{si:tab:local-ablation}
\sbox0{\begin{tabular}{llrrrrr}\toprule
Head & Substitution & AUC (P) & AUC (S) & Width (s) & P90 (km) & $\Delta$P90 (km)\\\midrule
Flow & Original & 0.976 & 0.952 & 38.10 & 6.54 & ---\\
Flow & Pick time fixed & 0.718 & 0.746 & 0.28 & 11.74 & $5.20\,[1.25, 28.24]$\\
Flow & Probability bins fixed & 0.974 & 0.950 & 33.34 & 7.95 & $1.42\,[-0.14, 5.24]$\\
Flow & Both fixed & 0.817 & 0.686 & 0.36 & 21.07 & $14.53\,[1.88, 31.46]$\\
Flow & Pick time shuffled & 0.663 & 0.641 & 0.36 & 16.70 & $10.16\,[1.33, 28.94]$\\
Gaussian & Original & 0.959 & 0.932 & 160.89 & 7.73 & ---\\
Gaussian & Pick time fixed & 0.784 & 0.753 & 3.23 & 16.06 & $8.33\,[0.54, 28.59]$\\
Gaussian & Probability bins fixed & 0.944 & 0.887 & 68.88 & 8.96 & $1.23\,[-1.33, 7.17]$\\
Gaussian & Both fixed & 0.844 & 0.803 & 0.86 & 20.04 & $12.31\,[1.51, 29.16]$\\
Gaussian & Pick time shuffled & 0.790 & 0.775 & 10.99 & 9.09 & $1.36\,[0.05, 28.50]$\\
\bottomrule\end{tabular}}\ifdim\wd0>\linewidth\resizebox{\linewidth}{!}{\usebox0}\else\usebox0\fi\end{table}

\begin{table}[H]\centering\small\setlength{\tabcolsep}{5pt}
\caption{Ferndale-week epicentral errors and changes relative to fixed errors on paired events. Coverage is the fraction of catalogue hypocentres in nominal 90\% source ellipsoids.}\label{si:tab:ceed-location}
\sbox0{\begin{tabular}{lrrrrr}\toprule
Input & Located & P90 (km) & Median change (km) & P90 change (km) & Coverage (\%)\\\midrule
Fixed timing errors & 157 & 34.89 & --- & --- & 21.7\\
Hard confidence screen & 129 & 6.07 & $-0.07$\,[$-0.27$, $0.20$] & $-2.00\;[-12.27, 0.92]$ & 35.7\\
Event-window rectified flow & 157 & 6.50 & $-0.25\;[-0.70, -0.04]$ & $-28.38\;[-46.34, -9.82]$ & 21.0\\
Event-window Gaussian & 157 & 8.15 & $-0.25\;[-0.68, -0.01]$ & $-26.74\;[-43.60, -8.29]$ & 27.4\\
Calibrated confidence & 157 & 21.44 & $0.30\;[-0.15, 0.58]$ & $-13.45\;[-25.67, -1.24]$ & 52.9\\
Manual catalogue arrivals & 157 & 4.18 & $-0.29\;[-0.79, -0.08]$ & $-30.71\;[-49.03, -12.12]$ & 27.4\\
\bottomrule\end{tabular}}\ifdim\wd0>\linewidth\resizebox{\linewidth}{!}{\usebox0}\else\usebox0\fi\end{table}

\begin{table}[H]\centering\small
\caption{Regional epicentral errors in km, paired differences in P90, and percentage of catalogue hypocentres inside nominal 90\% source ellipsoids.}\label{si:tab:regional-transfer}
\sbox0{\begin{tabular}{lrrrlr}\toprule
Timing model & Located & Median & P90 & $\Delta$P90 [95\% CI] & Enclosed (\%)\\\midrule
Fixed errors & 503 & 2.03 & 7.71 & --- & 19.5\\
Hard screen & 470 & 1.94 & 5.94 & $-0.37\;[-1.08,-0.01]$ & 23.2\\
Event-window rectified flow & 503 & 2.10 & 6.29 & $-1.42\;[-3.34,-0.27]$ & 13.3\\
Event-window Gaussian & 503 & 2.15 & 6.52 & $-1.19\;[-3.05,-0.06]$ & 12.1\\
Calibrated confidence & 504 & 2.27 & 8.52 & $0.76\;[-1.11,1.97]$ & 23.0\\
Manual arrivals & 503 & 1.92 & 6.13 & $-1.57\;[-3.61,-0.54]$ & 21.9\\
\bottomrule\end{tabular}}\ifdim\wd0>\linewidth\resizebox{\linewidth}{!}{\usebox0}\else\usebox0\fi
\end{table}

\begin{table}[H]
\centering
\caption{Waveforms and available dispersion labels by path partition. A waveform with labels has at least one eligible velocity measurement.}
\sbox0{\begin{tabular}{lrrr}\toprule
Partition & Waveforms & With labels & Without labels\\\midrule
Training & 51,409 & 29,018 & 22,391\\
Validation & 2,917 & 1,625 & 1,292\\
Calibration & 2,959 & 1,645 & 1,314\\
Test & 16,829 & 9,196 & 7,633\\\bottomrule
\end{tabular}}\ifdim\wd0>\linewidth\resizebox{\linewidth}{!}{\usebox0}\else\usebox0\fi
\label{si:tab:partitions}\end{table}

\begin{table}[H]\centering\small
\caption{Spline-flow width and empirical neighbour scatter before and after adjustment for period. All rows use the spline flow. Shared paths connect neighbourhoods into groups.}
\sbox0{\begin{tabular}{llrrrr}\toprule
Alignment & $r$ / km & Groups & Raw Spearman & Period-adjusted & Adjusted CI\\\midrule
Zero & $>0.7$ / 25 & 19 & 0.285 & 0.165 & [-0.013, 0.332]\\
Zero & $>0.8$ / 50 & 10 & 0.166 & -0.018 & [-0.164, 0.110]\\
$\pm5$ s & $>0.7$ / 25 & 53 & 0.417 & 0.312 & [0.206, 0.389]\\
$\pm5$ s & $>0.8$ / 25 & 23 & 0.335 & 0.162 & [0.026, 0.311]\\
$\pm5$ s & $>0.85$ / 25 & 8 & 0.264 & 0.098 & ---\\
$\pm5$ s & $>0.8$ / 50 & 28 & 0.298 & 0.179 & [0.074, 0.290]\\
$\pm15$ s & $>0.8$ / 25 & 24 & 0.346 & 0.162 & [0.034, 0.323]\\
$\pm15$ s & $>0.8$ / 50 & 43 & 0.370 & 0.218 & [0.110, 0.339]\\
\bottomrule\end{tabular}}\ifdim\wd0>\linewidth\resizebox{\linewidth}{!}{\usebox0}\else\usebox0\fi\label{si:tab:neighbor-def}\par\smallskip\begin{minipage}{.98\linewidth}\footnotesize\raggedright For the primary neighbourhood definition, the period-adjusted rank correlation was 0.418 [0.310, 0.493] for the rectified flow and 0.312 [0.206, 0.389] for the spline flow. The unadjusted spline-flow correlation was 0.417. The paired changes relative to the spline and Gaussian models were 0.106 [0.050, 0.155] and 0.073 [0.023, 0.123]. On the common 28,021-point residual benchmark the corresponding changes in AUC were $-0.013$ [$-0.046$, 0.014] and $-0.027$ [$-0.058$, $-0.001$]. The first comparison uses 53 groups of paths that share neighbours and the second uses 339 geometry clusters. Both use 500 paired resamples.\end{minipage}
\end{table}

\begin{table}[H]\centering\small
\caption{Neighbour selection using waveform correlation. Rank correlations and group-bootstrap intervals use the complete memberships at each definition.}
\sbox0{\begin{tabular}{lrrrrl}\toprule
Alignment & $r$ & Endpoints (km) & Max. neighbours & Centres & Adjusted rank [95\% CI]\\\midrule
zero & 0.70 & 25 & 4 & 45 & 0.165 [$-$0.013, 0.332]\\
zero & 0.80 & 50 & 4 & 21 & $-$0.018 [$-$0.164, 0.110]\\
lag5 & 0.70 & 25 & 7 & 128 & 0.312 [0.206, 0.389]\\
lag5 & 0.80 & 25 & 6 & 48 & 0.162 [0.026, 0.311]\\
lag5 & 0.85 & 25 & 3 & 19 & 0.098\\
lag5 & 0.80 & 50 & 9 & 79 & 0.179 [0.074, 0.290]\\
lag15 & 0.80 & 25 & 7 & 51 & 0.162 [0.034, 0.323]\\
lag15 & 0.80 & 50 & 10 & 145 & 0.218 [0.110, 0.339]\\
\bottomrule\end{tabular}}\ifdim\wd0>\linewidth\resizebox{\linewidth}{!}{\usebox0}\else\usebox0\fi\label{si:tab:neighbor-wave}\end{table}

\begin{table}[H]\centering\scriptsize
\caption{Relative scatter on neighbouring paths for the retained and removed fitting populations. Ratios compare median scatter in the two groups.}
\sbox0{\begin{tabular}{rrrrrrl}\toprule
Period & R points & E points & R median (\%) & E median (\%) & E/R & 95\% interval\\\midrule
5 & 25 & 28 & 0.868 & 3.646 & 4.199 & [0.688, 16.539]\\
6 & 55 & 22 & 0.857 & 1.782 & 2.079 & [1.011, 5.598]\\
7 & 83 & 25 & 0.577 & 3.588 & 6.219 & [2.537, 12.080]\\
8 & 103 & 15 & 0.556 & 3.068 & 5.523 & [1.600, 9.951]\\
9 & 112 & 9 & 0.582 & 1.812 & 3.115 & [0.794, 7.000]\\
10 & 116 & 7 & 0.568 & 4.219 & 7.430 & [1.010, 9.566]\\
11 & 120 & 4 & 0.557 & 1.988 & 3.568 & ---\\
12 & 122 & 3 & 0.556 & 2.400 & 4.320 & ---\\
13 & 128 & 0 & 0.547 & --- & --- & ---\\
14 & 128 & 0 & 0.311 & --- & --- & ---\\
15 & 128 & 0 & 0.521 & --- & --- & ---\\
16 & 128 & 0 & 0.539 & --- & --- & ---\\
17 & 128 & 0 & 0.534 & --- & --- & ---\\
18 & 128 & 0 & 0.392 & --- & --- & ---\\
19 & 128 & 0 & 0.508 & --- & --- & ---\\
20 & 128 & 0 & 0.526 & --- & --- & ---\\
21 & 128 & 0 & 0.519 & --- & --- & ---\\
22 & 127 & 0 & 0.522 & --- & --- & ---\\
23 & 127 & 0 & 0.523 & --- & --- & ---\\
24 & 126 & 0 & 0.517 & --- & --- & ---\\
25 & 122 & 1 & 0.514 & 0.758 & 1.475 & ---\\
26 & 117 & 1 & 0.508 & 0.503 & 0.989 & ---\\
27 & 117 & 0 & 0.515 & --- & --- & ---\\
28 & 114 & 1 & 0.716 & 0.516 & 0.720 & ---\\
29 & 104 & 2 & 0.742 & 1.364 & 1.839 & ---\\
30 & 95 & 4 & 0.740 & 1.137 & 1.538 & ---\\
31 & 72 & 12 & 0.751 & 1.737 & 2.314 & [1.303, 2.951]\\
32 & 50 & 12 & 0.961 & 1.429 & 1.486 & [1.061, 2.554]\\
33 & 30 & 17 & 0.981 & 1.914 & 1.951 & [1.298, 2.529]\\
34 & 19 & 7 & 0.992 & 1.683 & 1.697 & ---\\
35 & 14 & 2 & 0.783 & 1.316 & 1.681 & ---\\
36 & 3 & 1 & 1.233 & 0.955 & 0.775 & ---\\
37 & 2 & 2 & 1.456 & 1.323 & 0.909 & ---\\
38 & 2 & 2 & 2.174 & 1.912 & 0.880 & ---\\
39 & 0 & 0 & --- & --- & --- & ---\\
40 & 0 & 0 & --- & --- & --- & ---\\
\bottomrule\end{tabular}}\ifdim\wd0>\linewidth\resizebox{\linewidth}{!}{\usebox0}\else\usebox0\fi\label{si:tab:neighbor-fit}\end{table}

\begin{table}[H]\centering
\caption{Configuration of the shared dispersion representation and the spline-flow comparison. The reconstruction term includes training waveforms without observed labels.}\label{si:tab:si-config}
\sbox0{\begin{tabular}{lr}\toprule
Parameter & Value\\\midrule
Representation width & 128\\
Transformer layers & 2\\
Spline bins & 8\\
Gaussian copula factors & 6\\
Reconstruction pretraining epochs & 8\\
Joint epochs & 100\\
Batch size & 256\\
Reconstruction coefficient & 0.1\\\bottomrule
\end{tabular}}\ifdim\wd0>\linewidth\resizebox{\linewidth}{!}{\usebox0}\else\usebox0\fi\par\smallskip\begin{minipage}{.98\linewidth}\footnotesize\raggedright For the spline flow, the Gaussian copula latent vector is $z=U\epsilon+d\odot\eta$, with independent standard Gaussians of dimensions six and 49 and unit diagonal in $UU^\top+\operatorname{diag}(d^2)$. The monotone spline $f_j$ gives the marginal quantile $3\exp\{0.2[\mu_j+s_j f_j(\Phi^{-1}(\alpha))]\}$. The Gaussian comparison uses the identity map for $f_j$. The encoder for these comparisons was selected by validation likelihood after reconstruction pretraining and joint training. For conformalised quantile regression, the head fits the 0.05, 0.50 and 0.95 quantiles on fixed features by pinball loss, with an additive correction on the calibration set. The spline comparison used 940,608 parameters including the reconstruction network and took 1,124.74~s to train. Fitting the 514-parameter Gaussian head took 98~s. On one RTX 5090 with PyTorch 2.8.0, batches of 256 gave 49 marginal intervals in 18.07~$\mu$s per correlation for the Gaussian model and 34.12~$\mu$s for the spline flow across 16,829 test correlations. The encoder processes the waveform in patches. A separate query for each period extracts the features used to predict velocity. The Gaussian head applies layer normalisation and a linear projection to estimate the location and positive scale of standardised log velocity. We held the pretrained encoder fixed and minimised the Gaussian negative log likelihood over observed periods, selecting weights by validation likelihood. The spline model fits monotone marginal transformations coupled by a low-rank Gaussian copula. We evaluated the density using the submatrix for observed periods. For the five-member ensemble we trained the models independently and inverted their equally weighted mixture distribution at each period.\end{minipage}
\end{table}

\begin{table}[H]\centering\small
\caption{Calibration and test counts, marginal coverage and median relative widths by period for the spline comparison and period-specific constant-width baseline.}
\sbox0{\begin{tabular}{rrrrrrr}\toprule
Period&Calib.&Test&\multicolumn{2}{c}{Coverage (\%)}&\multicolumn{2}{c}{Width (\%)}\\
(s)&$n_j$&$n_j$&Spline&Conformal&Spline&Conformal\\\midrule
5 & 584 & 3365 & 91.26 & 89.18 & 5.25 & 6.68\\
6 & 695 & 3960 & 92.63 & 88.18 & 4.45 & 5.83\\
7 & 843 & 4942 & 89.82 & 88.47 & 3.81 & 5.71\\
8 & 1039 & 5947 & 89.64 & 88.77 & 3.62 & 5.20\\
9 & 1210 & 6784 & 90.21 & 89.59 & 3.52 & 4.82\\
10 & 1340 & 7598 & 90.93 & 89.80 & 3.43 & 4.42\\
11 & 1494 & 8381 & 91.71 & 90.81 & 3.48 & 4.13\\
12 & 1584 & 8811 & 92.19 & 91.07 & 3.38 & 3.76\\
13 & 1618 & 8987 & 92.23 & 90.61 & 3.25 & 3.40\\
14 & 1633 & 9087 & 92.12 & 90.93 & 3.15 & 3.24\\
15 & 1636 & 9110 & 92.16 & 91.10 & 3.08 & 3.13\\
16 & 1638 & 9123 & 91.32 & 89.89 & 2.93 & 2.96\\
17 & 1638 & 9125 & 91.44 & 91.20 & 2.89 & 3.03\\
18 & 1638 & 9104 & 91.44 & 91.31 & 2.88 & 3.05\\
19 & 1629 & 9057 & 91.56 & 91.41 & 2.94 & 3.08\\
20 & 1611 & 8997 & 90.64 & 91.19 & 2.89 & 3.12\\
21 & 1586 & 8870 & 92.00 & 92.31 & 3.08 & 3.33\\
22 & 1554 & 8704 & 92.08 & 91.11 & 3.21 & 3.37\\
23 & 1510 & 8485 & 91.48 & 90.57 & 3.25 & 3.41\\
24 & 1444 & 8160 & 90.87 & 90.83 & 3.25 & 3.49\\
25 & 1371 & 7790 & 91.57 & 89.45 & 3.46 & 3.51\\
26 & 1298 & 7363 & 91.55 & 91.14 & 3.54 & 3.84\\
27 & 1219 & 6883 & 90.98 & 91.44 & 3.55 & 4.01\\
28 & 1122 & 6355 & 90.98 & 90.95 & 3.69 & 4.03\\
29 & 1021 & 5828 & 89.89 & 90.36 & 3.67 & 4.08\\
30 & 927 & 5254 & 90.94 & 90.52 & 3.98 & 4.25\\
31 & 750 & 4405 & 91.49 & 91.35 & 4.14 & 4.54\\
32 & 626 & 3715 & 91.04 & 90.07 & 4.30 & 4.45\\
33 & 492 & 3070 & 91.89 & 91.66 & 4.60 & 4.95\\
34 & 405 & 2414 & 90.60 & 91.71 & 4.65 & 5.21\\
35 & 319 & 1849 & 91.62 & 91.35 & 5.05 & 5.36\\
36 & 231 & 1423 & 90.16 & 92.13 & 5.04 & 5.67\\
37 & 170 & 1079 & 92.40 & 94.72 & 5.89 & 7.21\\
38 & 132 & 814 & 89.93 & 95.33 & 5.48 & 7.18\\
39 & 93 & 590 & 92.37 & 90.85 & 6.66 & 6.46\\
40 & 58 & 427 & 93.68 & 92.97 & 7.13 & 7.32\\
\bottomrule\end{tabular}}\ifdim\wd0>\linewidth\resizebox{\linewidth}{!}{\usebox0}\else\usebox0\fi\label{si:tab:baseline-period}\end{table}

\begin{table}[H]\centering
\caption{Spline-flow joint regions under model simulation and on observed curves. The rows for observed curves vary the weighting of training examples. The region attains its nominal coverage on simulated curves and misses more of the observed curves because the copula underfits dependence across periods.}\label{si:tab:si-joint-transfer}
\sbox0{\begin{tabular}{lr}\toprule
Region & Inclusion (\%)\\\midrule
Observed, original training & 75.87\\
Observed, distance balancing & 80.39\\
Observed, distance and period balancing & 78.48\\
Model joint, 4,096 draws & 89.94\\\bottomrule
\end{tabular}}\ifdim\wd0>\linewidth\resizebox{\linewidth}{!}{\usebox0}\else\usebox0\fi\end{table}

\begin{table}[H]\centering\scriptsize
\caption{Agreement of relative widths on common observations. Pooled correlation uses all points. Period-stratified correlation weights each within-period correlation by its measurement count. Fixed-rule overlap compares sets excluded at 5\%.}\label{si:tab:si-model-pooled}
\sbox0{\begin{tabular}{lrrr}\toprule
Pair & Pooled Spearman & Stratified Spearman & Fixed-rule Jaccard\\\midrule
Spline/Gaussian & 0.943 [0.942, 0.945] & 0.927 [0.925, 0.930] & 0.711 [0.703, 0.719]\\
Spline/Ensemble & 0.871 [0.868, 0.875] & 0.817 [0.812, 0.822] & 0.596 [0.588, 0.604]\\
Gaussian/Ensemble & 0.844 [0.840, 0.849] & 0.794 [0.788, 0.800] & 0.580 [0.573, 0.589]\\
\bottomrule\end{tabular}}\ifdim\wd0>\textwidth\resizebox{\textwidth}{!}{\usebox0}\else\usebox0\fi\end{table}

\begin{table}[H]\centering\small\caption{Median and range across the 36 periods. Overlap is intersection divided by union.}\begin{tabular}{lrrr}\toprule
Pair & Rank correlation & Top decile overlap & Fixed-cut overlap\\\midrule
Spline/Ensemble & 0.80 [0.69, 0.94] & 0.41 [0.27, 0.52] & 0.49 [0.17, 0.93]\\
Spline/Gaussian & 0.94 [0.81, 0.98] & 0.62 [0.47, 0.73] & 0.62 [0.26, 0.95]\\
Gaussian/Ensemble & 0.76 [0.61, 0.93] & 0.40 [0.27, 0.51] & 0.45 [0.09, 0.92]\\\bottomrule\end{tabular}\label{si:tab:model-period}\end{table}

\begin{table}[H]\centering\small
\caption{Residual discrimination at two event definitions on the common path sample. A larger score denotes a greater expected departure from the label.}\label{si:tab:si-old-auc}
\sbox0{\begin{tabular}{lcc}\toprule
Score & Highest-residual 10\% & Highest-residual 25\%\\\midrule
Spline width & 0.700 [0.655, 0.742] & 0.637 [0.595, 0.669]\\
Split-conformal width & 0.501 [0.482, 0.526] & 0.500 [0.487, 0.515]\\
Negative SNR & 0.521 [0.499, 0.548] & 0.510 [0.494, 0.527]\\
Neighbour residual & 0.627 [0.595, 0.662] & 0.573 [0.547, 0.598]\\
Negative period-label count & 0.501 [0.482, 0.527] & 0.500 [0.485, 0.518]\\
Negative distance--period support & 0.602 [0.548, 0.650] & 0.560 [0.512, 0.603]\\
\bottomrule\end{tabular}}\ifdim\wd0>\linewidth\resizebox{\linewidth}{!}{\usebox0}\else\usebox0\fi\par\smallskip\begin{minipage}{.98\linewidth}\footnotesize\raggedright The spline width gave 0.732 [0.676, 0.776], inverse band SNR gave 0.571 [0.519, 0.603] and a constant score within each period gave 0.500. The paired difference between the spline width and inverse SNR was 0.160 [0.112, 0.239].\end{minipage}
\end{table}

\begin{table}[H]\centering\small
\caption{Absolute residuals and calibrated relative widths in selected width deciles of the spline comparison. The intervals resample path clusters.}\label{si:tab:si-deciles}
\sbox0{\begin{tabular}{rrrrl}\toprule
Decile & Points & Median width (\%) & Median residual & 95\% interval\\\midrule
1 & 2,802 & 2.664 & 0.0170 & [0.0146, 0.0197]\\
2 & 2,802 & 2.819 & 0.0183 & [0.0162, 0.0211]\\
3 & 2,802 & 2.925 & 0.0198 & [0.0174, 0.0226]\\
4 & 2,802 & 3.022 & 0.0204 & [0.0176, 0.0230]\\
5 & 2,802 & 3.125 & 0.0224 & [0.0201, 0.0250]\\
6 & 2,802 & 3.246 & 0.0226 & [0.0200, 0.0245]\\
7 & 2,802 & 3.394 & 0.0243 & [0.0218, 0.0268]\\
8 & 2,802 & 3.612 & 0.0261 & [0.0231, 0.0296]\\
9 & 2,802 & 4.044 & 0.0275 & [0.0248, 0.0298]\\
10 & 2,803 & 5.495 & 0.0393 & [0.0362, 0.0438]\\
\bottomrule\end{tabular}}\ifdim\wd0>\linewidth\resizebox{\linewidth}{!}{\usebox0}\else\usebox0\fi\end{table}

\begin{table}[H]\centering\footnotesize\setlength{\tabcolsep}{4pt}\caption{Screening before restriction to paths used for tomography. Pass counts all test waveforms meeting the 5\% rule. Kept counts the subset with labels. Retention, coverage and median relative width use available labels. The final two columns give median absolute residuals in m/s.}\label{si:tab:screen}
\sbox0{\begin{tabular}{rrrrrrrrr}\toprule T (s) & Labels & Pass & Kept & Retained (\%) & Cover (\%) & Width (\%) & Kept & Excluded\\\midrule
5 & 3,365 & 3,026 & 1,293 & 38.42 & 88.65 & 5.98 & 22.02 & 46.27\\
6 & 3,960 & 3,643 & 1,757 & 44.37 & 90.78 & 5.42 & 20.83 & 42.79\\
7 & 4,942 & 4,842 & 2,525 & 51.09 & 89.72 & 4.92 & 20.40 & 44.98\\
8 & 5,947 & 6,153 & 3,339 & 56.15 & 90.99 & 4.58 & 19.90 & 44.53\\
9 & 6,784 & 8,634 & 4,597 & 67.76 & 89.14 & 3.93 & 21.03 & 46.24\\
10 & 7,598 & 9,528 & 5,395 & 71.01 & 90.04 & 3.91 & 20.14 & 43.74\\
11 & 8,381 & 10,505 & 6,308 & 75.27 & 90.91 & 3.83 & 19.81 & 38.87\\
12 & 8,811 & 12,985 & 7,590 & 86.14 & 90.36 & 3.48 & 19.25 & 38.58\\
13 & 8,987 & 14,688 & 8,359 & 93.01 & 90.51 & 3.26 & 19.10 & 36.53\\
14 & 9,087 & 15,664 & 8,761 & 96.41 & 90.56 & 3.08 & 18.35 & 33.88\\
15 & 9,110 & 16,079 & 8,883 & 97.51 & 90.97 & 3.00 & 18.20 & 36.75\\
16 & 9,123 & 16,327 & 8,969 & 98.31 & 91.30 & 2.87 & 17.80 & 37.21\\
17 & 9,125 & 16,399 & 8,986 & 98.48 & 90.96 & 2.81 & 17.77 & 38.27\\
18 & 9,104 & 16,288 & 8,922 & 98.00 & 91.42 & 2.87 & 17.78 & 43.42\\
19 & 9,057 & 16,266 & 8,864 & 97.87 & 90.96 & 2.89 & 18.26 & 41.13\\
20 & 8,997 & 16,191 & 8,780 & 97.59 & 90.07 & 2.94 & 19.17 & 41.87\\
21 & 8,870 & 15,932 & 8,568 & 96.60 & 90.32 & 3.08 & 20.04 & 43.26\\
22 & 8,704 & 15,748 & 8,365 & 96.11 & 89.81 & 3.17 & 20.76 & 41.52\\
23 & 8,485 & 15,401 & 8,050 & 94.87 & 89.84 & 3.29 & 21.55 & 41.42\\
24 & 8,160 & 15,113 & 7,673 & 94.03 & 90.01 & 3.40 & 22.01 & 43.58\\
25 & 7,790 & 14,822 & 7,243 & 92.98 & 90.03 & 3.49 & 23.42 & 46.98\\
26 & 7,363 & 14,414 & 6,724 & 91.32 & 89.91 & 3.62 & 24.04 & 44.98\\
27 & 6,883 & 13,648 & 6,059 & 88.03 & 90.50 & 3.81 & 24.44 & 43.62\\
28 & 6,355 & 12,425 & 5,221 & 82.16 & 91.44 & 4.06 & 25.32 & 41.47\\
29 & 5,828 & 10,975 & 4,350 & 74.64 & 91.63 & 4.33 & 25.72 & 38.61\\
30 & 5,254 & 11,167 & 3,882 & 73.89 & 90.86 & 4.35 & 26.64 & 40.76\\
31 & 4,405 & 10,749 & 3,100 & 70.37 & 90.15 & 4.42 & 27.65 & 42.28\\
32 & 3,715 & 11,281 & 2,637 & 70.98 & 88.80 & 4.38 & 28.63 & 42.33\\
33 & 3,070 & 9,337 & 1,808 & 58.89 & 89.84 & 4.74 & 28.23 & 42.87\\
34 & 2,414 & 10,187 & 1,500 & 62.14 & 87.78 & 4.63 & 30.68 & 47.63\\
35 & 1,849 & 9,382 & 1,049 & 56.73 & 87.83 & 4.78 & 30.37 & 45.92\\
36 & 1,423 & 8,820 & 746 & 52.42 & 87.00 & 4.91 & 30.58 & 46.98\\
37 & 1,079 & 3,268 & 266 & 24.65 & 91.94 & 5.92 & 29.40 & 43.65\\
38 & 814 & 4,775 & 259 & 31.82 & 88.57 & 5.57 & 36.20 & 47.24\\
39 & 590 & 1,184 & 58 & 9.83 & 92.20 & 6.80 & 32.93 & 44.90\\
40 & 427 & 897 & 33 & 7.73 & 93.91 & 7.05 & 44.26 & 50.33\\
\bottomrule\end{tabular}}\ifdim\wd0>\linewidth\resizebox{\linewidth}{!}{\usebox0}\else\usebox0\fi\end{table}

\begin{table}[H]\centering\small
\caption{Within-setting discrimination averaged across the 27 rate, amplitude and realisation combinations for independent (A) and waveform-dependent (B) errors. We used the spline comparison for these label-injection controls. The pooled width AUCs were 0.560 and 0.649, respectively. The same path-group resamples enter both mechanisms.}
\sbox0{\begin{tabular}{lcc}\toprule
Score & A [95\% CI] & B [95\% CI]\\\midrule
Spline width & 0.504 [0.497, 0.510] & 0.619 [0.602, 0.637]\\
Negative SNR & 0.501 [0.495, 0.507] & 0.737 [0.724, 0.751]\\
Neighbour residual & 0.760 [0.746, 0.773] & 0.779 [0.766, 0.792]\\
Negative period-label count & 0.499 [0.494, 0.505] & 0.505 [0.486, 0.531]\\
\bottomrule\end{tabular}}\ifdim\wd0>\linewidth\resizebox{\linewidth}{!}{\usebox0}\else\usebox0\fi\label{si:tab:injected}\end{table}

\begin{table}[H]\centering\small\caption{Median and range across injection settings and realisations. Spline width is relative to the median phase velocity.}\begin{tabular}{lrrr}\toprule
Mechanism & Width AUC & Width (\%) & Coverage (\%)\\\midrule
Dependent & 0.619 [0.591, 0.658] & 3.51 [3.29, 5.22] & 90.38 [89.88, 90.76]\\
Independent & 0.506 [0.488, 0.517] & 3.54 [3.33, 5.30] & 90.37 [89.91, 90.78]\\\bottomrule\end{tabular}\label{si:tab:injected-range}\end{table}

\begin{table}[H]\centering\footnotesize\setlength{\tabcolsep}{5pt}\caption{Waveform-dependent contamination. Injected counts the perturbed observations retained in each fit. Known uses the injected variance. Prediction RMS and paired differences from equal weights are in m/s. Intervals use 500 paired bootstrap samples of withheld path components at each period. Differences precede rounding.}\label{si:tab:pred-contaminated}
\sbox0{\begin{tabular}{rlrrrrr}\toprule T (s) & Treatment & RMS & 95\% CI & Change & Paired 95\% CI & Injected\\\midrule
5 & Equal & 75.71 & [66.33, 84.23] & --- & --- & 564\\
 & Fixed & 87.93 & [77.89, 97.77] & $12.21$ & $[5.53, 19.64]$ & 142\\
 & Adaptive & 76.26 & [67.20, 85.23] & $0.55$ & $[-1.82, 2.67]$ & 473\\
 & Weighted & 74.69 & [65.14, 84.09] & $-1.02$ & $[-3.71, 1.49]$ & 564\\
 & Known & 76.32 & [66.75, 85.05] & $0.61$ & $[-0.54, 1.97]$ & 564\\
10 & Equal & 42.84 & [37.80, 47.75] & --- & --- & 1271\\
 & Fixed & 43.70 & [38.88, 48.63] & $0.86$ & $[0.01, 1.86]$ & 732\\
 & Adaptive & 43.10 & [38.16, 48.03] & $0.25$ & $[-0.42, 1.00]$ & 1042\\
 & Weighted & 43.05 & [38.04, 48.08] & $0.21$ & $[-0.36, 0.84]$ & 1271\\
 & Known & 42.53 & [37.37, 47.53] & $-0.31$ & $[-0.54, -0.11]$ & 1271\\
15 & Equal & 20.54 & [19.12, 21.97] & --- & --- & 1493\\
 & Fixed & 20.71 & [19.28, 22.11] & $0.16$ & $[0.00, 0.34]$ & 1448\\
 & Adaptive & 20.91 & [19.38, 22.40] & $0.36$ & $[0.00, 0.74]$ & 1329\\
 & Weighted & 20.75 & [19.30, 22.16] & $0.21$ & $[-0.06, 0.48]$ & 1493\\
 & Known & 20.39 & [18.95, 21.82] & $-0.15$ & $[-0.26, -0.07]$ & 1493\\
20 & Equal & 25.48 & [22.45, 29.03] & --- & --- & 1561\\
 & Fixed & 25.35 & [22.28, 28.82] & $-0.13$ & $[-0.26, 0.01]$ & 1521\\
 & Adaptive & 25.27 & [22.23, 28.64] & $-0.21$ & $[-0.63, 0.20]$ & 1399\\
 & Weighted & 25.09 & [22.07, 28.44] & $-0.38$ & $[-0.68, -0.12]$ & 1561\\
 & Known & 25.28 & [22.22, 28.83] & $-0.20$ & $[-0.32, -0.06]$ & 1561\\
25 & Equal & 38.28 & [34.56, 41.83] & --- & --- & 1349\\
 & Fixed & 38.61 & [34.93, 42.10] & $0.33$ & $[-0.30, 1.07]$ & 1234\\
 & Adaptive & 38.66 & [34.85, 42.05] & $0.37$ & $[-0.31, 1.17]$ & 1168\\
 & Weighted & 38.46 & [34.71, 41.96] & $0.18$ & $[-0.34, 0.89]$ & 1349\\
 & Known & 38.03 & [34.35, 41.54] & $-0.25$ & $[-0.48, -0.02]$ & 1349\\
30 & Equal & 50.45 & [46.25, 55.23] & --- & --- & 907\\
 & Fixed & 51.55 & [47.12, 56.13] & $1.10$ & $[-0.60, 2.89]$ & 617\\
 & Adaptive & 50.57 & [46.24, 55.37] & $0.12$ & $[-1.02, 1.27]$ & 782\\
 & Weighted & 50.56 & [46.34, 55.40] & $0.11$ & $[-0.56, 0.77]$ & 907\\
 & Known & 50.26 & [46.09, 55.12] & $-0.19$ & $[-0.57, 0.20]$ & 907\\
35 & Equal & 66.15 & [57.07, 76.69] & --- & --- & 326\\
 & Fixed & 70.33 & [60.75, 80.57] & $4.18$ & $[0.32, 7.71]$ & 166\\
 & Adaptive & 67.34 & [58.40, 78.04] & $1.19$ & $[-0.69, 3.59]$ & 294\\
 & Weighted & 66.35 & [57.52, 76.84] & $0.21$ & $[-1.20, 1.52]$ & 326\\
 & Known & 66.18 & [57.13, 76.95] & $0.03$ & $[-0.93, 1.05]$ & 326\\
40 & Equal & 74.03 & [62.06, 86.77] & --- & --- & 78\\
 & Fixed & 102.55 & [76.46, 123.88] & $28.52$ & $[7.19, 44.24]$ & 6\\
 & Adaptive & 72.91 & [61.16, 85.17] & $-1.12$ & $[-3.92, 1.60]$ & 66\\
 & Weighted & 73.13 & [61.04, 86.25] & $-0.90$ & $[-4.07, 1.86]$ & 78\\
 & Known & 75.11 & [62.30, 87.94] & $1.08$ & $[-1.99, 4.05]$ & 78\\
\bottomrule\end{tabular}}\ifdim\wd0>\linewidth\resizebox{\linewidth}{!}{\usebox0}\else\usebox0\fi\end{table}

\begin{table}[H]\centering\footnotesize\setlength{\tabcolsep}{5pt}\caption{Original measurements. Spatial correlation $r$ compares each phase map with the equal-weight map over nodes supported by that treatment. The fixed cut has only four such nodes at 40~s. Prediction RMS and paired differences from equal weights are in m/s. Intervals use 500 paired bootstrap samples of withheld path components at each period. Differences precede rounding.}\label{si:tab:pred-observed}
\sbox0{\begin{tabular}{rlrrrrr}\toprule T (s) & Treatment & RMS & 95\% CI & Change & Paired 95\% CI & $r$\\\midrule
5 & Equal & 75.25 & [66.39, 83.60] & --- & --- & 1.000\\
 & Fixed & 89.72 & [78.71, 99.51] & $14.48$ & $[7.18, 22.47]$ & 0.669\\
 & Adaptive & 75.97 & [66.76, 84.78] & $0.72$ & $[-1.32, 2.72]$ & 0.959\\
 & Weighted & 73.57 & [64.41, 82.32] & $-1.68$ & $[-4.03, 0.54]$ & 0.952\\
 & SNR & 76.14 & [67.02, 85.16] & $0.89$ & $[-2.17, 3.73]$ & 0.847\\
10 & Equal & 42.64 & [37.44, 47.60] & --- & --- & 1.000\\
 & Fixed & 43.00 & [38.07, 48.19] & $0.36$ & $[-0.52, 1.24]$ & 0.960\\
 & Adaptive & 42.77 & [37.63, 47.85] & $0.13$ & $[-0.46, 0.81]$ & 0.980\\
 & Weighted & 42.68 & [37.49, 47.87] & $0.04$ & $[-0.48, 0.61]$ & 0.981\\
 & SNR & 42.90 & [37.89, 47.96] & $0.26$ & $[-0.58, 1.08]$ & 0.958\\
15 & Equal & 20.14 & [18.58, 21.56] & --- & --- & 1.000\\
 & Fixed & 20.23 & [18.76, 21.69] & $0.09$ & $[-0.06, 0.25]$ & 0.994\\
 & Adaptive & 20.32 & [18.80, 21.80] & $0.18$ & $[-0.14, 0.49]$ & 0.983\\
 & Weighted & 20.19 & [18.70, 21.61] & $0.04$ & $[-0.16, 0.26]$ & 0.990\\
 & SNR & 20.11 & [18.54, 21.56] & $-0.03$ & $[-0.13, 0.07]$ & 0.997\\
20 & Equal & 24.85 & [21.84, 28.39] & --- & --- & 1.000\\
 & Fixed & 24.79 & [21.77, 28.25] & $-0.06$ & $[-0.17, 0.05]$ & 0.995\\
 & Adaptive & 24.74 & [21.90, 28.00] & $-0.12$ & $[-0.50, 0.25]$ & 0.977\\
 & Weighted & 24.57 & [21.60, 27.92] & $-0.28$ & $[-0.52, -0.05]$ & 0.986\\
 & SNR & 24.89 & [21.91, 28.38] & $0.04$ & $[-0.03, 0.10]$ & 0.998\\
25 & Equal & 37.67 & [34.05, 40.99] & --- & --- & 1.000\\
 & Fixed & 38.08 & [34.39, 41.65] & $0.40$ & $[-0.22, 1.10]$ & 0.966\\
 & Adaptive & 38.03 & [34.40, 41.56] & $0.35$ & $[-0.34, 1.15]$ & 0.949\\
 & Weighted & 37.86 & [34.25, 41.31] & $0.18$ & $[-0.28, 0.82]$ & 0.977\\
 & SNR & 37.73 & [34.01, 41.12] & $0.05$ & $[-0.35, 0.50]$ & 0.982\\
30 & Equal & 50.16 & [46.08, 54.83] & --- & --- & 1.000\\
 & Fixed & 50.91 & [46.61, 55.66] & $0.76$ & $[-0.78, 2.27]$ & 0.865\\
 & Adaptive & 50.30 & [46.00, 54.83] & $0.14$ & $[-0.76, 1.08]$ & 0.945\\
 & Weighted & 49.97 & [45.79, 54.53] & $-0.18$ & $[-0.77, 0.36]$ & 0.976\\
 & SNR & 50.86 & [46.42, 55.53] & $0.70$ & $[-0.27, 1.71]$ & 0.937\\
35 & Equal & 66.59 & [57.40, 77.44] & --- & --- & 1.000\\
 & Fixed & 71.42 & [61.88, 81.64] & $4.82$ & $[1.72, 8.16]$ & 0.827\\
 & Adaptive & 67.61 & [58.12, 78.36] & $1.01$ & $[-0.73, 3.36]$ & 0.947\\
 & Weighted & 67.23 & [58.09, 77.57] & $0.64$ & $[-0.49, 1.87]$ & 0.974\\
 & SNR & 69.50 & [59.40, 80.12] & $2.91$ & $[-0.28, 6.57]$ & 0.843\\
40 & Equal & 74.47 & [61.84, 86.91] & --- & --- & 1.000\\
 & Fixed & 112.39 & [84.08, 136.18] & $37.92$ & $[15.14, 54.50]$ & 0.142\\
 & Adaptive & 73.50 & [61.34, 85.99] & $-0.97$ & $[-3.48, 1.07]$ & 0.951\\
 & Weighted & 74.46 & [61.37, 87.50] & $-0.004$ & $[-3.06, 2.57]$ & 0.966\\
 & SNR & 78.64 & [60.04, 95.34] & $4.17$ & $[-10.40, 16.01]$ & 0.532\\
\bottomrule\end{tabular}}\ifdim\wd0>\linewidth\resizebox{\linewidth}{!}{\usebox0}\else\usebox0\fi\end{table}

\begin{table}[H]\centering\small\setlength{\tabcolsep}{4pt}\caption{Spatial correlation and RMS difference (km/s) of each shear-velocity field relative to equal weighting on archived data. The last row is the halfspace.}\label{si:tab:depth-obs}
\sbox0{\begin{tabular}{lrrr}\toprule Depth (km) & Fixed 5\% & Adaptive 90\% & Flow weights\\\midrule
0--3 & 0.902 / 0.0690 & 0.968 / 0.0400 & 0.962 / 0.0435\\
3--10 & 0.924 / 0.0828 & 0.974 / 0.0487 & 0.972 / 0.0515\\
10--20 & 0.917 / 0.0560 & 0.957 / 0.0401 & 0.959 / 0.0399\\
20--35 & 0.948 / 0.0636 & 0.971 / 0.0472 & 0.977 / 0.0422\\
35--55 & 0.947 / 0.0491 & 0.963 / 0.0417 & 0.978 / 0.0328\\
$>55$ & 0.788 / 0.0853 & 0.923 / 0.0532 & 0.959 / 0.0393\\
\bottomrule\end{tabular}}\ifdim\wd0>\linewidth\resizebox{\linewidth}{!}{\usebox0}\else\usebox0\fi\end{table}

\begin{table}[H]\centering\small\setlength{\tabcolsep}{5pt}
\caption{Blind REAL candidates, catalogue events, one-to-one matches and candidate counts during catalogue-quiet hours, by UTC day.}\label{si:tab:continuous-daily}
\sbox0{\begin{tabular}{lrrrrrr}\toprule
November 2021 & Candidates & Reference & REAL match & C++ match & Silent hours & Silent candidates\\\midrule
8 & 2,406 & 32 & 26 & 26 & 7 & 925\\
9 & 2,602 & 19 & 15 & 15 & 11 & 1,182\\
10 & 2,530 & 27 & 20 & 20 & 9 & 881\\
11 & 2,456 & 30 & 25 & 25 & 7 & 613\\
12 & 2,632 & 18 & 13 & 14 & 12 & 1,201\\
13 & 2,643 & 67 & 54 & 54 & 2 & 158\\
14 & 2,475 & 73 & 65 & 65 & 0 & 0\\\midrule
Week & 17,744 & 266 & 218 & 219 & 48 & 4,960\\
\bottomrule\end{tabular}}\ifdim\wd0>\linewidth\resizebox{\linewidth}{!}{\usebox0}\else\usebox0\fi\end{table}

\begin{table}[H]\centering\small
\caption{CEED records and readings in earthquake-centred windows. Training, validation and calibration contain 89,055, 19,551 and 20,083 P and S readings, respectively. The continuous heads use 83,193, 17,916 and 18,813 after excluding 1,221 readings in groups overlapping 8--14 November 2021, 7,370 with absolute residuals above 5~s and 176 with competing same-phase arrivals. No pick failed the 24.01~s crop check.}\label{si:tab:ceed-partitions}
\sbox0{\begin{tabular}{lrrr}\toprule
Partition & Three-component records & P readings & S readings\\\midrule
Training (2021) & 50,489 & 44,472 & 44,583\\
Validation (2021) & 11,169 & 9,765 & 9,786\\
Calibration (2021) & 11,515 & 10,028 & 10,055\\
Test (Ferndale week) & 1,200 & 907 & 909\\
\bottomrule\end{tabular}}\ifdim\wd0>\linewidth\resizebox{\linewidth}{!}{\usebox0}\else\usebox0\fi\end{table}

\begin{table}[H]\centering\footnotesize
\caption{\textbf{Reader scatter and the choice of peak.} Spearman correlations between the central 90\% spans of reader picks and sampled peak times. The three estimates use all 23 eligible records, the 19 records left after excluding the two pairs selected for double peaks and the 12 complete sets of readings on all 23 records, respectively. Brackets give the 2.5th and 97.5th percentiles of 20,000 resamples of record pairs with replacement. Readers stayed fixed.}\label{si:tab:reader-peaks}
\setlength{\tabcolsep}{3pt}
\begin{tabular}{@{}lccc@{}}
\toprule
Peak in each draw & All 12 pairs & 10 unselected pairs & Complete sets\\
\midrule
Highest in the full window & 0.772 [0.445, 0.939] & 0.742 [0.317, 0.950] & 0.792 [0.409, 0.944]\\
Near the highest mean peak & 0.639 [0.354, 0.868] & 0.551 [0.192, 0.856] & 0.636 [0.288, 0.853]\\
Near the catalogue peak & 0.653 [0.353, 0.889] & 0.553 [0.180, 0.859] & 0.653 [0.274, 0.885]\\
\bottomrule
\end{tabular}
\end{table}

\begin{table}[H]\centering\small
\caption{Catalogue matches after source refitting and rematching at 2~s and 20~km. Thresholds come from the primary 3~s and 30~km analysis. The 214 matches with either precision sum include new assignments outside the original set of 212 blind REAL matches.}\label{si:tab:strict-n}
\sbox0{\begin{tabular}{lrrrr}\toprule
Score and selection & 98\% & 95\% & 90\% & 85\%\\\midrule
Flow, inverse variance & 214 & 208 & 197 & 186\\
Gaussian, inverse variance & 214 & 208 & 197 & 186\\
Native confidence, inverse variance & 214 & 208 & 197 & 186\\
Second classifier, inverse variance & 214 & 208 & 197 & 186\\
Native confidence, sum & 214 & 208 & 197 & 186\\
Second classifier, sum & 214 & 208 & 197 & 186\\
Two-picker mean, sum & 214 & 208 & 197 & 186\\
Two-picker product, sum & 214 & 208 & 197 & 186\\
Local SNR, sum & 214 & 208 & 197 & 186\\
Clipped local SNR, sum & 214 & 208 & 197 & 186\\
Flow, hard screen & 213 & 208 & 196 & 186\\
Gaussian, hard screen & 213 & 208 & 197 & 186\\
Native confidence, hard screen & 214 & 208 & 196 & 186\\
Second classifier, hard screen & 213 & 208 & 197 & 186\\
Two-picker mean, hard screen & 214 & 208 & 196 & 186\\
Two-picker product, hard screen & 214 & 208 & 196 & 186\\
Local SNR, hard screen & 213 & 208 & 197 & 185\\
C++ fit RMS & 212 & 206 & 195 & 185\\
C++ Z probability & 214 & 208 & 197 & 186\\
Student-$t$ weight & 209 & 205 & 195 & 184\\
\bottomrule\end{tabular}}\ifdim\wd0>\linewidth\resizebox{\linewidth}{!}{\usebox0}\else\usebox0\fi\end{table}

\begin{table}[H]\centering\small
\caption{After source refitting, retained candidates in the 48 catalogue-quiet hours, at four weekly recovery targets.}\label{si:tab:silent-n}
\sbox0{\begin{tabular}{lrrrr}\toprule
Score and selection & 98\% & 95\% & 90\% & 85\%\\\midrule
Flow, inverse variance & 385 & 254 & 189 & 146\\
Gaussian, inverse variance & 327 & 248 & 191 & 159\\
Native confidence, inverse variance & 327 & 267 & 177 & 143\\
Second classifier, inverse variance & 316 & 251 & 181 & 153\\
Native confidence, sum & 326 & 257 & 170 & 144\\
Second classifier, sum & 1,114 & 523 & 224 & 173\\
Two-picker mean, sum & 575 & 278 & 192 & 161\\
Two-picker product, sum & 332 & 252 & 175 & 149\\
Local SNR, sum & 335 & 234 & 181 & 155\\
Clipped local SNR, sum & 328 & 223 & 171 & 135\\
Flow, hard screen & 1,632 & 264 & 201 & 176\\
Gaussian, hard screen & 2,393 & 264 & 195 & 164\\
Native confidence, hard screen & 1,560 & 234 & 186 & 156\\
Second classifier, hard screen & 965 & 315 & 187 & 149\\
Two-picker mean, hard screen & 801 & 300 & 191 & 155\\
Two-picker product, hard screen & 1,217 & 260 & 193 & 155\\
Local SNR, hard screen & 1,295 & 407 & 215 & 133\\
C++\enspace fit RMS & 4,159 & 3,929 & 3,692 & 3,455\\
C++\enspace Z probability & 2,159 & 1,191 & 843 & 532\\
Student-$t$ weight & 3,311 & 2,073 & 689 & 275\\
\bottomrule\end{tabular}}\ifdim\wd0>\linewidth\resizebox{\linewidth}{!}{\usebox0}\else\usebox0\fi\par\smallskip\begin{minipage}{.98\linewidth}\footnotesize\raggedright Under four-station thinning, both continuously weighted schemes returned locations for 218 of 218 cases. Each hard screen retained a pick if its calibrated 90\% full width was at or below the phase-specific 75th percentile measured on 1--3 July 2019. Rounded to the nearest millisecond, the P and S cutoffs were 0.215 and 0.621~s for flow, and 0.326 and 0.792~s for Gaussian widths. Requiring four distinct stations after screening gave 34 of 218 solutions with flow and 35 of 218 with Gaussian widths. These are solution yields on that set, distinct from reference matches after searching the continuous catalogue.\end{minipage}
\end{table}

\begin{table}[H]\centering\small\setlength{\tabcolsep}{4pt}
\caption{Pick position within the earthquake-centred record, absolute target residual and temporal coincidence with a different earthquake.}\label{si:tab:local-position}
\sbox0{\begin{tabular}{llrrrr}\toprule
Sample & Error group & Picks & Lower quartile (s) & Median (s) & Upper quartile (s)\\\midrule
Calibration & $\leq 1$ s & 18,875 & 30.59 & 31.69 & 34.09\\
Calibration & $>1$ s & 1,208 & 27.82 & 52.04 & 89.54\\
Ferndale & $\leq 1$ s & 1,668 & 32.22 & 34.17 & 37.12\\
Ferndale & $>1$ s & 148 & 33.48 & 65.82 & 77.66\\
Ferndale & Other-event match & 102 & 22.11 & 65.44 & 73.30\\
Regional & $\leq 1$ s & 5,388 & 31.40 & 32.99 & 35.27\\
Regional & $>1$ s & 72 & 32.59 & 35.05 & 53.16\\
Regional & Other-event match & 18 & 16.46 & 54.96 & 80.16\\
\bottomrule\end{tabular}}\ifdim\wd0>\linewidth\resizebox{\linewidth}{!}{\usebox0}\else\usebox0\fi\end{table}

\begin{table}[H]\centering\small
\caption{Fixed-error Ferndale locations after selecting peaks inside a theoretical arrival window based on a known catalogue origin. P90 and median differences use earthquakes with both solutions.}\label{si:tab:association-window}
\sbox0{\begin{tabular}{lrr}\toprule
& $\pm2$~s gate & $\pm5$~s gate\\\midrule
Admitted arrivals & 1783 & 1797\\
Located of 157 & 155 & 155\\
Median epicentral error (km) & $1.96\,[1.66, 2.23]$ & $1.98\,[1.69, 2.25]$\\
Epicentral 90th percentile (km) & $3.98\,[3.41, 5.43]$ & $4.08\,[3.74, 6.13]$\\
Median absolute depth error (km) & $1.71\,[1.43, 1.89]$ & $1.71\,[1.43, 1.93]$\\
Paired median change (km) & $-0.41\,[-0.87, -0.18]$ & $-0.39\,[-0.85, -0.16]$\\
Paired 90th-percentile change (km) & $-30.27\,[-46.99, -8.44]$ & $-30.17\,[-46.99, -8.07]$\\
Ellipsoid containment (\%) & $28.4\,[21.3, 35.2]$ & $28.4\,[21.3, 35.2]$\\
\bottomrule\end{tabular}}\ifdim\wd0>\linewidth\resizebox{\linewidth}{!}{\usebox0}\else\usebox0\fi
\end{table}

\begin{table}[H]\centering\small
\caption{Regional coverage and discrimination of timing intervals around the original automatic pick for P and S.}\label{si:tab:regional-timing}
\sbox0{\begin{tabular}{llrrrr}\toprule
Phase & Timing model & Readings & Coverage (\%) & Width (s) & AUC\\\midrule
P & Rectified flow & 2727 & 96.22 & 0.157 & 0.833\\
P & Gaussian head & 2727 & 92.67 & 0.163 & 0.814\\
P & Native confidence & 2727 & 92.26 & 0.465 & 0.815\\
S & Rectified flow & 2733 & 93.96 & 0.412 & 0.822\\
S & Gaussian head & 2733 & 89.86 & 0.381 & 0.787\\
S & Native confidence & 2733 & 92.97 & 0.537 & 0.797\\
\bottomrule\end{tabular}}\ifdim\wd0>\linewidth\resizebox{\linewidth}{!}{\usebox0}\else\usebox0\fi
\end{table}

\begin{table}[H]\centering\small
\caption{Coverage, full interval width and high-residual discrimination under two normalisation windows for the native phase score.}\label{si:tab:native-temporal-width}
\sbox0{\begin{tabular}{lllrrr}\toprule
Sample & Phase & Normalisation window & Coverage (\%) & Width (s) & AUC [95\% CI]\\\midrule
Ferndale & P & Search interval & 85.67 & 0.159 & $0.846\,[0.793, 0.896]$\\
Ferndale & P & Pick window & 85.67 & 0.180 & $0.603\,[0.516, 0.706]$\\
Ferndale & S & Search interval & 88.56 & 0.437 & $0.861\,[0.814, 0.908]$\\
Ferndale & S & Pick window & 87.24 & 0.447 & $0.558\,[0.497, 0.635]$\\
Regional & P & Search interval & 93.84 & 0.159 & $0.764\,[0.726, 0.796]$\\
Regional & P & Pick window & 95.12 & 0.180 & $0.772\,[0.735, 0.806]$\\
Regional & S & Search interval & 90.63 & 0.361 & $0.784\,[0.757, 0.810]$\\
Regional & S & Pick window & 92.79 & 0.425 & $0.767\,[0.738, 0.797]$\\
\bottomrule\end{tabular}}\ifdim\wd0>\linewidth\resizebox{\linewidth}{!}{\usebox0}\else\usebox0\fi
\end{table}

\begin{table}[H]\centering\small
\caption{NonLinLoc sensitivity to the time window used to compute the spread of the native score distribution.}\label{si:tab:pmf-window-loc}
\sbox0{\begin{tabular}{llrrr}\toprule
Sample & Window & Located & Epicentral P90 (km) & $\Delta$P90 vs fixed (km)\\\midrule
Ferndale & Search interval & 156/157 & $21.20\,[7.84,\,40.72]$ & $-13.73\,[-28.17, 0.12]$\\
Ferndale & Pick window & 154/157 & $28.45\,[8.85, 42.51]$ & $-3.18\,[-11.22, 2.50]$\\
Regional & Search interval & 503/504 & $7.26\,[6.03, 9.01]$ & $-0.45\,[-2.15, 0.57]$\\
Regional & Pick window & 502/504 & $7.82\,[6.19, 10.42]$ & $0.29\,[-0.38, 1.24]$\\
\bottomrule\end{tabular}}\ifdim\wd0>\linewidth\resizebox{\linewidth}{!}{\usebox0}\else\usebox0\fi
\end{table}

\begin{table}[H]\centering\small\caption{Data releases, software revisions and reproduction files. The contamination input is identified by its SHA-256 checksum.}\label{si:tab:archive}\begin{tabular}{p{.25\linewidth}p{.66\linewidth}}\toprule Resource & Access and version\\\midrule
North China dispersion data & \href{https://doi.org/10.57967/hf/9114}{SeisDispFusion-NCF}\newline\scriptsize\nolinkurl{1c93243311b39bd255b7c9d4072fa4779cda3045}\\[4pt]
Comparison models & \href{https://huggingface.co/cangyeone/ncf-annotation-distributions}{Model and code release}\newline\scriptsize\nolinkurl{5524427ebbde271584b54ccf17f5961a389708f9}\\[4pt]
CEED/NC & \href{https://www.modelscope.cn/datasets/cangyeone/Seismic-AI-Data}{Waveforms and catalogue arrivals}\newline\scriptsize\nolinkurl{8bd010332f8a1c0b6b396fdb0a7ebc78e988923f}\\[4pt]
Continuous recordings & \href{https://www.modelscope.cn/datasets/cangyeone/SeismicX-Cont}{SeismicX-Cont}, 8--14 November 2021\newline\scriptsize\nolinkurl{74a8220e38b5ea57fb7d88805b27feeb4a7a4dcd}\\[4pt]
Reader waveforms & \href{https://www.esdc.ac.cn/article/125}{CREDIT-X1local}, \url{https://doi.org/10.11998/IESDC.SEIS.D03MOD20230001}\\[4pt]
Phase picker & \href{https://github.com/cangyeone/pnsn}{PNSN-v3 picker}, SHA-256 of the inference weights\newline\scriptsize\nolinkurl{900dbf785d39b16fcaab5f53d04adddf6796b47f7aec17929abc6e7cfa5b2ddb}\\[4pt]
Travel-time fits & \href{https://github.com/cangyeone/seismicx-location-cpp}{SeismicX Location C++}\newline\scriptsize\nolinkurl{700f93e089625aba23ce02651dc275f0b65e0f72}\\[4pt]
Robust relocation & \href{https://github.com/cangyeone/bayes_location}{bayes\_location}\newline\scriptsize\nolinkurl{00f18c4b65412fe559ba9eef68bfb1ee0933ab06}\\[4pt]
Contamination input & 20\% waveform-dependent noise, unit amplitude multiplier, realisation 202611231\newline\scriptsize\nolinkurl{d56313ceab5270664e5149a0c042bd0e303f40ee2540414753d17fc29f91345d}\\[4pt]
Curve and depth models & Rectified-flow weights, SHA-256\newline\scriptsize\nolinkurl{4c1f19dba03a691a6e552737dcf46b9f723e7b4863d510310f721d2595dec6dd}\newline\normalsize Ray PINN, SHA-256\newline\scriptsize\nolinkurl{2314bd89816ea853ea830d3ba96181b678b7f47a65f61bdd6f9bcce95cafc7f5}\newline\normalsize Depth PINN, SHA-256\newline\scriptsize\nolinkurl{eaabf4001db147f1a23a94a1eec5b72786f011ad4f507ee0c26f61430d6caa3d}\\[4pt]
Source data & \path{study/data/}: \path{screen.csv}, \path{phase.csv}, \path{depth.csv}, \path{phase.npz}, \path{depth.npz}, \path{predictions.npz} and \path{sensitivity.json}\\[4pt]
Scripts & \path{study/}: \path{curve.py}, \path{evaluate.py}, \path{check_screen.py}, \path{compare.py}, \path{pinn_phase.py}, \path{pinn_depth.py}, \path{rayleigh.cu} and \path{depth_check.py}. For Figs.~1--6, \path{code/render.py} uses \path{code/main_art.py} and reads the display data in \path{archive/} and the reader study files. \path{experiments/reader_study.py} compares the submitted picks with the sampled peak times.\\[4pt]

\bottomrule\end{tabular}\end{table}

\end{document}